\documentclass[fleqn,10pt]{wlscirep}
\usepackage[utf8]{inputenc}
\usepackage[T1]{fontenc}
\usepackage{bm}

\usepackage{xcolor}

\title{Agentic Discovery of Mechanical Metamaterials via Symmetry-aware Spline Representations}
\author[1,2]{Bingqian An}
\author[3]{Liuchao Jin}
\author[1,2]{Jiacheng Han}
\author[1,2]{Lili Wang}
\author[1,2]{Bin Xu}
\author[1,2]{Falai Chen}
\author[1,2]{Ligang Liu}
\author[1,2]{Xiao-Ming Fu}
\author[1,2,*]{Xiaoya Zhai}
\affil[1]{School of Mathematical Sciences, University of Science and Technology of China, Hefei, Anhui, China}
\affil[2]{Anhui Provincial Key Laboratory of Graphics Computing and Perceptual Interaction, Hefei, Anhui, China}
\affil[3]{Department of Mechanical and Automation Engineering, The Chinese University of Hong Kong, Hong Kong, China}

\affil[*]{e-mail: xiaoyazhai@ustc.edu.cn}

\begin{abstract}
Discovering mechanical metamaterials requires exploring vast geometric spaces while preserving symmetry, periodicity, connectivity, and mechanical feasibility. However, existing approaches are often limited to predefined structural families, task-specific optimization, or restricted datasets, hindering discovery beyond known configurations.
Here, we develop an agentic framework that integrates symmetry-aware B-spline representations, physics-based simulations, and adaptive data acquisition. An AI agent coordinates structural retrieval, geometric perturbation, and topology optimization, while finite element homogenization evaluates candidate structures and feeds validated results into an evolving structural atlas to guide further exploration.
Using this framework, we establish a symmetry-resolved atlas spanning all 17 two-dimensional crystallographic plane groups and identify geometric families with distinct elastic responses. Remarkably, structures sharing a common geometric skeleton maintain bulk-modulus efficiencies above 95\%, while their shear-modulus efficiencies range from 3.82\% to 96.94\%, demonstrating broad shear tunability with minimal loss in bulk response. Targeted geometric interventions further reveal how local modifications reshape global stiffness spectra and induce distinct soft modes. At the component scale, agent-guided unit-cell replacement reduces the normalized displacement error from 15.59\% to 8.96\% through local refinement.
This work connects autonomous structural exploration with interpretable mechanical discovery and multiscale structural design.
\end{abstract}

\begin{document}

\flushbottom
\maketitle

\thispagestyle{empty}

\section*{Introduction}

Mechanical metamaterials are architected materials whose effective mechanical properties are governed by the geometry and topology of their internal structures \cite{Ashby2006,Deshpande2001}. By tailoring structural organization and connectivity, they can exhibit unusual mechanical responses, including negative Poisson's ratios \cite{Lakes1987,Lakes1993}, programmable deformation \cite{Florijn2014,Coulais2016}, and ultralight yet stiff architectures \cite{Schaedler2011,Zheng2014,Meza2014}. Geometric design has also enabled the realization of topologically protected mechanical modes and unconventional wave propagation \cite{KaneLubensky2014,Paulose2015,Susstrunk2015}. These developments have established mechanical metamaterials as a versatile platform for lightweight structures, energy absorption, and responsive mechanical systems \cite{Bertoldi2017,Xia2022,Jiao2023}. However, the geometric freedom underlying these properties creates an enormous design space in which subtle architectural changes can produce markedly different mechanical responses. Microstructures with comparable solid fractions may exhibit substantially different elastic properties, whereas distinct geometries can produce similar responses through different deformation mechanisms. Understanding these complex geometry--property relationships remains a fundamental challenge in the discovery and design of mechanical metamaterials.

To explore these complex relationships, computational optimization and machine-learning methods have increasingly been employed to generate, predict and inversely design microstructures with prescribed mechanical properties. 
Foundational studies established inverse homogenization and theoretical bounds for realizable elastic materials \cite{Sigmund1994,MiltonCherkaev1995}. Subsequent work extended computational design towards multifunctional and extremal microstructures \cite{GuestPrevost2006,Andreassen2014}, as well as architectures with tailored deformation and elastic responses \cite{Bickel2010,Panetta2015,Schumacher2015}. More recently, machine-learning approaches have enabled rapid prediction and inverse design of metamaterials with prescribed mechanical behaviours \cite{Ha2023,Lee2024}. Generative models and alternative geometric representations have further expanded the accessible design space, including graph-based and diffusion-based approaches \cite{Bonfanti2024,GraphMetaMat2025,AbuMualla2025,Zheng2026}.
Large-scale structural datasets provide another foundation for systematic investigation. In particular, Hendriks et al. \cite{Hendriks2025} established a dataset spanning all 17 wallpaper groups, comprising 1,020 distinct geometries and finite-strain mechanical responses, including buckling. This provides an important resource for studying symmetry--property relationships and developing data-driven models. Nevertheless, systematically exploring such a vast design space requires more than generating or collecting additional structures. Identifying unexplored regions, selecting appropriate generation strategies, and adapting subsequent investigations to physical feedback remain challenging. Recent physics-aware agentic systems have demonstrated the potential of AI agents to coordinate computational tools and scientific workflows \cite{Buehler2025}. This motivates the development of computational systems that organize structural exploration around evolving research objectives and validated physical evidence.

Beyond identifying structures with desirable properties, a deeper challenge is to understand how local geometric organization governs macroscopic mechanical behaviour. Previous studies have revealed several mechanisms through which geometry controls elasticity. In mechanism-based metamaterials, broken symmetries and designed soft deformation pathways can produce programmable, nonlinear and highly compliant responses \cite{Florijn2014,Czajkowski2022}. At larger scales, modular origami and kirigami architectures have demonstrated how mechanically distinct yet geometrically compatible building blocks can be combined to prescribe local functions and spatially heterogeneous responses \cite{Yang2017,Coulais2016}. Computational design has further enabled families of microstructures with tailored elastic properties to be assembled into components with spatially varying mechanical behaviour \cite{Panetta2015,Schumacher2015}. Together, these studies establish geometry and connectivity as powerful means of tailoring mechanical function. However, a systematic understanding of how local geometric variations relate to different components of effective elasticity across broader structural families remains challenging. In particular, it is important to determine whether local modifications can selectively alter shear response, anisotropy or low-stiffness modes while retaining other desirable mechanical properties. Addressing this challenge requires systematic comparisons among related architectures, controlled geometric interventions and physics-based validation. Such knowledge is essential not only for understanding the geometric origins of mechanical responses, but also for transferring microstructural discoveries into heterogeneous components, where interfaces, spatial distributions and finite-size effects influence the realized mechanical behavior.

Here, we develop an agentic framework for the discovery and design of mechanical metamaterials by integrating symmetry-aware geometric representation, adaptive data acquisition, and physics-based validation. Tensor-product B-spline fields provide a continuous and locally editable representation of periodic microstructures across all 17 wallpaper groups. Guided by data coverage and existing simulation results, an AI agent autonomously selects among structural retrieval, \textcolor[rgb]{0.00,0.00,0.00}{geometric perturbation of the spline coefficients}, and topology optimization to explore underrepresented regions of the structure--property space. The agent validates newly generated candidates through finite-element analysis. The resulting atlas enables \textcolor[rgb]{0.00,0.00,0.00}{us to identify} geometric families with distinct elastic responses and \textcolor[rgb]{0.00,0.00,0.00}{to investigate how local changes in unit-cell geometry affect the effective elastic properties of the material.} Finally, we demonstrate how the acquired microstructural knowledge can guide component-level design through agent-coordinated unit-cell replacement and finite-element feedback. \textcolor[rgb]{0.00,0.00,0.00}{In the beam compression example, the normalized root-mean-square error (NRMSE) of the finite-element prediction of the vertical displacement along the beam midline, relative to the target sinusoidal profile, decreases} from 15.59\% \textcolor[rgb]{0.00,0.00,0.00}{before local refinement} to 8.96\% \textcolor[rgb]{0.00,0.00,0.00}{after local refinement.} Together, this work connects autonomous structural exploration with interpretable mechanical discovery and multiscale design.

\begin{figure}[!htbp]
    \centering
    \includegraphics[width=.95\linewidth]{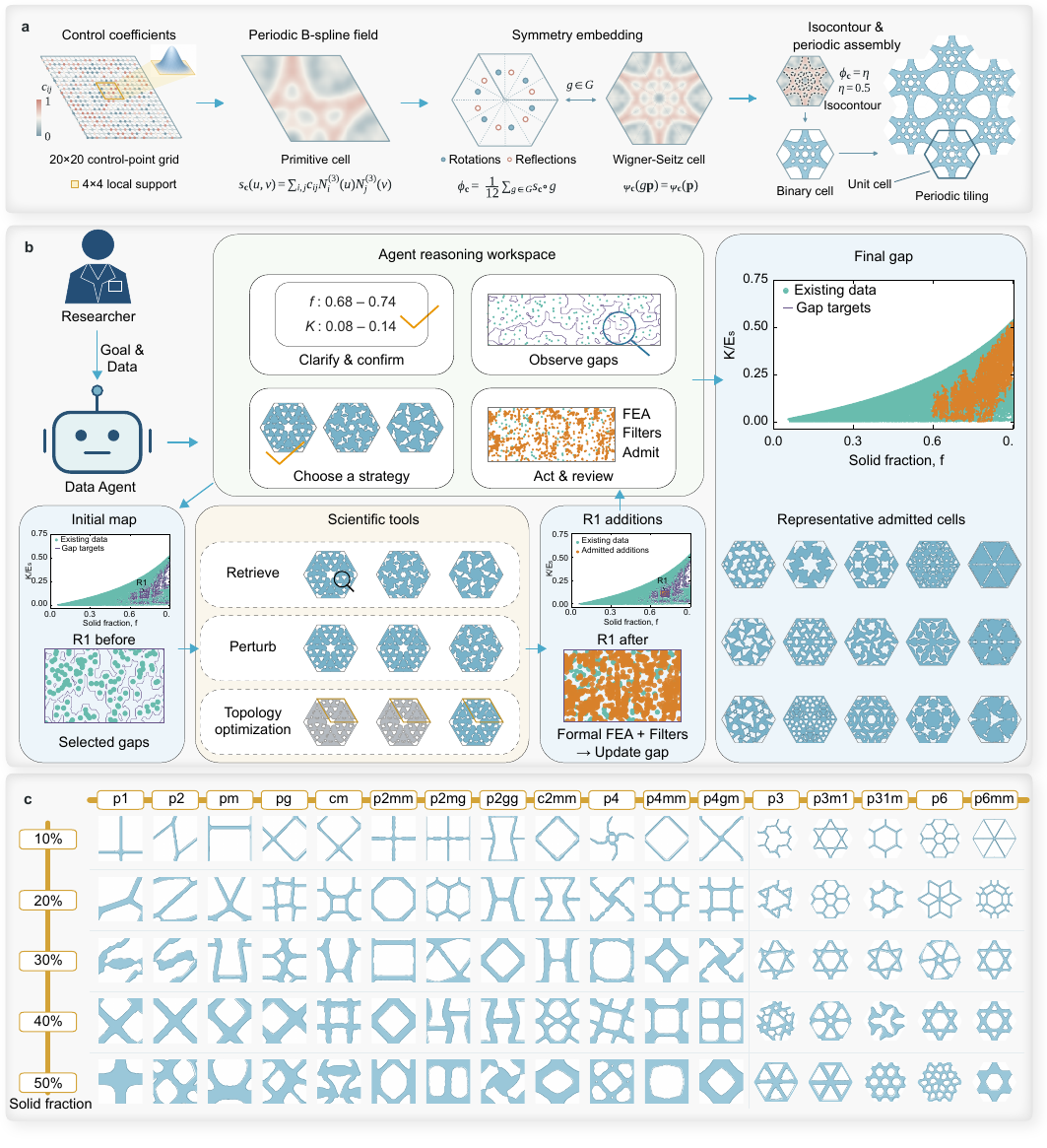}
    \caption{\textbf{Construction of symmetry-preserving periodic microstructures and agent-driven data expansion.}
    \textbf{a}, Generation of p6mm microstructures using a periodic cubic B-spline field defined by a \(20\times20\) control-coefficient grid. Group averaging enforces symmetry, and thresholding at \(\eta=0.5\) defines the solid–void interface for periodic assembly.
    \textbf{b}, \textcolor[rgb]{0.00,0.00,0.00}{Agent-driven iterative expansion of the map of bulk modulus versus solid fraction. The left panel shows the input property map and an enlarged view of region R1. The centre panel illustrates one iteration in R1. The agent identifies gaps, autonomously selects tools and adds newly validated structures to the map. Gaps that remain after the update provide targets for the next iteration. The right panel shows the final map after multiple iterations and representative newly added unit cells. A total of 13,592 validated records were added across the map, including 1,169 in R1.} Green, purple and orange denote existing data, target gaps and validated additions, respectively.
    \textbf{c}, Representative microstructures across 17 plane groups at nominal solid fractions of 10\%, 20\%, 30\%, 40\% and 50\%.}
    \label{fig:construction-agent}
\end{figure}

\section*{Results}
\subsection*{Symmetry-aware generation and agent-driven data expansion}

\textcolor[rgb]{0.00,0.00,0.00}{We represent unit-cell geometries using periodic tensor-product B-spline fields~\cite{Los2015}. Taking the \(p6mm\) unit cell in Figure~\ref{fig:construction-agent}a as an example, we first extend the \(20\times20\) array of control coefficients periodically along both lattice directions and construct a continuous scalar field using tensor products of cubic B-spline basis functions in the two directions. We then average the field values over the symmetry operations of the target plane group to obtain a periodic field with the prescribed symmetry. Thresholding this field at 0.5 separates the solid and void regions and defines the unit-cell geometry. Tiling the unit cell along the lattice directions produces the periodic structure. We use this construction for all 17 plane groups (see \textbf{Supplementary Note~1}, \textbf{Supplementary Fig.~S1} and \textbf{Supplementary Table~S1} for the corresponding lattices and symmetry operations). The spline coefficients can be perturbed locally to modify the geometry or used as design variables in topology optimization . This representation can also be fitted to a given microstructure geometry. In topology optimization, the same coefficients optimized on a coarse grid can be used to reconstruct the unit cell on a finer grid (\textbf{Supplementary Note~2}).}

\textcolor[rgb]{0.00,0.00,0.00}{The properties of randomly generated structures are difficult to predict in advance, and the outcome of nonconvex topology optimization is sensitive to the initial geometry. Consequently, adding structures to a specific region of property space or searching for structures with extreme properties often requires repeated selection of starting geometries and adjustment of parameters. To address this, we introduce an AI agent that identifies underrepresented regions in an existing property map and adds structures in a target region confirmed by the researcher (Figure~\ref{fig:construction-agent}b). Region R1 in the map of bulk modulus versus solid fraction illustrates one round of data expansion  \textcolor{black}{(see \textbf{Supplementary Fig.~S2e} for the distribution before agent-driven expansion)}. The agent retrieves unit cells with properties close to the target gap and uses them as starting points, or seeds, for generating candidates. Based on the available finite-element results, it autonomously decides whether to switch seeds, perturb the B-spline coefficients of a seed, or perform topology optimization (see \textbf{Supplementary Note~3},\textbf{Supplementary Fig.~S3} and \textbf{Supplementary Table~S2}). When the coefficients are perturbed, the program reconstructs the unit cell from the updated coefficients using the symmetry operations of the seed's plane group. Candidates are screened for periodic connectivity  \textcolor{black}{(\textbf{Supplementary Fig.~S2})}, and their effective elastic properties are then computed by finite-element homogenization.}

\textcolor[rgb]{0.00,0.00,0.00}{Each newly validated unit cell is plotted on the original map at its actual solid fraction and its finite-element bulk modulus. The agent compares coverage before and after the update using the same axis limits, plot aspect ratio and marker size. The remaining gaps guide its choice of where to explore next and which strategy to use. The right side of Figure~\ref{fig:construction-agent}b shows the final map after multiple rounds, together with representative newly added cells. Other tasks and their workflows are described in \textbf{Supplementary Note~3, Section~3.3} and \textbf{Supplementary Fig.~S4}.}

Using this framework, we establish a symmetry-resolved atlas covering all 17 plane groups, with representative structures illustrated at five nominal solid fractions (10–50\%) shown in Figure~\ref{fig:construction-agent}c. Agent-driven supplementation adds 13,592 validated records to the overall structure–property map, including 1,169 records in the targeted region R1 (\textcolor[rgb]{0.00,0.00,0.00}{\textbf{Supplementary Note~3, Section~3.3} and \textbf{Supplementary Fig.~S4d}}). \textcolor[rgb]{0.00,0.00,0.00}{This end-to-end workflow starts from a target confirmed by the researcher. Guided by finite-element feedback, the agent autonomously selects seeds, calls tools and adjusts parameters to deliver the updated dataset without requiring manual intervention from the researcher at each round.}

\begin{figure}[!t]
    \centering
    \includegraphics[width=.95\linewidth]{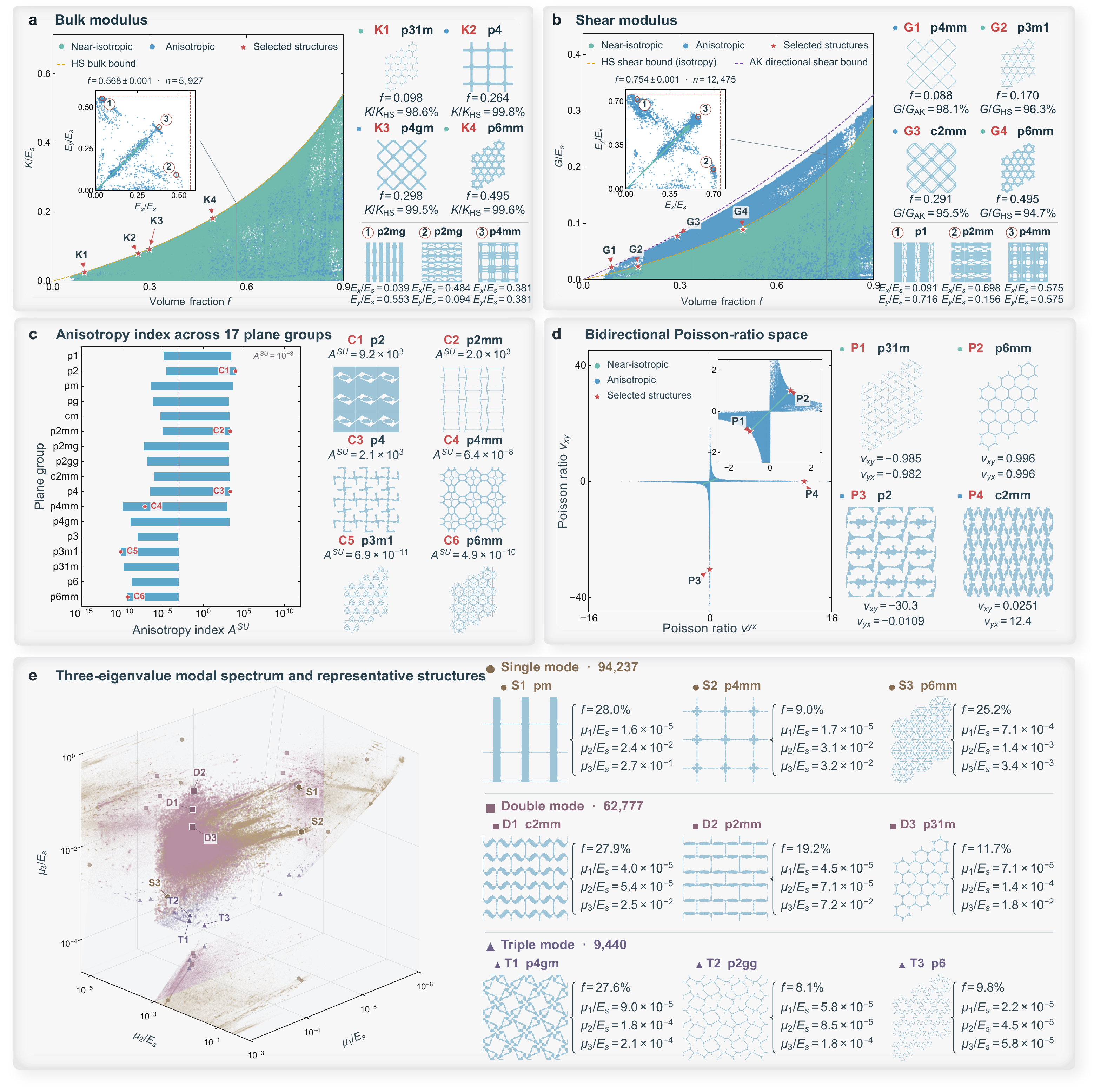} %
    \caption{\textbf{Elastic properties of the dataset and representative extreme microstructures.}
\textbf{a,} Bulk modulus \(K/E_s\) versus solid fraction \(f\). K1--K4 attain 98.6--99.8\% of the Hashin--Shtrikman (HS) bulk-modulus bound at their respective solid fractions.
\textbf{b,} Shear modulus \(G/E_s\) versus \(f\). Anisotropic G1 and G3 attain 98.1\% and 95.5\% of the Allaire--Kohn (AK) directional shear bound, respectively. Near-isotropic G2 and G4 attain 96.3\% and 94.7\% of the HS shear bound, respectively. Green and blue denote near-isotropic and anisotropic structures, respectively, in \textbf{a,b}. Insets compare \(E_x/E_s\) and \(E_y/E_s\) at \(f=0.568\pm0.001\) and \(0.754\pm0.001\), respectively.
\textbf{c,} Anisotropy index \(A^{\mathrm{SU}}\) across 17 plane groups. The dashed line marks \(10^{-3}\). C1 (p2) and C6 (p6mm) have indices of \(9.2\times10^3\) and \(4.9\times10^{-10}\), respectively.
\textbf{d,} Bidirectional Poisson's ratios with an enlarged central region. Both ratios approach \(-1\) for P1 and \(+1\) for P2. For P3, one reaches \(-30.3\) while the other is close to zero.
\textbf{e,} Each point gives the three normalized eigenvalues \(\mu_i/E_s\) of one unit cell's effective elasticity matrix. The number of eigenvalues below \(10^{-3}\) gives the soft-mode count. Representative cells with one, two and three soft modes and their periodic tilings are shown at right. \(E_s\) is the solid constituent's Young's modulus.}
\label{fig:elastic-property-space}
\end{figure}

\begin{figure}[!htpb]
\centering
\includegraphics[width=.78\linewidth]{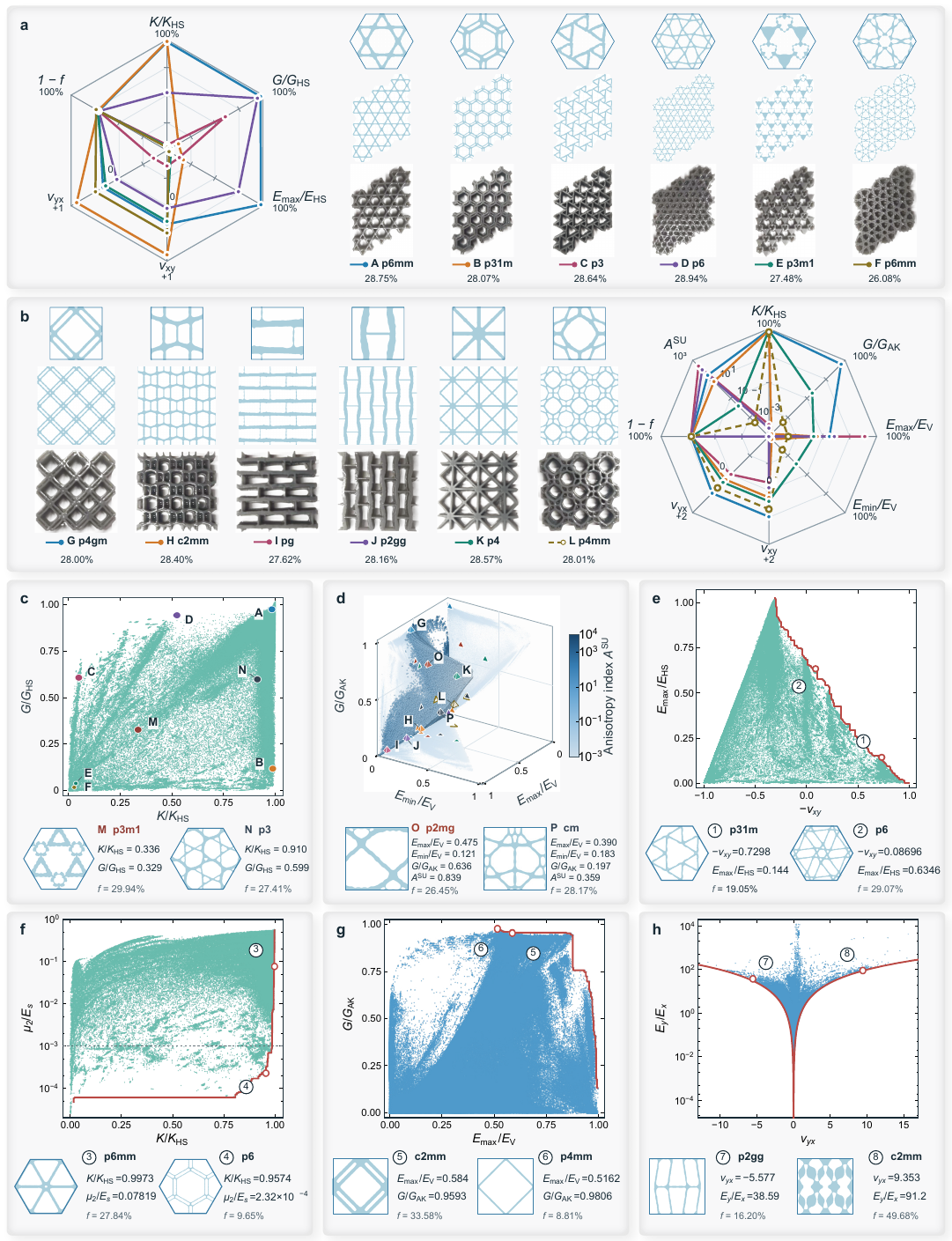}
\caption{\textbf{Multifunctional microstructures and trade-offs among elastic properties.}
    \textbf{a,} Six near-isotropic structures at comparable solid fractions. A and B both exceed 98\% of the HS bulk-modulus bound, with shear efficiencies of 97.5\% and 11.9\%, respectively. Both directional Poisson's ratios of C are approximately $-0.72$.
    \textbf{b,} Five anisotropic structures \textcolor[rgb]{0.00,0.00,0.00}{(G--K)} and one near-isotropic \textcolor[rgb]{0.00,0.00,0.00}{structure} (L). G combines high bulk- and shear-modulus efficiencies; I exhibits a maximum directional tensile-stiffness efficiency of approximately 89\% of the Voigt bound and near-zero stiffness in its softest direction; J exhibits a directional Poisson's ratio approaching $-2$. Radar plots, unit cells and periodic tilings are shown in \textbf{a,b}.
    \textbf{c,d,} Joint elastic property spaces for near-isotropic and anisotropic structures, respectively. Representative structures are labelled, and colour indicates anisotropy in \textbf{d}.
    \textbf{e--g,} Trade-offs between normalized maximum tensile stiffness and negative Poisson's ratio, bulk-modulus efficiency and the second normalized stiffness eigenvalue, and directional tensile- and shear-modulus efficiencies, respectively. Red curves indicate observed Pareto frontiers.
    \textbf{h,} Directional stiffness ratio $E_y/E_x$ versus Poisson's ratio $\nu_{yx}$. Red curves denote the elastic stability boundary, $E_y/E_x=\nu_{yx}^{2}$. Numbered markers in \textbf{e--h} identify representative structures. Subscripts HS, AK and V denote the Hashin--Shtrikman, Allaire--Kohn and Voigt bounds, respectively.}
\label{fig:multifunctional-tradeoffs}
\end{figure}

\subsection*{Elastic property landscapes of symmetry-resolved mechanical metamaterials}

The structural atlas reveals a broad landscape of effective elastic properties across the 17 plane groups. Figure~\ref{fig:elastic-property-space}a,b maps the normalized bulk and shear moduli as functions of solid fraction, together with their corresponding theoretical bounds. \textcolor[rgb]{0.00,0.00,0.00}{The plotted moduli are normalized by the Young's modulus of the solid constituent, \(E_s\), whereas each modulus efficiency is the ratio of the modulus to its corresponding theoretical upper bound at the solid fraction of that structure.} Several representative architectures approach the Hashin–Shtrikman (HS) bulk-modulus bound~\textcolor[rgb]{0.00,0.00,0.00}{\cite{HashinShtrikman1963,Sigmund2000}}, achieving efficiencies of 98.6–99.8\% (K1–K4). For shear response, anisotropic structures G1 and G3 reach 98.1\% and 95.5\% of the Allaire–Kohn (AK) directional shear bound~\textcolor[rgb]{0.00,0.00,0.00}{\cite{AllaireKohn1993}}, respectively, whereas near-isotropic structures G2 and G4 attain 96.3\% and 94.7\% of the HS shear bound. The directional Young's moduli shown in the insets further illustrate the range of tensile responses at comparable solid fractions. Together, these results show that the explored geometric space contains diverse architectures approaching distinct theoretical stiffness limits. The calculation of effective elastic properties and theoretical bounds is detailed in \textbf{Supplementary Notes~2 and~4}, respectively.

Beyond stiffness magnitude, the atlas reveals pronounced variations in directional elastic responses. Figure~\ref{fig:elastic-property-space}c shows that the anisotropy index \textcolor[rgb]{0.00,0.00,0.00}{\(A^{\mathrm{SU}}\)~\cite{Li2020}} spans several orders of magnitude across the 17 plane groups, covering strongly anisotropic to nearly isotropic responses. \textcolor[rgb]{0.00,0.00,0.00}{For example, the index is \(9.2\times10^3\) for C1 (p2) and \(4.9\times10^{-10}\) for C6 (p6mm).} Figure~\ref{fig:elastic-property-space}d further illustrates diverse combinations of bidirectional Poisson's ratios. Structures P1 and P2 exhibit nearly symmetric auxetic and positive-Poisson responses, with both directional ratios approaching -1 and +1, respectively. In contrast, P3 and P4 exhibit strongly asymmetric coupling, with one directional Poisson's ratio reaching -30.3 and +12.4, respectively, while the ratio in the orthogonal direction remains close to zero. These examples demonstrate the broad diversity of directional stiffness and deformation coupling across the sampled geometric architectures and symmetry classes. Property maps for individual plane groups are provided in \textbf{Supplementary Note~4} (\textbf{Supplementary Figs.~S5--S7}).

\textcolor[rgb]{0.00,0.00,0.00}{This diversity is also reflected in the number of low-stiffness deformation directions in different unit cells (Figure~\ref{fig:elastic-property-space}e). Drawing on the classification of materials by the number of zero eigenvalues of the effective elasticity tensor proposed by Hu et al.~\cite{Hu2023}, we compute the three eigenvalues of the effective elasticity matrix of each unit cell using a common coordinate system and the engineering Voigt convention. We normalize the eigenvalues by the Young's modulus of the solid constituent, \(E_s\), and count those below \(10^{-3}\) to determine the number of soft modes in each unit cell (\textbf{Supplementary Note~2, Section~2.2}). Among the structures included in Figure~\ref{fig:elastic-property-space}e, 94,237 have one soft mode, 62,777 have two, and 9,440 have three.} Representative periodic architectures illustrate the distinct geometries associated with these classifications. Together, these results establish a symmetry-resolved landscape of elastic responses and provide a basis for investigating how geometric organization governs combinations and trade-offs among mechanical properties.

\subsection*{Elastic property combinations and trade-offs}

The atlas reveals diverse combinations of elastic properties among microstructures with comparable solid fractions (Figure~\ref{fig:multifunctional-tradeoffs}a,b). Notably, two near-isotropic structures, A and B, both exceed 98\% of the Hashin--Shtrikman (HS) bulk-modulus bound, yet exhibit markedly different shear efficiencies of 97.5\% and 11.9\%, respectively. Both directional Poisson's ratios of C are approximately $-0.72$. Anisotropic architectures further expand the accessible property combinations. Structure G combines high bulk- and shear-modulus efficiencies, whereas I exhibits a pronounced directional stiffness contrast, with its stiffest direction reaching approximately 89\% of the Voigt bound and its softest direction approaching zero stiffness. Structure J exhibits a directional Poisson's ratio approaching $-2$. These examples demonstrate that distinct elastic responses can be achieved through geometric variations at comparable material fractions (additional examples are provided in \textbf{Supplementary Fig.~S8}).

The joint distributions of elastic properties further characterize these combinations (Figure~\ref{fig:multifunctional-tradeoffs}c,d). For near-isotropic structures, the normalized bulk- and shear-modulus efficiencies reveal a broad range of sampled combinations, including architectures that retain high bulk efficiency while exhibiting substantially different shear responses. For anisotropic structures, the three-dimensional property space defined by $E_{\max}/E_{\mathrm{V}}$, $E_{\min}/E_{\mathrm{V}}$, and $G/G_{\mathrm{AK}}$ reveals variations in directional stiffness contrast and shear response, with colour indicating the degree of anisotropy. Representative structures occupy distinct regions of these spaces, demonstrating that their mechanical behaviour cannot be adequately characterized by a single elastic modulus.

We further examine the trade-offs between tensile stiffness and negative Poisson's ratio, bulk-modulus efficiency and the second stiffness eigenvalue, and directional tensile and shear efficiencies (Figure~\ref{fig:multifunctional-tradeoffs}e--g). The corresponding Pareto frontiers delineate the best observed combinations within the sampled design space, rather than universal theoretical limits. Figure~\ref{fig:multifunctional-tradeoffs}h further relates the directional stiffness ratio $E_y/E_x$ to Poisson's ratio $\nu_{yx}$, with the observed responses approaching the elastic stability boundary
$
\frac{E_y}{E_x}=\nu_{yx}^{2}.
$
Together, these results show that geometric organization, elastic coupling and stability constraints jointly shape the accessible property space. These observed trade-offs highlight the importance of identifying the underlying geometric features and local connections, providing a basis for examining how targeted geometric modifications can reshape global mechanical responses.

\begin{figure}[p]
    \centering
    \includegraphics[width=0.85\linewidth]{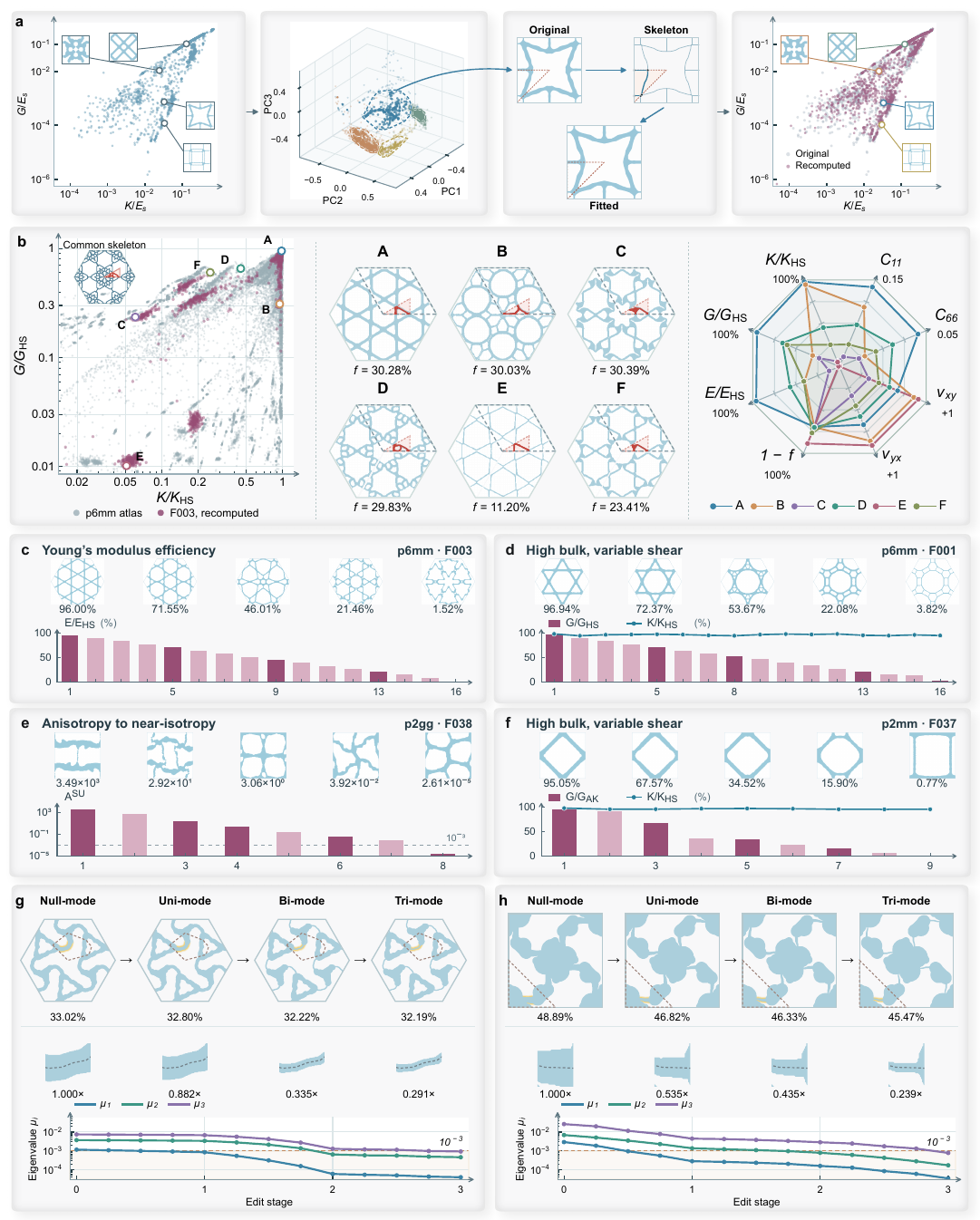}
\caption{\textbf{Geometric families and tunable elastic responses.}
\textbf{a,} Four geometric families in \(p4mm\), visualized by the first three principal components of geometric features. Representative skeletons are extracted to reconstruct unit cells, with bulk and shear moduli compared before and after reconstruction.
\textbf{b,} The 2,283 members of the \(p6mm\) F003 family and six representative cells (A--F) fitted to a common skeleton.
\textbf{c--f,} Tunable elastic responses within families sharing a common skeleton: Young's modulus efficiency spans 1.52--96.00\% in \(p6mm\) F003 (\textbf{c}); bulk-modulus efficiency exceeds 95\%, while shear-modulus efficiency spans 3.82--96.94\% in \(p6mm\) F001 (\textbf{d}); anisotropy spans \(2.61\times10^{-5}\)--\(3.49\times10^3\) in \(p2gg\) F038 (\textbf{e}); and bulk-modulus efficiency exceeds 95\%, while directional shear-modulus efficiency spans 0.77--95.05\% in \(p2mm\) F037 (\textbf{f}). Bars rank members by recomputed properties; dark bars indicate the five highlighted cells.
\textbf{g,h,} Soft-mode transitions induced by narrowing selected beams in \(p3\) F008 (\textbf{g}) and \(p4gm\) F019 (\textbf{h}). Top: four editing stages and corresponding beam widths relative to their initial values. Bottom: normalized stiffness eigenvalues, with dashed lines marking the soft-mode threshold.}
    \label{fig:property-and-mode-control}
\end{figure}

\subsection*{Geometric families and tunable elastic responses}

To uncover the geometric origins of diverse elastic responses, \textcolor[rgb]{0.00,0.00,0.00}{we extract features describing the material distribution and the distribution of beam centrelines for unit cells within each plane group. We apply principal component analysis separately to the two feature sets, combine the reduced features using weights, and identify candidate families by clustering the unit cells and merging geometrically similar clusters (Figure~\ref{fig:property-and-mode-control}a, \textbf{Supplementary Note~5, Section~5.1}). We represent the centreline of the solid phase as an editable skeleton of nodes and beams and fit this skeleton to family members while preserving its connectivity (see \textbf{Supplementary Note~5, Section~5.2} and \textbf{Supplementary Fig.~S9} for details of skeleton extraction and fitting). Figure~\ref{fig:property-and-mode-control}b shows six unit cells from the $p6mm$ F003 family that share a common skeleton. Finite element calculations on the fitted cells show that they exhibit different combinations of bulk, shear and tensile responses.}

\textcolor[rgb]{0.00,0.00,0.00}{Even within the same family, unit cells that share a geometric skeleton and have similar solid fractions can exhibit markedly different combinations of elastic properties} (Figure~\ref{fig:property-and-mode-control}c--f). Within the $p6mm$ F003 family, Young's modulus efficiency \textcolor[rgb]{0.00,0.00,0.00}{ranges from 1.52\% to 96.00\% among the configurations shown}. More notably, \textcolor[rgb]{0.00,0.00,0.00}{the 16 configurations selected from the $p6mm$ F001 family for a bulk-modulus efficiency of at least 95\% share a common skeleton, yet their shear-modulus efficiencies range from 3.82\% to 96.94\%. The nine configurations selected from the $p2mm$ F037 family using the same criterion also share a common skeleton. Their solid fractions range only from 22.7\% to 24.5\%, yet their directional shear-modulus efficiencies span 0.77\% to 95.05\%.} The $p2gg$ F038 family further spans a broad range of anisotropy, with its anisotropy index varying from $3.49\times10^3$ to $2.61\times10^{-5}$, covering responses from strongly anisotropic to nearly isotropic. These results demonstrate that related geometric architectures can exhibit markedly different elastic responses. In particular, \textcolor[rgb]{0.00,0.00,0.00}{at similar solid fractions, configurations that share a common skeleton can retain high bulk-modulus efficiency while exhibiting a wide range of shear responses, indicating that local geometric edits provide a means of selectively tuning elastic properties.} Additional examples \textcolor[rgb]{0.00,0.00,0.00}{of tuning single or multiple elastic properties} are provided in \textbf{Supplementary Fig.~S10}.

\textcolor[rgb]{0.00,0.00,0.00}{To examine how local geometric edits change the effective elastic response of a unit cell, we progressively narrow selected beam segments in two representative unit cells, one from the $p3$ F008 family and one from the $p4gm$ F019 family, and recompute the three eigenvalues of the effective stiffness matrix at each editing stage} (Figure~\ref{fig:property-and-mode-control}g,h). \textcolor[rgb]{0.00,0.00,0.00}{In the $p3$ F008 cell, several beam-width parameters vary together. In the $p4gm$ F019 cell, only the width of beam B02, identified in the figure, changes, while all other geometric parameters remain fixed. As the beam segments narrow, the number of normalized eigenvalues below the threshold increases successively from zero to three along both editing paths, yielding configurations with zero, one, two and three soft modes.} Further examples of \textcolor[rgb]{0.00,0.00,0.00}{tuning the number of soft modes on a common skeleton} are provided in \textbf{Supplementary Fig.~S11}. \textcolor[rgb]{0.00,0.00,0.00}{For the structures shown in Figure~\ref{fig:property-and-mode-control}b--h, readers can use the \textbf{Supplementary Interactive Atlas} (HTML) to edit node and beam parameters, observe changes in unit-cell geometry, and inspect the editing parameters and corresponding finite element results for each recorded configuration.}

\subsection*{Agent-guided multiscale design and component-level refinement}

\begin{figure}[p]
    \centering
    \includegraphics[width=.95\linewidth]{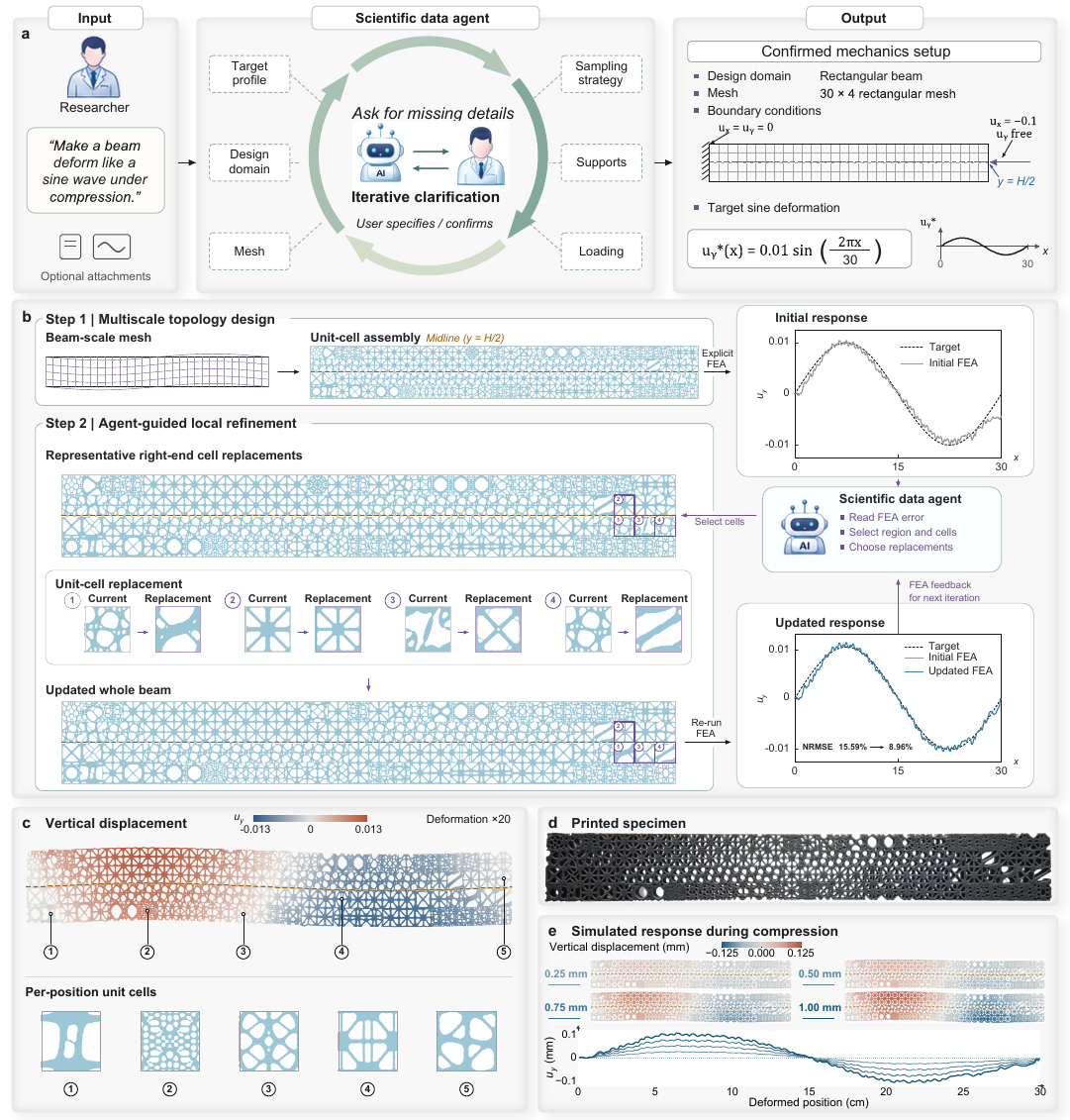}
    \caption[Application of the data agent to multiscale design.]{\textbf{Application of the data agent to multiscale design.}
\textbf{a,} The researcher specifies a sinusoidal vertical displacement profile along the beam midline under compression. The researcher and agent confirm the domain, discretization, boundary conditions, loading and sampling locations.
\textbf{b,} Unit cells are assembled to realize the design obtained by multiscale topology optimization. The agent compares the vertical midline displacement from whole-beam finite-element analysis with the target and autonomously selects replacement locations and unit cells. Four of the ten replacements are shown near the right end. The plots compare both designs with the same target. The root-mean-square (RMS) error, normalized by the RMS target displacement, decreases from 15.59\% to 8.96\% after refinement.
\textbf{c,} Refined beam with deformation magnified 20-fold. Colour shows vertical displacement, and the dashed line traces the deformed midline. Unit cells at the five marked locations are shown below.
\textbf{d,} Printed specimen of the refined heterogeneous beam.
\textbf{e,} Compression simulations at end shortenings of 0.25, 0.50, 0.75 and 1.00~mm. Upper maps show vertical displacement and deformed midlines (dashed), with axial displacement at true scale and vertical displacement magnified 20-fold. Lower curves show actual vertical midline displacement versus deformed axial position at each shortening.}
    \label{fig:multiscale-agent-design}
\end{figure}

To evaluate the use of the microstructure atlas in multiscale design, we consider a \textcolor[rgb]{0.00,0.00,0.00}{rectangular beam under axial compression whose vertical displacement along the beam midline is required to follow a prescribed sinusoidal profile} (Figure~\ref{fig:multiscale-agent-design}a). The researcher specifies the desired deformation in natural language, and the data agent iteratively clarifies the design domain, discretization, boundary conditions, loading and displacement sampling locations. The \textcolor[rgb]{0.00,0.00,0.00}{corresponding} target displacement is defined as
\begin{equation}
u_y^*(x)=0.01\sin\left(\frac{2\pi x}{30}\right). \nonumber
\end{equation}
This process translates a high-level design intent into a well-defined mechanical problem for subsequent multiscale optimization.

The design proceeds through homogenization-based topology optimization followed by \textcolor[rgb]{0.00,0.00,0.00}{unit-cell assembly to realize the optimized design} (Figure~\ref{fig:multiscale-agent-design}b). The initial macroscopic design is obtained using effective elastic properties and subsequently mapped to spatially distributed unit cells from the validated atlas. \textcolor[rgb]{0.00,0.00,0.00}{After assembling the unit cells, we compute the midline displacement by finite-element analysis of the entire beam and compare it with the prescribed target profile.} Although the initial design captures the overall target deformation, discrepancies remain between the simulated and prescribed displacement profiles, highlighting the limitations of relying solely on homogenized properties for finite-scale microstructural realization.

\textcolor[rgb]{0.00,0.00,0.00}{To address these discrepancies, the data agent uses displacement feedback from finite-element analysis of the entire beam to autonomously select both the locations requiring refinement and the replacement unit cells from the microstructure atlas. It then evaluates the updated layout by simulating the entire beam. Figure~\ref{fig:multiscale-agent-design}b compares the beam designs before and after local refinement. The two layouts differ at 10 unit-cell locations, four of which are shown near the right end of the beam. Both designs are simulated with the same material parameters, boundary conditions, end shortening and level of mesh refinement. Their vertical displacements are compared with the prescribed sinusoidal profile at the same sampling locations along the beam midline.} This feedback-driven refinement reduces the normalized root-mean-square error (NRMSE) of the \textcolor[rgb]{0.00,0.00,0.00}{vertical midline displacement relative to the target profile} from 15.59\% to 8.96\%, corresponding to a relative reduction of 42.5\%. \textcolor[rgb]{0.00,0.00,0.00}{The normalization uses the root-mean-square value of the target displacement (see Methods, Eq.~(4)).} The resulting \textcolor[rgb]{0.00,0.00,0.00}{vertical} displacement field and \textcolor[rgb]{0.00,0.00,0.00}{the} unit cells at five \textcolor[rgb]{0.00,0.00,0.00}{marked} locations are shown in Figure~\ref{fig:multiscale-agent-design}c.

\textcolor[rgb]{0.00,0.00,0.00}{We fabricate the refined heterogeneous beam as a printed specimen} (Figure~\ref{fig:multiscale-agent-design}d) \textcolor[rgb]{0.00,0.00,0.00}{and use finite-element simulations to examine the displacement response of the designed architecture at different amounts of end shortening} (Figure~\ref{fig:multiscale-agent-design}e). \textcolor[rgb]{0.00,0.00,0.00}{As the end shortening increases, the amplitude of the vertical midline displacement increases and the near-sinusoidal deformation profile becomes more pronounced. This example illustrates how the microstructure atlas can support component-level design and how finite-element feedback at the component scale can guide local unit-cell selection and refinement.} An additional multiscale design example based on an MBB beam\textcolor[rgb]{0.00,0.00,0.00}{, with compliance as the performance metric,} is provided in \textbf{Supplementary Fig.~S4e}.

\section*{Discussion}

The central contribution of this work is a shift from predefined computational tasks towards goal-directed scientific exploration. By coordinating geometric generation, structural retrieval, topology optimization and physical validation, the agent uses newly acquired evidence to adapt subsequent investigations. This transforms the structural atlas from a static collection of designs into an evolving resource for scientific discovery, while keeping physical validation grounded in numerical computation.

The resulting atlas reveals a rich landscape of attainable elastic properties, with geometric variations enabling distinct combinations of stiffness, anisotropy and deformation coupling. Particularly notable is the coexistence of high bulk-modulus efficiency with widely varying shear responses. Together with the observed Pareto frontiers and stability constraints, these findings show that geometric organization provides additional freedom for tailoring elasticity beyond material fraction and symmetry alone.
Geometric family analysis provides a link between this property diversity and underlying structural features. Related microstructures sharing common skeletons can exhibit markedly different elastic responses, while targeted local modifications can reshape their global stiffness spectra. This progression from structural comparison to geometric intervention provides a basis for developing interpretable design relationships, although their transferability across structural families remains to be established.

The framework further translates microstructural knowledge into component-level design through explicit structural realization and finite-element feedback. Agent-guided unit-cell replacement reduces the displacement NRMSE from 15.59\% to 8.96\%, demonstrating the value of linking macroscopic performance with microscale selection. Future advances will require quantitative benchmarking of autonomous exploration, controlled validation of geometric mechanisms, experimental characterization and extensions to three-dimensional and multiphysics systems. More broadly, this work connects autonomous discovery, interpretable mechanical knowledge and functional structural design.

\section*{Methods}

\subsection*{Symmetry-aware B-spline representation}

Periodic microstructures are represented by tensor-product cubic B-splines. \textcolor[rgb]{0.00,0.00,0.00}{The periodic spline field is} defined on a \(20\times20\) control-coefficient grid:
\begin{equation}
{\color[rgb]{0.00,0.00,0.00}
s(u,v)=\sum_{(i,j)\in\mathbb{Z}^2}
c_{ij}\,B_3(N_u u-i)\,B_3(N_v v-j),}
\end{equation}
\textcolor[rgb]{0.00,0.00,0.00}{where \(B_3\) is the uniform cubic B-spline basis function and \(N_u=N_v=20\). The control coefficients \(c_{ij}\) are extended periodically in both lattice directions, so that \(c_{i+N_u,j}=c_{i,j+N_v}=c_{ij}\). The fractional coordinates \((u,v)\) correspond to the physical position \(\mathbf{x}=u\mathbf{a}_1+v\mathbf{a}_2\), where \(\mathbf{a}_1\) and \(\mathbf{a}_2\) are the unit-cell basis vectors. We write \(s_0(\mathbf{x})=s(u,v)\).}

Crystallographic symmetry is imposed through group averaging. \textcolor[rgb]{0.00,0.00,0.00}{Let \(G\) be the prescribed plane group, \(T\) the subgroup of whole-cell translations, and \(\mathcal{H}=T\backslash G\) the corresponding finite quotient group. The symmetry-averaged field is}
\begin{equation}
{\color[rgb]{0.00,0.00,0.00}
\Phi(\mathbf{x})=\frac{1}{|\mathcal{H}|}
\sum_{C\in\mathcal{H}}F_C(\mathbf{x}),}
\end{equation}
\textcolor[rgb]{0.00,0.00,0.00}{where \(F_C(\mathbf{x})=s_0(g(\mathbf{x}))\) for any representative \(g\) of the coset \(C\).} The solid--void interface is extracted using an isocontour threshold of \(\eta=0.5\), followed by periodic assembly. This representation is used consistently for structural generation and geometric modification across all 17 plane groups. Further details of the spline construction and symmetry operations are provided in \textbf{Supplementary Notes~1 and~2} and \textbf{Supplementary Fig.~S1}.

\subsection*{Agentic exploration and data acquisition}

An AI agent coordinates goal-directed exploration based on researcher-defined property targets and the existing structure--property atlas. It identifies underexplored regions and selects among three operations: structural retrieval, coefficient-based geometric perturbation, and topology optimization. Retrieval provides existing structural candidates, whereas geometric perturbation explores local variations and topology optimization generates alternative configurations when local exploration is insufficient. Generated candidates undergo geometric screening and finite element evaluation. Validated structures are incorporated into the atlas, and the agent updates subsequent exploration strategies based on property-space coverage and remaining target gaps. Details of the exploration strategies and workflow are provided in Supplementary Note 3 and Supplementary Fig. S4.

\subsection*{Finite element homogenization and mechanical characterization}

Candidate microstructures are evaluated through finite element analysis and periodic homogenization under plane-stress assumptions. The material distribution and solid fraction are evaluated at a resolution of \(480\times480\). The effective elastic tensor is used to calculate bulk and shear moduli, directional Young's moduli, Poisson's ratios, and anisotropy indices. Mechanical efficiencies are normalized against the corresponding theoretical bounds, including the Hashin--Shtrikman, Allaire--Kohn, and Voigt bounds. Further details of the homogenization procedure and mechanical property calculations are provided in \textbf{Supplementary Note~2}.

The three normalized stiffness eigenvalues are used to characterize soft mechanical responses:
\begin{equation}
\hat{\mu}_i=\frac{\mu_i}{E_s},
\qquad i=1,2,3,
\end{equation}
where \(\mu_i\) denotes a stiffness eigenvalue and \(E_s\) is the Young's modulus of the solid constituent. Eigenvalues below \(10^{-3}\) are classified as soft modes.

\subsection*{Geometric family analysis and mechanical discovery}

Microstructures are grouped into geometric families according to the similarity of their material distributions and beam centrelines. Geometric feature vectors and principal component analysis are used to characterize structural similarities. For selected families, common geometric skeletons are extracted and fitted to reconstruct representative unit cells. Their geometric fidelity and elastic properties are evaluated through finite element homogenization. Details of geometric feature extraction, family identification, and skeleton reconstruction are provided in Supplementary Note 5, Sections 5.1 and 5.2.

To investigate the influence of local geometry, selected beam segments are progressively narrowed, and the resulting elastic properties and stiffness eigenvalue spectra are recomputed. Changes in the number of soft modes are used to characterize the effects of local modifications on global mechanical responses. Additional examples of geometric interventions are provided in Supplementary Figs. S10 and S11.

\subsection*{Microstructure-informed structural design}

Component-level design combines homogenization-based topology optimization, explicit microstructure assembly, and finite element feedback. Macroscopic topology optimization first determines the material distribution, which is subsequently realized using unit cells retrieved from the validated atlas. The assembled component is evaluated under prescribed loading and boundary conditions. Discrepancies between the simulated and target displacement fields are quantified using the normalized root-mean-square error ($Q_\mathrm{NRMSE}$) \textcolor[rgb]{0.00,0.00,0.00}{(see Eq.~(\ref{eq:beam-midline-nrmse}))}.
\begin{equation}
\label{eq:beam-midline-nrmse}
{\color[rgb]{0.00,0.00,0.00}
Q_\mathrm{NRMSE}=
\frac{\sqrt{\frac{1}{n}\sum_{i=1}^{n}
\left(u_{y,i}-u_{y,i}^{*}\right)^2}}
{\sqrt{\frac{1}{n}\sum_{i=1}^{n}
\left(u_{y,i}^{*}\right)^2}}.}
\end{equation}
\textcolor[rgb]{0.00,0.00,0.00}{Here, \(n\) is the number of sampling points along the undeformed beam midline (\(n=301\) in Figure~\ref{fig:multiscale-agent-design}b), and \(u_{y,i}\) and \(u_{y,i}^{*}\) are the finite-element and target vertical displacements, respectively, at the \(i\)th sampling point. The NRMSE is reported as a percentage.}

Based on the simulation feedback, the agent identifies regions for refinement, selects alternative unit cells, and evaluates updated configurations through repeated finite element simulations. An additional multiscale design example using an MBB beam is provided in \textbf{Supplementary Fig.~S4e}.

\bibliography{sample}

\noindent\textbf{Competing interests}\\
The authors declare no competing interests. \\

\end{document}


\hypersetup{linkcolor=teal!55!black,citecolor=teal!55!black,urlcolor=teal!55!black}
\ifdefined\NoteOneReview\else
\begingroup
\thispagestyle{empty}
\setstretch{1.12}
\setlength{\parindent}{0pt}

\vspace*{0.055\textheight}

\begin{center}
    {\Large Supplementary Information for\par}
    \vspace{0.7em}
    {\LARGE\itshape
     Agentic Discovery of Mechanical Metamaterials\\[0.2em]
     via Symmetry-aware Spline Representations\par}
\end{center}

\vspace{2em}

{\large\bfseries This Supplementary Information includes\par}

\begin{itemize}
    \setlength{\itemsep}{0.35em}
    \setlength{\parsep}{0pt}

    \item \hyperref[note:si_one]{Supplementary Note~1.}
    Construction of periodic microstructures with plane-group symmetry

    \item \hyperref[note:si_two]{Supplementary Note~2.}
    Discrete representation, elastic properties and dataset construction

    \item \hyperref[note:si_three]{Supplementary Note~3.}
    A data agent for task-specific microstructure design

    \item \hyperref[note:si_four]{Supplementary Note~4.}
    Elastic property distributions and multifunctional microstructures
    in the expanded dataset

    \item \hyperref[note:si_five]{Supplementary Note~5.}
    Geometric families and control of elastic properties through local edits
\end{itemize}

\noindent
Supplementary Figs.~S1--S11, Supplementary Tables~S1--S2
and Supplementary References.

\vspace{1.4em}

{\large\bfseries Additional Supplementary Files\par}

\begin{itemize}
    \setlength{\itemsep}{0.35em}
    \setlength{\parsep}{0pt}

    \item \textbf{Screened initial dataset.}
    The dataset contains 868,348 unit-cell records that passed geometric
    screening. Each record includes the plane group, solid fraction and
    effective elastic properties of the unit cell.

    \item \textbf{Data added by the agent.}
    The agent added 13,592 unit-cell records to the property map in
    Fig.~1b of the main text, including 1,169 in the target region R1.

    \item \textbf{Interactive HTML atlas and supporting data.}
    Readers can interactively edit the nodes and beams of a skeleton to
    visualize changes in unit-cell geometry and inspect the elastic
    properties calculated for each recorded frame (main-text Fig.~4b--h
    and Supplementary Figs.~S9c--e, S10a--j and S11a--f).
\end{itemize}

\clearpage
\endgroup
\fi

\renewcommand{\thefigure}{S\arabic{figure}}
\renewcommand{\thetable}{S\arabic{table}}
\newcommand{\PlaceSupplementaryFigure}[2]{%
  \begin{figure}[p]
    \centering
    \includegraphics[
      width=\linewidth,
      height=0.86\textheight,
      keepaspectratio
    ]{#2}
    \caption*{\textbf{Supplementary Fig.~#1.}}
  \end{figure}
  \clearpage
}

\begingroup
\setstretch{1.12}
\setlength{\parindent}{1em}
\setlength{\parskip}{2pt}
\captionsetup{font=small,justification=raggedright,singlelinecheck=false}
\renewcommand{\theequation}{S\arabic{equation}}
\setcounter{equation}{0}
\section*{\raggedright Supplementary Note 1. Construction of periodic\\microstructures with plane-group symmetry}
\label{note:si_one}
\subsection*{1.1\quad Plane groups}
A plane group is the group of isometries that preserve a periodic pattern in the plane. Patterns with two independent translation periods fall into 17 plane-group types~\cite{si_plane_groups}. The same classification applies to crystal lattices, woven fabrics and tilings. In a mechanical metamaterial, the repeating pattern is the arrangement of solid and void within a unit cell~\cite{si_chen,si_hendriks}.

\hyperref[fig:si_geometry]{\textbf{Supplementary Fig.~\ref*{fig:si_geometry}a}} illustrates four operations. A translation repeats the cell along a lattice vector. A rotation turns the pattern about a fixed point. A reflection takes its mirror image across a line, and a glide reflection combines that reflection with a translation along the line. We prescribe a plane group and require each of its operations to map solid to solid and void to void. In this note, we use a common spline representation to construct periodic unit cells with the prescribed symmetry of any of the 17 plane groups.

\begin{figure}[!ht]
\centering
\includegraphics[width=\linewidth,keepaspectratio]{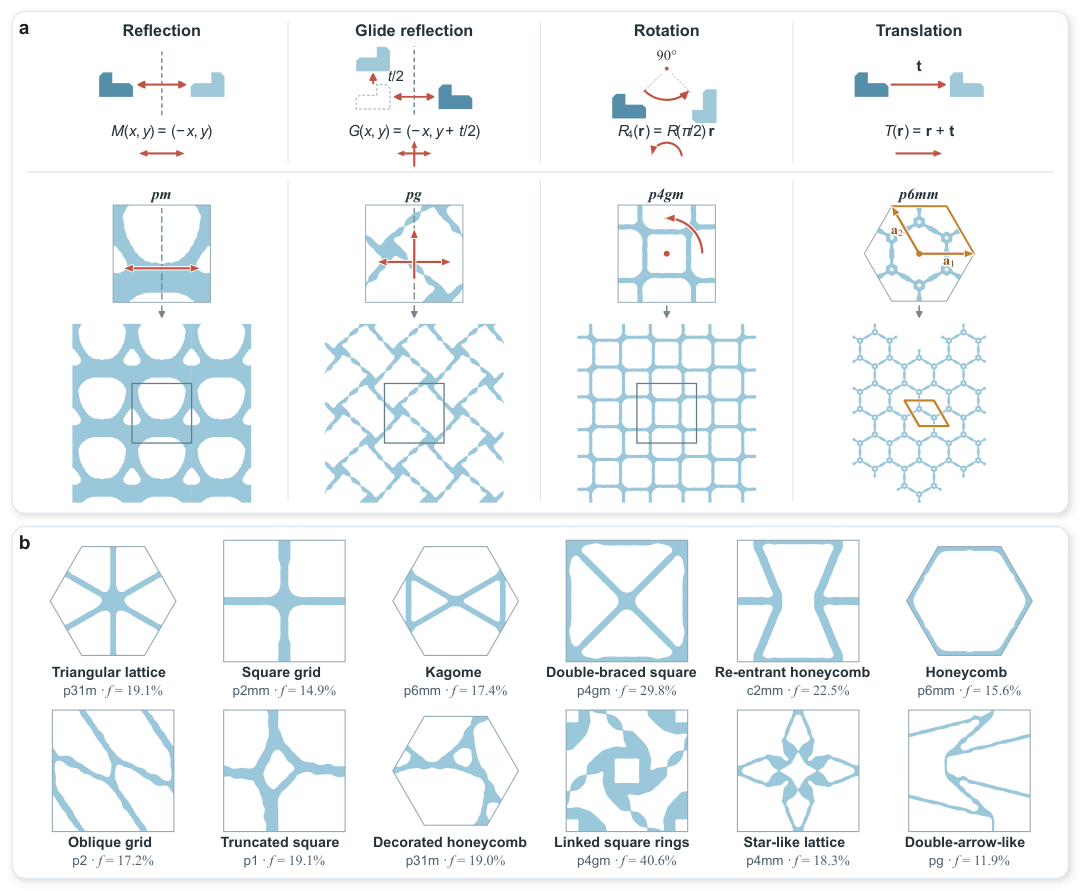}
\caption{\textbf{Supplementary Fig.~\thefigure. Plane-group symmetry operations and unit cells generated by the spline construction.}
\textbf{a}, Reflection, glide reflection, rotation and translation, illustrated with the same asymmetric motif.For the rotation, \(\mathbf r\) is the position vector measured from the rotation centre, and \(R(\theta)\) is the matrix for a counterclockwise rotation through an angle \(\theta\). Below each operation are a representative unit cell and its periodic tiling. For \(p6mm\), the arrows indicate the two cell vectors and the rhombus outlines one repeat cell.
\textbf{b}, Twelve unit cells from nine prescribed plane groups, including examples of classical lattice motifs. Labels give the motif, plane group and solid fraction \(f\).}
\label{fig:si_geometry}
\end{figure}
\clearpage
\subsection*{1.2\quad Fractional coordinates and the periodic tensor-product spline field}
Fix an origin in the physical plane and choose the two linearly independent cell vectors \(\mathbf a_1,\mathbf a_2\) listed in \hyperref[tab:si_groups]{\textbf{Supplementary Table~\ref*{tab:si_groups}}}. With \(\mathbf L=[\,\mathbf a_1\ \mathbf a_2\,]\), a point with fractional coordinates \(\boldsymbol\xi=(u,v)^{\mathsf T}\) has physical position
\begin{equation}
\mathbf x=\mathbf L\boldsymbol\xi=u\mathbf a_1+v\mathbf a_2,
\qquad \boldsymbol\xi=\mathbf L^{-1}\mathbf x .
\label{eq:si_coord}
\end{equation}
The half-open square \([0,1)^2\) in parameter space maps to the physical unit cell \(\{u\mathbf a_1+v\mathbf a_2\mid 0\le u,v<1\}\). We take both cell edges to have unit length. For groups 1--12, \(\mathbf a_1=(1,0)^{\mathsf T}\) and \(\mathbf a_2=(0,1)^{\mathsf T}\). For groups 13--17, \(\mathbf a_1=(1,0)^{\mathsf T}\) and \(\mathbf a_2=(-1/2,\sqrt{3}/2)^{\mathsf T}\), giving a rhombus with an interior angle of \(120^\circ\). In both cases the spline is defined on the parameter plane.
\begin{table}[!ht]
\centering
\captionsetup{labelformat=empty,position=top}
\caption{\textbf{Supplementary Table~\thetable. Unit cells and symmetry generators used for the 17 plane groups.}}
\label{tab:si_groups}
\begingroup
\small
\setlength{\tabcolsep}{6pt}
\definecolor{siAone}{HTML}{146A79}
\definecolor{siAtwo}{HTML}{A84913}
\newcommand{\sivectors}[3]{\begin{tikzpicture}[x=6mm,y=6mm,baseline=(rowbase),
  edgevector/.style={->,>=stealth,line width=.8pt}]
  \path[use as bounding box] (-.55,-.12) rectangle (1.06,1.12);
  \coordinate (rowbase) at (0,.37);
  \draw[gray!68,line width=.45pt] (0,0)--(1,0)--({1+#1},#2)--(#1,#2)--cycle;
  \draw[edgevector,siAone] (0,0)--(1,0);
  \draw[edgevector,siAtwo] (0,0)--(#1,#2);
  \ifnum#3=1\relax
    \fill[black!80] (.5,.5) circle[radius=1.15pt];
  \fi
\end{tikzpicture}}
\newcommand{\sirect}{\sivectors{0}{1}{0}}
\newcommand{\sicentred}{\sivectors{0}{1}{1}}
\newcommand{\sirhomb}{\sivectors{-.5}{.8660254}{0}}
\begin{tabularx}{\linewidth}{@{}c l l c >{\raggedright\arraybackslash}X c@{}}
\toprule
\textbf{No.} & \textbf{Group} & \textbf{Lattice type} & \textbf{Cell vectors} & \textbf{Generators} & \textbf{\(\lvert\mathcal H\rvert\)}\\
\midrule
1 & \(p1\) & Oblique & \sirect & --- & 1 \\
2 & \(p2\) & Oblique & \sirect & \((-u,-v)\) & 2 \\
\addlinespace[2pt]
3 & \(pm\) & Primitive rectangular & \sirect & \((-u,v)\) & 2 \\
4 & \(pg\) & Primitive rectangular & \sirect & \((-u,v+\tfrac12)\) & 2 \\
5 & \(cm\) & Centred rectangular & \sicentred & \((-u,v) ,\; (u+\tfrac12,v+\tfrac12)\) & 4 \\
6 & \(p2mm\) & Primitive rectangular & \sirect & \((-u,v) ,\; (u,-v)\) & 4 \\
7 & \(p2mg\) & Primitive rectangular & \sirect & \((-u+\tfrac12,v) ,\; (u+\tfrac12,-v)\) & 4 \\
8 & \(p2gg\) & Primitive rectangular & \sirect & \((-u+\tfrac12,v+\tfrac12) ,\; (u+\tfrac12,-v+\tfrac12)\) & 4 \\
9 & \(c2mm\) & Centred rectangular & \sicentred & \((-u,v) ,\; (u,-v) ,\; (u+\tfrac12,v+\tfrac12)\) & 8 \\
\addlinespace[2pt]
10 & \(p4\) & Square & \sirect & \((-v,u)\) & 4 \\
11 & \(p4mm\) & Square & \sirect & \((-v,u) ,\; (-u,v)\) & 8 \\
12 & \(p4gm\) & Square & \sirect & \((-v,u) ,\; (-u+\tfrac12,v+\tfrac12)\) & 8 \\
\addlinespace[2pt]
13 & \(p3\) & Hexagonal & \sirhomb & \((-v,u-v)\) & 3 \\
14 & \(p3m1\) & Hexagonal & \sirhomb & \((-v,u-v) ,\; (-v,-u)\) & 6 \\
15 & \(p31m\) & Hexagonal & \sirhomb & \((-v,u-v) ,\; (v,u)\) & 6 \\
16 & \(p6\) & Hexagonal & \sirhomb & \((u-v,u)\) & 6 \\
17 & \(p6mm\) & Hexagonal & \sirhomb & \((u-v,u) ,\; (v,u)\) & 12 \\
\bottomrule
\end{tabularx}
\par\smallskip
\raggedright
\noindent The arrows show the cell vectors \(\mathbf a_1\) (teal) and \(\mathbf a_2\) (orange) used to define the fractional coordinates \((u,v)\). For \(cm\) and \(c2mm\), the dot marks the additional lattice point at \((\tfrac12,\tfrac12)\). The \textbf{Generators} column gives, in fractional coordinates, the images of \((u,v)\) under the chosen representatives of the generators of the corresponding plane group. Translations by either cell vector are understood throughout. The last column counts distinct symmetry operations modulo translations by \(m\mathbf a_1+n\mathbf a_2\), where \(m,n\in\mathbb Z\).
\par\endgroup
\end{table}
\clearpage

\setlength{\abovedisplayskip}{6pt plus 1pt minus 1pt}\setlength{\belowdisplayskip}{6pt plus 1pt minus 1pt}
Write \(t_+=\max\{t,0\}\). The uniform cubic B-spline on integer knots is
\begin{equation}
B_3(t)=\frac{1}{6}\sum_{k=0}^{4}(-1)^k\binom{4}{k}(t-k)_+^3 .
\label{eq:si_basis}
\end{equation}
Its support is \([0,4]\), it is strictly positive on \((0,4)\), and its integer translates form a partition of unity: \(\sum_{i\in\mathbb Z}B_3(t-i)=1\) for every \(t\in\mathbb R\)~\cite[Eqs.~(12)--(15)]{si_pitolli}.

Choose positive integers \(N_u,N_v\) and prescribe \(N_uN_v\) scalar coefficients \(c_{r_u,r_v}\in[0,1]\), with \(0\le r_u<N_u\) and \(0\le r_v<N_v\). We use \(N_u=N_v=20\). Each integer pair has a unique representation \((r_u+kN_u,r_v+\ell N_v)\) with \(r_u,r_v\) in these ranges and \(k,\ell\in\mathbb Z\). Setting \(c_{r_u+kN_u,r_v+\ell N_v}=c_{r_u,r_v}\) thus defines the coefficients on all of \(\mathbb Z^2\). The tensor-product spline field is
\begin{equation}
s(u,v)=\sum_{(i,j)\in\mathbb Z^2}c_{ij}\,B_3(N_u u-i)\,B_3(N_v v-j).
\label{eq:si_spline}
\end{equation}

The sum in Eq.~\eqref{eq:si_spline} is well defined at every point \((u,v)\in\mathbb R^2\) because the cubic B-spline \(B_3\) has compact support. For fixed \((u,v)\), the product \(B_3(N_u u-i)\,B_3(N_v v-j)\) can be nonzero only if
\[
N_u u-4 < i < N_u u
\qquad\text{and}\qquad
N_v v-4 < j < N_v v .
\]
Each open interval has length four and contains at most four integers, so at most \(16\) terms contribute to \(s(u,v)\).

These basis products are nonnegative. Since the integer translates of \(B_3\) form a partition of unity, their sum is
\[
\sum_{(i,j)\in\mathbb Z^2} B_3(N_u u-i)\,B_3(N_v v-j)
=
\left(\sum_{i\in\mathbb Z} B_3(N_u u-i)\right)
\left(\sum_{j\in\mathbb Z} B_3(N_v v-j)\right)
=1 .
\]
Thus \(s(u,v)\) is a convex combination of the control coefficients. Since the coefficients are extended periodically from the \(N_u\times N_v\) control grid and each lies in \([0,1]\), it follows that
\[
0
\le \min_{\substack{0\le r_u<N_u\\0\le r_v<N_v}} c_{r_u,r_v}
\le s(u,v)
\le \max_{\substack{0\le r_u<N_u\\0\le r_v<N_v}} c_{r_u,r_v}
\le 1
\qquad\text{for all } (u,v)\in\mathbb R^2 .
\]
\noindent\textbf{Proposition 1 (periodicity of the spline field).}
For every \((u,v)\in\mathbb R^2\) and \((m,n)\in\mathbb Z^2\), \(s(u+m,v+n)=s(u,v)\).

\begin{proof}
Substitute the translated coordinates into Eq.~\eqref{eq:si_spline}. In the third line below set \(p=i-mN_u\) and \(q=j-nN_v\). This change of indices is a bijection on \(\mathbb Z^2\), and the sum has finite support at the point under consideration. Hence
\begin{equation}
\begin{aligned}
s(u+m,v+n)
 &=\sum_{i,j\in\mathbb Z}c_{ij} B_3\bigl(N_u(u+m)-i\bigr)B_3\bigl(N_v(v+n)-j\bigr)\\
 &=\sum_{i,j\in\mathbb Z}c_{ij} B_3\bigl(N_u u-(i-mN_u)\bigr)B_3\bigl(N_v v-(j-nN_v)\bigr)\\
 &=\sum_{p,q\in\mathbb Z}c_{p+mN_u,\,q+nN_v} B_3(N_u u-p)B_3(N_v v-q)\\
 &=\sum_{p,q\in\mathbb Z}c_{pq}B_3(N_u u-p)B_3(N_v v-q)\\
 &=s(u,v).
\end{aligned}
\label{eq:si_period}
\end{equation}
The penultimate equality uses the periodic extension of the coefficients.
\end{proof}

To express this periodicity in physical coordinates, write \(s(\boldsymbol\xi)=s(u,v)\) and define \(s_0(\mathbf x)=s(\mathbf L^{-1}\mathbf x)\). The cell vectors generate the lattice
\[
\Lambda=\{m\mathbf a_1+n\mathbf a_2\mid (m,n)\in\mathbb Z^2\}.
\]
Take any \(\boldsymbol\lambda=\mathbf L\mathbf m\in\Lambda\), with \(\mathbf m=(m,n)^{\mathsf T}\). Equation~\eqref{eq:si_period} gives
\[
s_0(\mathbf x+\boldsymbol\lambda)
=s(\mathbf L^{-1}\mathbf x+\mathbf m)
=s(\mathbf L^{-1}\mathbf x)=s_0(\mathbf x).
\]
Thus every \(\boldsymbol\lambda\in\Lambda\) is a period of the physical field.

\subsection*{1.3\quad Averaging over plane-group operations}
\setlength{\abovedisplayskip}{6pt plus 1pt minus 1pt}\setlength{\belowdisplayskip}{6pt plus 1pt minus 1pt}
Let \(G\) be the prescribed plane group. We write \(gh\) for composition in the order \((gh)(\mathbf x)=g(h(\mathbf x))\). In physical coordinates an element \(g\in G\) acts as \(g(\mathbf x)=\mathbf R_g\mathbf x+\mathbf d_g\), with \(\mathbf R_g^{\mathsf T}\mathbf R_g=\mathbf I\). Let \(\boldsymbol\xi\) and \(\boldsymbol\xi'\) be the fractional coordinates of a point and its image under \(g\). The image has physical position \(g(\mathbf L\boldsymbol\xi)=\mathbf L\boldsymbol\xi'\), so
\begin{equation}
\begin{aligned}
\mathbf L\boldsymbol\xi' &=\mathbf R_g\mathbf L\boldsymbol\xi+\mathbf d_g,\\
\boldsymbol\xi' &=(\mathbf L^{-1}\mathbf R_g\mathbf L)\boldsymbol\xi+\mathbf L^{-1}\mathbf d_g.
\end{aligned}
\label{eq:si_action}
\end{equation}
The generators in \hyperref[tab:si_groups]{\textbf{Supplementary Table~\ref*{tab:si_groups}}} are given in these fractional coordinates. For example, the glide reflection \((u,v)\mapsto(-u,v+1/2)\) for \(pg\) takes \(u\mathbf a_1+v\mathbf a_2\) to \(-u\mathbf a_1+(v+1/2)\mathbf a_2\). Below, \(g\) acts on points in the physical plane.

For \(\boldsymbol\lambda\in\Lambda\), define the translation \(\tau_{\boldsymbol\lambda}(\mathbf x)=\mathbf x+\boldsymbol\lambda\). These translations form the subgroup \(T=\{\tau_{\boldsymbol\lambda}\mid\boldsymbol\lambda\in\Lambda\}\) of \(G\). Write \(\mathcal H=T\backslash G=\{Tg\mid g\in G\}\) for the set of right cosets. For \(g,g'\in G\),
\[
Tg'=Tg\ \Longleftrightarrow\ g'g^{-1}\in T
\ \Longleftrightarrow\ g'=\tau_{\boldsymbol\lambda}\circ g
\quad\text{for some }\boldsymbol\lambda\in\Lambda .
\]
Proposition~1 therefore gives the same field value for both representatives,
\[
s_0(g'(\mathbf x))=s_0(g(\mathbf x)+\boldsymbol\lambda)=s_0(g(\mathbf x)).
\]

For each plane group and choice of cell in \hyperref[tab:si_groups]{\textbf{Supplementary Table~\ref*{tab:si_groups}}}, there are finitely many distinct operations modulo whole-cell translations~\cite{si_plane_groups}. Their number, \(|\mathcal H|=[G:T]\), is given in the last column.
For \(C\in\mathcal H\), set \(F_C(\mathbf x)=s_0(g(\mathbf x))\) with any \(g\in C\). As shown above, this value is independent of the representative. Define the averaged field by
\begin{equation}
\Phi(\mathbf x)=\frac{1}{|\mathcal H|}\sum_{C\in\mathcal H}F_C(\mathbf x).
\label{eq:si_average}
\end{equation}

\noindent\textbf{Proposition 2 (plane-group invariance).}
For every \(h\in G\) and every \(\mathbf x\in\mathbb R^2\), \(\Phi(h(\mathbf x))=\Phi(\mathbf x)\).

\begin{proof}
Fix \(h\in G\). Right multiplication of all elements of \(C=Tg\) by \(h\) gives the right coset \(Ch=\{(\tau g)h\mid\tau\in T\}=T(gh)\). We show that as \(C\) runs through \(\mathcal H\), each right coset occurs exactly once as \(Ch\).

First, suppose \(T(g_1h)=T(g_2h)\). Then \(g_1h\in T(g_2h)\), so \(g_1h=\tau g_2h\) for some \(\tau\in T\). Multiplying both sides on the right by \(h^{-1}\) gives \(g_1=\tau g_2\), and hence \(Tg_1=Tg_2\). Distinct cosets therefore have distinct images.

Next, let \(D=Tk\) be any right coset. Taking \(C=T(kh^{-1})\) gives \(Ch=T((kh^{-1})h)=Tk=D\). Thus every right coset occurs, and \(D=Ch\) is a valid change of index.

If \(g\in C\), then \(gh\in Ch\), so \(F_C(h(\mathbf x))=s_0(g(h(\mathbf x)))=s_0((gh)(\mathbf x))=F_{Ch}(\mathbf x)\). Substitution in Eq.~\eqref{eq:si_average} now gives
\begin{equation}
\begin{aligned}
\Phi(h(\mathbf x))
 &=\frac{1}{|\mathcal H|}\sum_{C\in\mathcal H}F_C(h(\mathbf x))\\
 &=\frac{1}{|\mathcal H|}\sum_{C\in\mathcal H}F_{Ch}(\mathbf x)\\
 &=\frac{1}{|\mathcal H|}\sum_{D\in\mathcal H}F_D(\mathbf x)=\Phi(\mathbf x).
\end{aligned}
\label{eq:si_invariance}
\end{equation}
In particular, taking \(h=\tau_{\boldsymbol\lambda}\) gives \(\Phi(\mathbf x+\boldsymbol\lambda)=\Phi(\mathbf x)\) for every \(\boldsymbol\lambda\in\Lambda\).
\end{proof}

\subsection*{1.4\quad Symmetry of the solid and void regions}
At the threshold \(\eta=0.5\), define the solid region by \(\Omega_{\mathrm s}=\{\mathbf x\in\mathbb R^2\mid\Phi(\mathbf x)>\eta\}\) and the void by \(\Omega_{\mathrm v}=\mathbb R^2\setminus\Omega_{\mathrm s}\). The indicator of the solid phase is
\begin{equation}
\chi(\mathbf x)=\mathbf 1_{(\eta,\infty)}\bigl(\Phi(\mathbf x)\bigr).
\label{eq:si_indicator}
\end{equation}
Thus, \(\chi(\mathbf x)=1\) where \(\Phi(\mathbf x)>\eta\), and \(\chi(\mathbf x)=0\) elsewhere.

\noindent\textbf{Corollary.}
Every \(h\in G\) preserves both phases: \(h(\Omega_{\mathrm s})=\Omega_{\mathrm s}\) and \(h(\Omega_{\mathrm v})=\Omega_{\mathrm v}\).

\begin{proof}
By Proposition~2, at every \(\mathbf x\in\mathbb R^2\),
\begin{equation}
\chi(h(\mathbf x))
=\mathbf 1_{(\eta,\infty)}\bigl(\Phi(h(\mathbf x))\bigr)
=\mathbf 1_{(\eta,\infty)}\bigl(\Phi(\mathbf x)\bigr)
=\chi(\mathbf x).
\label{eq:si_threshold}
\end{equation}
If \(\mathbf x\in\Omega_{\mathrm s}\), then \(\chi(\mathbf x)=1\), so \(\chi(h(\mathbf x))=1\) and \(h(\Omega_{\mathrm s})\subseteq\Omega_{\mathrm s}\). Applying the same inclusion to \(h^{-1}\) gives \(h^{-1}(\Omega_{\mathrm s})\subseteq\Omega_{\mathrm s}\). Taking the image under \(h\) yields the reverse inclusion. Thus \(h(\Omega_{\mathrm s})=\Omega_{\mathrm s}\). Since \(h\) is a bijection of the plane, it also preserves the complement \(\Omega_{\mathrm v}\). Finally, taking \(h=\tau_{m\mathbf a_1+n\mathbf a_2}\) in Eq.~\eqref{eq:si_threshold} gives
\begin{equation}
\chi(\mathbf x+m\mathbf a_1+n\mathbf a_2)=\chi(\mathbf x)
\qquad ((m,n)\in\mathbb Z^2).
\label{eq:si_tiling}
\end{equation}
\end{proof}
For any of the 17 prescribed plane groups, the construction yields a periodic microstructure that preserves every symmetry operation of the group. The geometries obtained with this spline representation include the classical triangular, square, kagome and honeycomb lattices shown in \hyperref[fig:si_geometry]{\textbf{Supplementary Fig.~\ref*{fig:si_geometry}b}}.

\ifdefined\NoteOneReview\else
\clearpage
\section*{\raggedright Supplementary Note 2. Discrete representation, elastic properties and dataset construction}\label{note:si_two}
\hyperref[note:si_one]{\textbf{Supplementary Note~1}} describes how to construct periodic microstructures with prescribed plane-group symmetry. For a given set of spline coefficients, group averaging produces a symmetric continuous field. Thresholding this field separates solid from void and defines the unit-cell geometry. To calculate its elastic properties, we sample the field on a regular grid in parameter space and apply periodic homogenization to the corresponding physical cell. We use this representation for both forward random sampling and inverse topology optimization. The dataset comprises the cells that pass geometric screening and their calculated properties.

\subsection*{2.1\quad From spline coefficients to a binary unit cell}\label{sec:si2_grid}
Divide each coordinate interval of the unit parameter domain into \(n\) equal parts. Let \(p\) and \(q\) index grid element \(e\) along \(u\) and \(v\), respectively, and let \(\mathbf a_1,\mathbf a_2\) denote the physical cell vectors. The fractional coordinates and the physical position of the element centre are
\begin{equation}
(u_e,v_e)=\left(\frac{p-\tfrac12}{n},\,\frac{q-\tfrac12}{n}\right),\qquad
\mathbf x_e=u_e\mathbf a_1+v_e\mathbf a_2,\qquad p,q=1,\ldots,n .
\label{eq:si2_centres}
\end{equation}
Write \(\mathbf L=[\,\mathbf a_1\ \mathbf a_2\,]\) and \(\boldsymbol\xi_e=(u_e,v_e)^{\mathsf T}\). As in \hyperref[note:si_one]{\textbf{Supplementary Note~1}}, choose one representative \(g_h\) from each of the \(m=|\mathcal H|\) cosets used in the group average. In physical coordinates, \(g_h(\mathbf x)=\mathbf R_{g_h}\mathbf x+\mathbf d_{g_h}\), with orthogonal matrix \(\mathbf R_{g_h}\) and translation vector \(\mathbf d_{g_h}\). By Eq.~\eqref{eq:si_action}, the image of the element centre has fractional coordinates
\[
\begin{pmatrix}u_e^{(h)}\\v_e^{(h)}\end{pmatrix}
=\mathbf L^{-1}g_h(\mathbf x_e)
=\mathbf L^{-1}\mathbf R_{g_h}\mathbf L\,\boldsymbol\xi_e+\mathbf L^{-1}\mathbf d_{g_h} .
\]
Averaging the periodic spline \(s(u,v)\) over these images gives the symmetric field value \(\Phi_e\). The solid-phase indicator \(\chi_e\) follows from the threshold in Eq.~\eqref{eq:si_indicator} of \hyperref[note:si_one]{\textbf{Supplementary Note~1}},
\begin{equation}
\Phi_e=\frac1m\sum_{h=1}^{m}s\bigl(u_e^{(h)},v_e^{(h)}\bigr),\qquad
\chi_e=
\begin{cases}
1,&\Phi_e>0.5,\\
0,&\Phi_e\le 0.5 .
\end{cases}
\label{eq:si2_mask}
\end{equation}
Let \(\mathbf C=(c_{r_u,r_v})\) denote the \(20\times20\) matrix of control coefficients and \(\mathbf c=\operatorname{vec}(\mathbf C)\) its column-wise vectorization. From Eq.~\eqref{eq:si_spline}, the weight of \(c_{r_u,r_v}\) at \((u,v)\) is \(b_{r_u}(u)b_{r_v}(v)\), where
\[
b_{r_u}(u)=\sum_{k\in\mathbb Z}B_3(20u-r_u-20k),\qquad r_u=0,\ldots,19 .
\]
Averaging this weight over the \(m\) images gives a linear map from the coefficients to the field values at all \(N=n^2\) element centres,
\begin{equation}
\boldsymbol\Phi=\mathbf B\mathbf c,\qquad
B_{e,\,1+r_u+20r_v}=\frac1m\sum_{h=1}^{m} b_{r_u}(u_e^{(h)})\,b_{r_v}(v_e^{(h)}),
\qquad 0\le r_u,r_v<20 .
\label{eq:si2_map}
\end{equation}
Row \(e\) of \(\mathbf B\) contains the weights for element \(e\). The matrix need only be evaluated once for a given plane group, cell basis and grid. Evaluating Eq.~\eqref{eq:si2_map} and applying Eq.~\eqref{eq:si2_mask} gives the material distribution for homogenization.

\subsection*{2.2\quad Effective properties from the element densities}
\label{sec:si2_elastic}

We calculate the effective elasticity matrix \(\mathbf Q\) of each unit
cell by periodic homogenization, assuming small strains, linear elasticity
and plane stress~\cite{si_xia,si_andreassen,si_chen}. The element densities
determine the local elastic moduli. We then solve for the displacement
fields under three independent macroscopic strains and obtain the entries
of \(\mathbf Q\) from the element mutual energies~\cite{si_xia}.

Mapping the grid in \hyperref[sec:si2_grid]{Section~2.1} to the physical
cell \(Y\) gives \(N=n^2\) four-node bilinear quadrilateral
elements~\cite{si_andreassen}. Let \(Y_e\) denote the region occupied by
element \(e\) and \(\rho_e\) its relative density. For the binary
geometries used to evaluate the effective properties, \(\rho_e=1\) in
solid elements and \(\rho_e=0\) in void elements. During optimization,
\(\rho_e\) can vary continuously in \([0,1]\)
(\hyperref[sec:si2_generation]{Section~2.3}). 
For a binary cell , the solid fraction \(f\) is the
area occupied by solid divided by the cell area \(\lvert Y\rvert\).
Since all elements have equal area,
\[
f=\frac{1}{\lvert Y\rvert}\sum_{e=1}^{N}\lvert Y_e\rvert\,\rho_e
 =\frac{1}{N}\sum_{e=1}^{N}\rho_e.
\]The solid has Young's
modulus \(E_s=1\) and Poisson's ratio \(\nu_s=0.30\). We assign the void
a small modulus \(E_{\rm v}=10^{-9}E_s\) to avoid singularities due to
zero-stiffness void elements. Cubic interpolation gives the Young's modulus
of element \(e\)~\cite{si_xia},
\[
E_e=E_{\rm v}+(E_s-E_{\rm v})\rho_e^3.
\]

Let \(\mathbf x=(x,y)^{\mathsf T}\) denote a point in the physical cell
and \(\mathbf u(\mathbf x)=(u_x(\mathbf x),u_y(\mathbf x))^{\mathsf T}\)
its displacement. Under the small-strain assumption, the normal strains
\(\varepsilon_{xx},\varepsilon_{yy}\) and the engineering shear strain
\(\gamma_{xy}=2\varepsilon_{xy}\) are given by
\[
\begin{bmatrix}
\varepsilon_{xx}\\
\varepsilon_{yy}\\
\gamma_{xy}
\end{bmatrix}
=
\begin{bmatrix}
\partial u_x/\partial x\\
\partial u_y/\partial y\\
\partial u_x/\partial y+\partial u_y/\partial x
\end{bmatrix}.
\]

Consider a quadrilateral element \(e\) with nodes at
\(\mathbf x_1,\ldots,\mathbf x_4\), numbered locally within the element.
Let \(N_a\) be the bilinear shape function associated with node \(a\).
At any point \(\mathbf x\in Y_e\), the displacement is interpolated
from the four nodal displacements as
\[
\mathbf u(\mathbf x)
=\sum_{a=1}^{4}N_a(\mathbf x)\,\mathbf u(\mathbf x_a).
\]
Stacking the two displacement components at each node in local node order
gives the eight-component element displacement vector
\[
\mathbf u_e=
\bigl(
u_x(\mathbf x_1),u_y(\mathbf x_1),\ldots,
u_x(\mathbf x_4),u_y(\mathbf x_4)
\bigr)^{\mathsf T}.
\]
Substituting the displacement interpolation into the strain definition
gives
\[
\begin{bmatrix}
\varepsilon_{xx}\\
\varepsilon_{yy}\\
\gamma_{xy}
\end{bmatrix}
=\mathbf B_e^{\varepsilon}\mathbf u_e,
\qquad
\mathbf B_e^{\varepsilon}
=\begin{bmatrix}
\mathbf B_{e1}&\mathbf B_{e2}&\mathbf B_{e3}&\mathbf B_{e4}
\end{bmatrix}.
\]
The block associated with local node \(a\) is
\[
\mathbf B_{ea}=
\begin{bmatrix}
N_{a,x}&0\\
0&N_{a,y}\\
N_{a,y}&N_{a,x}
\end{bmatrix},
\qquad
N_{a,x}=\frac{\partial N_a}{\partial x},\quad
N_{a,y}=\frac{\partial N_a}{\partial y},
\]
where the derivatives are taken with respect to the physical coordinates.

With this strain convention, the plane-stress constitutive matrix for
unit Young's modulus and Poisson's ratio \(\nu_s\) is
\[
\mathbf D_0=
\frac{1}{1-\nu_s^2}
\begin{bmatrix}
1&\nu_s&0\\
\nu_s&1&0\\
0&0&(1-\nu_s)/2
\end{bmatrix}.
\]
The element stiffness matrices for unit Young's modulus and for the
element modulus \(E_e\) are, respectively,
\begin{equation}
\mathbf k_e^0
=\int_{Y_e}(\mathbf B_e^{\varepsilon})^{\mathsf T}
           \mathbf D_0\mathbf B_e^{\varepsilon}\,{\rm d}A,
\qquad
\mathbf k_e=E_e\mathbf k_e^0.
\label{eq:si2_element}
\end{equation}
Here \({\rm d}A\) is the physical area element. We evaluate the integral
in Eq.~\eqref{eq:si2_element} using \(2\times2\) Gaussian quadrature.

To assemble the global stiffness matrix \(\mathbf K\), let
\(\gamma_e(r)\) denote the global index of local displacement degree of
freedom \(r\) in element \(e\), with \(r=1,\ldots,8\). For global indices
\(a,b\), the assembled entry is
\[
K_{ab}=
\sum_{e=1}^{N}
\sum_{\substack{1\leq\alpha,\delta\leq8\\
                \gamma_e(\alpha)=a,\;\gamma_e(\delta)=b}}
(\mathbf k_e)_{\alpha\delta}.
\]
Elements that share a node contribute to the same global displacement
degrees of freedom at that node.

We impose periodic boundary conditions for three load cases, corresponding
to unit normal strain along \(x\), unit normal strain along \(y\) and unit
in-plane engineering shear strain. In the component order defined above,
the prescribed macroscopic strain vectors are
\((1,0,0)^{\mathsf T}\), \((0,1,0)^{\mathsf T}\) and
\((0,0,1)^{\mathsf T}\), respectively. Let
\(\overline{\boldsymbol\varepsilon}^{(i)}\) denote the corresponding
macroscopic strain tensor and \(\mathbf u^{(i)}\) the displacement field
for case \(i\). The displacement fluctuation about the affine field
\(\overline{\boldsymbol\varepsilon}^{(i)}\mathbf x\) is periodic.
Consequently, the displacements of paired nodes on opposite edges
satisfy~\cite{si_xia,si_andreassen}
\[
\mathbf u^{(i)}(\mathbf x+\mathbf a_k)-\mathbf u^{(i)}(\mathbf x)
=\overline{\boldsymbol\varepsilon}^{(i)}\mathbf a_k,
\qquad k=1,2,
\]
where \(\mathbf a_1,\mathbf a_2\) are the cell vectors.

We fix the displacement of one corner to remove rigid translation. The
periodic conditions then determine the displacements of the other three
corners. We partition the remaining displacement degrees of freedom into
three sets. The set \(I\) contains the interior degrees of freedom,
\(M\) contains those on the left and bottom edges excluding the corners,
and \(P\) contains their counterparts on the right and top edges, ordered
to match \(M\) pairwise. For index sets \(A,B\), write
\(\mathbf K_{AB}=(K_{ab})_{a\in A,\,b\in B}\).

Let \(\mathbf U_I^{(i)}\) and \(\mathbf U_M^{(i)}\) denote the
displacements indexed by \(I\) and \(M\). We eliminate the displacements
in \(P\) using the prescribed displacement differences and sum the
equilibrium equations for each pair of boundary degrees of freedom.
Collecting the terms due to the known corner displacements and prescribed
displacement differences in \(\mathbf F_{\rm p}^{(i)}\) gives the reduced
system
\begin{equation}
\underbrace{
\begin{bmatrix}
\mathbf K_{II} &
\mathbf K_{IM}+\mathbf K_{IP}\\
\mathbf K_{MI}+\mathbf K_{PI} &
\mathbf K_{MM}+\mathbf K_{MP}+\mathbf K_{PM}+\mathbf K_{PP}
\end{bmatrix}
}_{\displaystyle\mathbf K_{\rm p}}
\underbrace{
\begin{bmatrix}
\mathbf U_I^{(i)}\\
\mathbf U_M^{(i)}
\end{bmatrix}
}_{\displaystyle\mathbf U_{\rm p}^{(i)}}
=\mathbf F_{\rm p}^{(i)},
\qquad i=1,2,3.
\label{eq:si2_reduced}
\end{equation}
The reduced stiffness matrix \(\mathbf K_{\rm p}\) is common to all
three load cases. For each case, we solve Eq.~\eqref{eq:si2_reduced}
and recover the remaining nodal displacements from the periodic
conditions. Let \(\mathbf u_e^{(i)}\) denote the resulting displacement
vector of element \(e\), in the local node order defined above. Summing
the element mutual energies for cases \(i,j\) and dividing by the cell
area \(\lvert Y\rvert\) gives the corresponding entry of the effective
elasticity matrix~\cite[Eqs.~(6)--(9)]{si_xia},
\begin{equation}
Q_{ij}=\frac{1}{\lvert Y\rvert}\sum_{e=1}^{N}
(\mathbf u_e^{(i)})^{\mathsf T}\mathbf k_e\mathbf u_e^{(j)},
\qquad 1\leq i\leq j\leq3,
\qquad Q_{ji}=Q_{ij}.
\label{eq:si2_mutual}
\end{equation}

From the effective elasticity matrix \(\mathbf Q\), we obtain the
compliance matrix \(\mathbf S=\mathbf Q^{-1}\). Under uniaxial loading
along \(x\) or \(y\), the corresponding Young's moduli and Poisson's
ratios are
\[
E_x=\frac{1}{S_{11}},\qquad
E_y=\frac{1}{S_{22}},\qquad
\nu_{xy}=-\frac{S_{21}}{S_{11}},\qquad
\nu_{yx}=-\frac{S_{12}}{S_{22}}.
\]
The two-dimensional bulk modulus \(K\) under equibiaxial pressure and
the shear modulus \(G_{xy}\) under pure shear stress in the coordinate
axes are
\[
K=(S_{11}+2S_{12}+S_{22})^{-1},\qquad
G_{xy}=\frac{1}{S_{33}}.
\]
We abbreviate \(G_{xy}\) as \(G\). For unit uniaxial tension at an angle
\(\theta\) to the \(x\) axis, the stress vector in the fixed coordinate
frame is
\[
\mathbf n_\theta=
(\cos^2\theta,\sin^2\theta,\sin\theta\cos\theta)^{\mathsf T}.
\]
The directional Young's modulus is
\(E(\theta)=(\mathbf n_\theta^{\mathsf T}\mathbf S\mathbf n_\theta)^{-1}\).
Its maximum and minimum over \(0\leq\theta<\pi\) are denoted by
\(E_{\max}\) and \(E_{\min}\), respectively.

We calculate the elastic anisotropy index \(A^{\rm SU}\) from the
two-dimensional Voigt and Reuss averages, denoted by subscripts
\({\rm V}\) and \({\rm R}\), respectively~\cite{si_li},
\[
\begin{gathered}
K_{\rm V}=(Q_{11}+Q_{22}+2Q_{12})/4,\qquad
K_{\rm R}=K,\\
G_{\rm V}=(Q_{11}+Q_{22}-2Q_{12}+4Q_{33})/8,\qquad
G_{\rm R}=2/(S_{11}+S_{22}-2S_{12}+S_{33}),\\
A^{\rm SU}
=\sqrt{(K_{\rm V}/K_{\rm R}-1)^2+2(G_{\rm V}/G_{\rm R}-1)^2}.
\end{gathered}
\]
For an isotropic cell, the Voigt and Reuss averages coincide for each
modulus, giving \(A^{\rm SU}=0\). We classify a cell as nearly isotropic
if \(A^{\rm SU}\leq10^{-3}\).

To count soft modes~\cite{si_hu}, we compute the eigenvalues
\(\mu_1\leq\mu_2\leq\mu_3\) of \(\mathbf Q\) in the engineering strain
convention defined above. We count a mode as soft if
\(\mu_i/E_s<10^{-3}\). Cells with exactly one, two or three soft modes
are classified as unimode, bimode or trimode, respectively.

\subsection*{2.3\quad Forward sampling and inverse topology optimization}\label{sec:si2_generation}
We generated a dataset of periodic microstructures spanning all 17 plane groups using forward random sampling and inverse topology optimization. In forward sampling, we drew sets of spline control coefficients by Latin hypercube sampling~\cite{si_mckay} and imposed the prescribed plane-group symmetry on each spline field to obtain a unit cell. In inverse design, we optimized the coefficients for a specified mechanical objective subject to an upper bound on the solid fraction.

\noindent\textbf{Forward sampling.}
For each sampled initial control coefficient matrix \(\mathbf C\), we
reconstructed the unit-cell geometry on a \(480\times480\) grid for the
prescribed plane group using Eqs.~\eqref{eq:si2_map}
and~\eqref{eq:si2_mask}.

We identified eight-connected solid components by treating pixels that share an edge or a corner as connected. After merging components connected across opposite cell edges, we kept the largest by area (\hyperref[fig:si2_screen]{\textbf{Supplementary Fig.~\ref*{fig:si2_screen}a}}). A solid region can be connected within a single cell yet remain isolated from its periodic copies, as shown in \hyperref[fig:si2_screen]{\textbf{Supplementary Fig.~\ref*{fig:si2_screen}b}}. We therefore checked connectivity in a \(3\times3\) tiling and evaluated the elastic properties only if the solid formed a connected path in each of the two grid directions.

\noindent\textbf{Inverse topology optimization.}
For a given plane group, we optimize a selected elastic property of the
unit cell, starting from an initial matrix of spline control coefficients
and imposing an upper bound on the solid fraction. The optimization
problem is~\cite{si_xia,si_sigmund}
\begin{equation}
\begin{aligned}
\min_{\mathbf C}\quad
& J\bigl(\mathbf Q(\mathbf C)\bigr)\\
\text{subject to}\quad
& \mathbf K_{\rm p}(\mathbf C)\mathbf U_{\rm p}^{(i)}
  =\mathbf F_{\rm p}^{(i)}(\mathbf C),
  \qquad i=1,2,3,\\
& f_\beta(\mathbf C)\leq f_{\rm lim},\\
& 0\leq c_{r_u,r_v}\leq 1,
  \qquad r_u,r_v=0,\ldots,19.
\end{aligned}
\label{eq:si2_problem}
\end{equation}
The design variables are the entries \(c_{r_u,r_v}\) of the
\(20\times20\) control coefficient matrix \(\mathbf C\).
The equality constraints are the periodic equilibrium equations for the
three macroscopic strain cases in \hyperref[sec:si2_elastic]{Section~2.2}.
The solid fraction \(f_\beta\) is computed from the current element
densities, and \(f_{\rm lim}\) is its prescribed upper bound.
The choice of \(J\) depends on the design objective. To maximize the
shear modulus or Young's modulus in a prescribed direction \(\theta\),
we set \(J=-G\) or \(J=-E(\theta)\), respectively. To minimize
Poisson's ratio for a specified loading direction, we take that ratio
as \(J\).

For a given \(\mathbf C\), we stack its columns to form \(\mathbf c\)
and evaluate the spline field at the element centres using
Eq.~\eqref{eq:si2_map}. Equation~\eqref{eq:si2_mask} converts these
field values into a binary geometry by thresholding at \(0.5\).
During optimization, we replace this threshold with a smooth Heaviside
projection~\cite{si_wang} so that the element densities are
differentiable with respect to the control coefficients,
\begin{equation}
\rho_e=H_\beta(\Phi_e),
\qquad
H_\beta(z)=
\frac{\tanh(\beta/2)+\tanh[\beta(z-1/2)]}
     {2\tanh(\beta/2)}.
\label{eq:si2_projection}
\end{equation}
The parameter \(\beta>0\) controls the sharpness of the transition:
larger values give a steeper transition near \(0.5\).
Since all elements have equal area, the current solid fraction is
\(f_\beta=N^{-1}\sum_{e=1}^{N}\rho_e\).
The cubic interpolation in \hyperref[sec:si2_elastic]{Section~2.2}
gives the element modulus \(E_e\) from \(\rho_e\), and
Eq.~\eqref{eq:si2_element} gives the corresponding element stiffness
matrix. We solve Eq.~\eqref{eq:si2_reduced} for the three load cases
and use Eq.~\eqref{eq:si2_mutual} to compute the effective elasticity
matrix \(\mathbf Q\), from which we evaluate \(J\).

We solve the equilibrium equations on a \(60\times60\) grid and update
the control coefficients using the method of moving asymptotes
(MMA)~\cite{si_svanberg}, gradually increasing \(\beta\) during
optimization. We compute the gradients of the objective and the solid
fraction required by MMA using the chain rule.
Let \(c_\ell\) denote entry \(\ell\) of \(\mathbf c\).
Equation~\eqref{eq:si2_map} gives
\(\partial\Phi_e/\partial c_\ell=B_{e\ell}\), so
\begin{equation}
\frac{\partial\rho_e}{\partial c_\ell}
=H_\beta'(\Phi_e)B_{e\ell},
\qquad
H_\beta'(z)=
\frac{\beta\,\operatorname{sech}^2[\beta(z-1/2)]}
     {2\tanh(\beta/2)}.
\label{eq:si2_density}
\end{equation}

When Eq.~\eqref{eq:si2_mutual} is differentiated at fixed macroscopic
strain, the terms involving displacement variations vanish by
equilibrium~\cite{si_xia}. Equation~\eqref{eq:si2_element} and the
cubic interpolation for \(E_e\) then give the derivative of each
independent entry of \(\mathbf Q\) with respect to the element density,
\begin{equation}
\frac{\partial Q_{ij}}{\partial\rho_e}
=\frac{3\rho_e^2(E_s-E_{\rm v})}{\lvert Y\rvert}
 (\mathbf u_e^{(i)})^{\mathsf T}\mathbf k_e^0\mathbf u_e^{(j)},
\qquad 1\leq i\leq j\leq3.
\label{eq:si2_sensitivity}
\end{equation}
Summing the contributions of the six independent entries of
\(\mathbf Q\) gives the objective gradient. The solid-fraction
gradient follows by averaging the element density derivatives,
\begin{equation}
\begin{aligned}
\frac{{\rm d}J}{{\rm d}c_\ell}
&=\sum_{e=1}^{N}
  \left(
    \sum_{1\leq i\leq j\leq3}
    \frac{\partial J}{\partial Q_{ij}}
    \frac{\partial Q_{ij}}{\partial\rho_e}
  \right)
  \frac{\partial\rho_e}{\partial c_\ell},\\
\frac{\partial f_\beta}{\partial c_\ell}
&=\frac{1}{N}\sum_{e=1}^{N}
  \frac{\partial\rho_e}{\partial c_\ell}.
\end{aligned}
\label{eq:si2_chain}
\end{equation}

After optimization, we reconstruct the unit-cell geometry from the
final control coefficients, remove isolated solid regions and check
connectivity in a \(3\times3\) tiling. For each cell that passes this
check, we hold the coefficients fixed, evaluate the field on a
\(480\times480\) grid using Eq.~\eqref{eq:si2_map} and reconstruct
the binary geometry using Eq.~\eqref{eq:si2_mask}. After removing
isolated solid regions from the fine-grid geometry, we recompute its
effective elasticity matrix as described in
\hyperref[sec:si2_elastic]{Section~2.2} and report the elastic
properties obtained on this grid.

\subsection*{2.4\quad Screening for corner contacts and thin connections}\label{sec:si2_screen}
Forward sampling and inverse optimization produced 896,328 labelled records. The eight-neighbour connectivity test used during generation admits solid pixels that meet only at a corner. Such elements share nodal degrees of freedom in the finite-element model even though the solid connection has zero width. This can lead to an overestimate of stiffness~\cite{si_diaz}. For both sources we excluded cells with such contacts and required the solid to form a single edge-connected component that spans the periodic tiling in two linearly independent lattice directions.

For each cell that passed, we eroded the solid by one pixel using the four-neighbour stencil on the periodic grid. We excluded cells in which erosion disconnected the solid, exposed a corner-only contact or left the solid without two linearly independent spanning directions. In \hyperref[fig:si2_screen]{\textbf{Supplementary Fig.~\ref*{fig:si2_screen}c}}, the ligament is continuous before erosion. After erosion, the two solid pixels in the red box meet only at a corner, so we excluded the cell. The retained cells carry the mechanical labels of their original, uneroded geometries.

\hyperref[fig:si2_screen]{\textbf{Supplementary Fig.~\ref*{fig:si2_screen}d,e}} compares the distributions of solid fraction and normalized bulk modulus before and after screening. The 868,348 retained records cover all 17 plane groups.

\begin{figure}[!htbp]
\centering
\includegraphics[width=\linewidth,keepaspectratio]{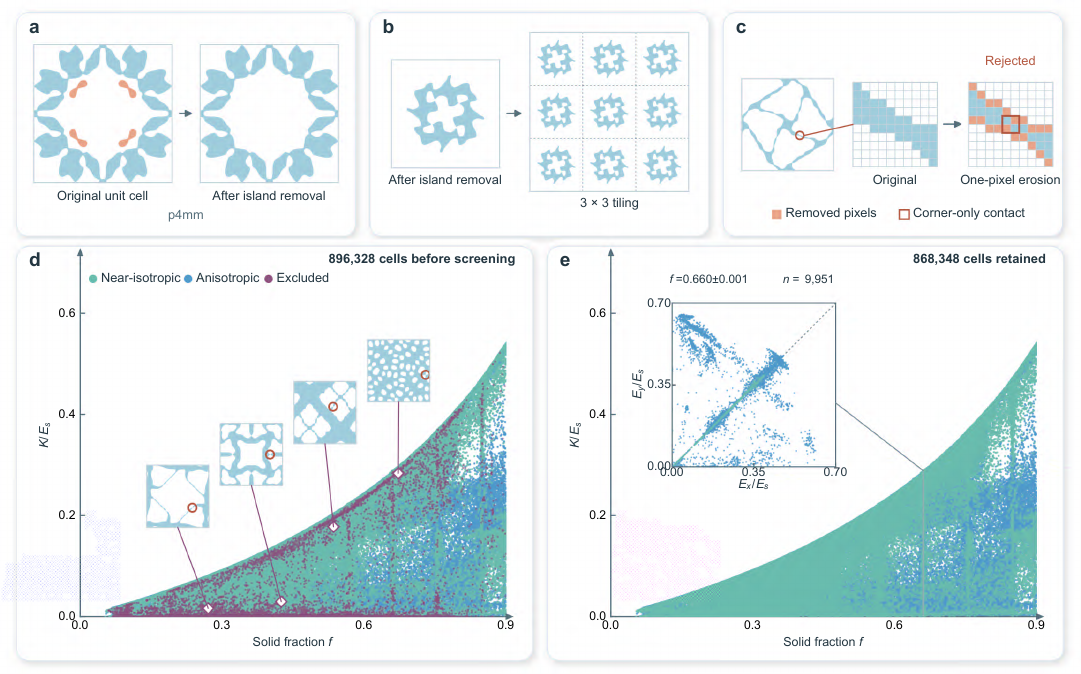}
\caption{\textbf{Supplementary Fig.~\thefigure. Geometric screening of periodic unit cells.}
\textbf{a}, Solid phase of a \(p4mm\) cell before and after island removal.
\textbf{b}, The solid in a \(p4\) cell is connected within the cell, but the nine copies remain separate in a \(3\times3\) tiling.
\textbf{c}, Detail of a thin ligament in a \(p4\) cell before and after one-pixel erosion. Orange marks removed pixels. The red box marks a corner-only contact after erosion.
\textbf{d,e}, Solid fraction and normalized bulk modulus \(K/E_s\) before (\textbf{d}) and after (\textbf{e}) screening. Excluded samples are marked in \textbf{d}. The inset in \textbf{e} shows Young's moduli along two perpendicular directions at comparable solid fractions.}
\label{fig:si2_screen}
\end{figure}
\clearpage
\renewcommand{\topfraction}{0.94}\renewcommand{\textfraction}{0.06}\renewcommand{\floatpagefraction}{0.80}
\section*{\raggedright Supplementary Note 3. A data agent for task-specific microstructure design}\label{note:si_three}

\hyperref[note:si_two]{\textbf{Supplementary Note~2}} describes how we generated periodic microstructures across the 17 plane groups by forward random sampling and inverse topology optimization. The cells retained after geometric screening, together with their mechanical properties, form our initial dataset. Whether these data suffice depends on the design task. An auxetic design, for example, requires a cell that expands laterally under tension in a specified direction. A lightweight load-bearing design calls for a high effective Young's modulus along the load direction at a prescribed material allowance. The two tasks therefore require coverage of different regions of property space.

We developed an end-to-end data agent that takes a user’s design requirements as input, autonomously searches for or generates candidate unit cells, and delivers those that meet the requirements. Once the user confirms the objective and constraints, the agent searches the available data and selects or combines generation tools to meet the outstanding requirements. The agent uses feedback from finite-element calculations to autonomously adjust its search strategy and design strategy for the next round. The researcher sets the objective and assesses the designs returned, while the agent selects tools, adjusts parameters and checks candidates throughout the search.

When the agent uses topology optimization to generate candidate cells during a search, the optimization requires repeated finite-element calculations. To accelerate this step, we trained a forward network on the initial dataset to predict candidate cell properties during optimization (\hyperref[sec:si3_net]{Section~3.1}). We verify the properties of the selected cells by finite-element homogenization before delivery.

\subsection*{3.1\quad Forward prediction of unit-cell elasticity and surrogate-assisted topology optimization}\label{sec:si3_net}

The forward network takes the spline coefficient matrix \(\mathbf C\) of a unit cell and its plane-group identifier \(s\) as inputs. It predicts the effective elasticity matrix \(\mathbf Q\) and solid fraction \(f\) defined in \hyperref[sec:si2_elastic]{Section~2.2}. Let \(F\) denote the network, \(\theta\) its trained parameters and hats the predicted values. \hyperref[fig:si3_net]{\textbf{Supplementary Fig.~\ref*{fig:si3_net}a}} shows how the network computes the two predictions,
\begin{equation}
(\widehat{\mathbf Q},\,\widehat f)=F_\theta(\mathbf C,s).
\end{equation}

\begin{figure}[!htbp]
\centering
\includegraphics[width=\linewidth,keepaspectratio]{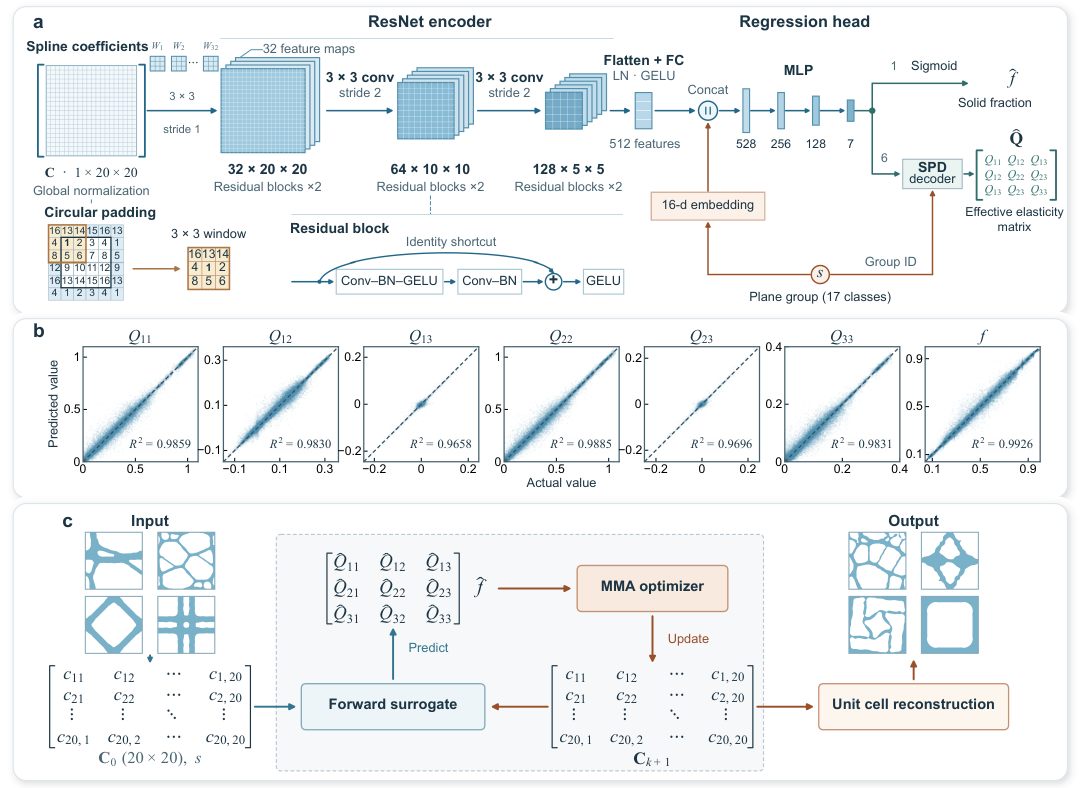}
\caption{\textbf{Supplementary Fig.~\thefigure. Forward network and its use in topology optimization.}
\textbf{a}, Residual network with the spline control coefficients and plane group as inputs.
\textbf{b}, Predicted and reference values of the six upper-triangular entries of the effective elasticity matrix and the solid fraction on the held-out test set. The diagonal denotes equality.
\textbf{c}, Surrogate-assisted topology optimization. The network predicts the effective elasticity matrix and solid fraction, and the method of moving asymptotes updates the control coefficients. The examples on the left show unit cells before optimization, and those on the right show unit cells after optimization.}
\label{fig:si3_net}
\end{figure}

\paragraph{Control coefficients and periodic convolution (Supplementary Fig.~\ref{fig:si3_net}a, left).}
The entry in row \(i\) and column \(j\) of \(\mathbf C\) is the spline control coefficient \(c_{ij}\). Each cell has \(20\times20\) coefficients, all in the interval \([0,1]\). We standardize the input using the mean \(\mu\) and standard deviation \(\sigma\) of the control coefficients over the entire training set. The entry in row \(i\) and column \(j\) of the resulting single-channel array \(\mathbf X\) is
\begin{equation}
X_{ij}=\frac{c_{ij}-\mu}{\sigma+10^{-8}}.
\end{equation}
The small constant in the denominator prevents division by zero. Before convolution, we extend \(\mathbf X\) periodically along both rows and columns of the coefficient grid. With the rows and columns of the original grid indexed from 0 to 19, the extended array satisfies
\begin{equation}
X_{i+20,j}=X_{i,j}=X_{i,j+20}
\end{equation}
for all integers \(i\) and \(j\).

When a convolution window crosses one edge, it therefore takes values from the opposite edge. The \(4\times4\) array at the lower left of panel~a illustrates this operation. When the window is centred on the 1 in the upper-left corner, its upper neighbour is the 13 in the bottom row, and its left neighbour is the 4 in the rightmost column. The 32 kernels \(W_1,\ldots,W_{32}\) shown in the figure move across the periodically extended array with unit stride. Let \(W_o[a,b]\) be the weight of kernel \(o\) at row and column offsets \(a\) and \(b\). Its output \(Y_o(i,j)\) at position \((i,j)\) is
\begin{equation}
Y_o(i,j)=\sum_{a=-1}^{1}\sum_{b=-1}^{1}
W_o[a,b]\,X_{i+a,\,j+b}.
\end{equation}
Each kernel takes a weighted sum of the nine values in the window and produces one feature map of the same size as the input grid. Convolution is followed by batch normalization (BN) and a Gaussian error linear unit (GELU) activation, giving 32 feature maps of size \(20\times20\).

\paragraph{Residual encoding (Supplementary Fig.~\ref{fig:si3_net}a, centre).}
Each encoder stage contains two residual blocks. The inset with the curved arrow shows one such block. Let \(\mathbf A\) denote the input feature map, \(\mathrm{Conv}_1\) and \(\mathrm{Conv}_2\) the two successive \(3\times3\) periodic convolutions, \(\mathrm{BN}_1\) and \(\mathrm{BN}_2\) the corresponding batch-normalization operations, and \(g\) the GELU activation. The first convolution, followed by normalization and activation, produces the intermediate feature map \(\mathbf U\). The output of the second convolution is normalized and added elementwise to the original input \(\mathbf A\). A final activation gives the block output \(\mathbf B\),
\begin{equation}
\begin{aligned}
\mathbf U&=g\!\left(\mathrm{BN}_1(\mathrm{Conv}_1(\mathbf A))\right),\\
\mathbf B&=g\!\left(\mathbf A+\mathrm{BN}_2(\mathrm{Conv}_2(\mathbf U))\right).
\end{aligned}
\end{equation}
The curved arrow carries \(\mathbf A\) directly to the addition in the inset. Each residual block preserves the feature-map dimensions. Between successive stages, a convolution with stride 2 downsamples the feature maps. In the order channels \(\times\) height \(\times\) width, the three stages produce arrays of size \(32\times20\times20\), \(64\times10\times10\) and \(128\times5\times5\), respectively.

\paragraph{Concatenation of geometric and plane-group features (Supplementary Fig.~\ref{fig:si3_net}a, centre right).}
We flatten the final feature map \(\mathbf X_3\) into a vector of 3,200 components and map it to 512 dimensions with a fully connected layer. Layer normalization (LN) and GELU then give the geometric feature vector \(\mathbf h\). Let \(\operatorname{vec}\) denote flattening, and let \(\mathbf W_h\) and \(\mathbf b_h\) denote the weight matrix and bias vector of the fully connected layer. The geometric feature vector is
\begin{equation}
\mathbf h=g\!\left(\mathrm{LN}\!\left(
\mathbf W_h\,\operatorname{vec}(\mathbf X_3)+\mathbf b_h\right)\right).
\end{equation}

The same coefficient matrix can yield different unit cells when reconstructed under different plane groups. We therefore also supply the plane group to the network. During training, the network learns a 16-component vector for each plane group, as shown by the orange branch at the bottom of panel~a. We retrieve the vector \(\mathbf e_s\) for group \(s\) and concatenate it with \(\mathbf h\) to obtain a 528-component vector \(\mathbf z\). The multilayer perceptron (MLP) takes \(\mathbf z\) as input. Its two hidden layers have 256 and 128 components, respectively. A linear output layer then gives seven parameters \(r_1,\ldots,r_7\),
\begin{equation}
\mathbf z=\begin{bmatrix}\mathbf h\\ \mathbf e_s\end{bmatrix},
\qquad
(r_1,\ldots,r_7)^{\mathsf T}=\mathrm{MLP}(\mathbf z).
\end{equation}

\hyperref[tab:si3_layers]{\textbf{Supplementary Table~\ref*{tab:si3_layers}}} lists the input and output dimensions at each stage of the network.

\begin{table}[!htbp]
\centering
\captionsetup{labelformat=empty,position=top}
\caption{\textbf{Supplementary Table~\thetable. Inputs and outputs of the forward network.}
Dimensions refer to one cell. Feature-map dimensions are given as channels, height and width.}
\label{tab:si3_layers}
\begingroup\small
\setlength{\tabcolsep}{6pt}
\renewcommand{\arraystretch}{1.10}
\begin{tabularx}{\linewidth}{@{}>{\raggedright\arraybackslash}X l l@{}}
\toprule
Layer or operation & Input & Output\\
\midrule
Input convolution, stride 1 & \(1\times20\times20\) & \(32\times20\times20\)\\
Two residual blocks & \(32\times20\times20\) & \(32\times20\times20\)\\
Downsampling convolution, stride 2 & \(32\times20\times20\) & \(64\times10\times10\)\\
Two residual blocks & \(64\times10\times10\) & \(64\times10\times10\)\\
Downsampling convolution, stride 2 & \(64\times10\times10\) & \(128\times5\times5\)\\
Two residual blocks & \(128\times5\times5\) & \(128\times5\times5\)\\
Flatten, fully connected layer, LN, GELU & \(128\times5\times5\) & 512\\
Plane-group embedding & Group identifier & 16\\
Concatenation & 512 and 16 & 528\\
Fully connected layer, GELU & 528 & 256\\
Fully connected layer, GELU & 256 & 128\\
Linear output layer & 128 & 7 parameters\\
Elasticity matrix decoder & First 6 parameters, group identifier & \(3\times3\) elasticity matrix\\
Sigmoid & Seventh parameter & Solid fraction\\
\bottomrule
\end{tabularx}
\endgroup
\end{table}

\paragraph{Solid fraction and elasticity matrix outputs (Supplementary Fig.~\ref{fig:si3_net}a, right).}
The seven parameters from the regression head feed into two branches. In the upper branch, a sigmoid maps the seventh parameter to a solid fraction between 0 and 1. In the lower branch, the plane-group identifier \(s\) selects the decoder \(\mathrm{Dec}_s\). Of the first six parameters, the decoder uses those required for the chosen group to construct the elasticity matrix. The two outputs are
\begin{equation}
\widehat f=\frac{1}{1+\exp(-r_7)},\qquad
\widehat{\mathbf Q}=\mathrm{Dec}_s(r_1,\ldots,r_6).
\end{equation}

The plane-group identifier has a second role here. The group embedding supplies group information to the regression head. At the output, the symmetry of the cell also determines the form of the elasticity matrix. The periodic geometry maps onto itself under any rotation, reflection or glide reflection belonging to its plane group. The effective elasticity tensor must therefore be invariant under the corresponding orthogonal transformation. In the coordinates and engineering-strain convention of \hyperref[sec:si2_elastic]{Section~2.2}, this invariance can require certain matrix entries to be equal, to be negatives of one another or to vanish. For example, fourfold rotation makes the \(x\) and \(y\) axes equivalent, so the two axial stiffnesses are equal. The decoder uses these relations to construct the matrix and ensures that it is symmetric positive definite (SPD in the figure). Thus every nonzero macroscopic strain has positive elastic energy.

Consider first \(\mathit{p1}\) and \(\mathit{p2}\), both of which admit a general two-dimensional elasticity matrix. The decoder uses all six parameters to construct a lower-triangular factor \(\mathbf L\). For a scalar input \(t\), the function \(d\) gives a positive value for each diagonal entry of \(\mathbf L\), and the function \(c\) scales the inputs linearly for the entries below the diagonal:
\begin{equation}
d(t)=0.55\log(1+e^t)+10^{-6},\qquad c(t)=0.25t.
\end{equation}
The factor and the predicted matrix are
\begin{equation}
\mathbf L=\begin{bmatrix}
d(r_1)&0&0\\
c(r_2)&d(r_3)&0\\
c(r_4)&c(r_5)&d(r_6)
\end{bmatrix},
\qquad \widehat{\mathbf Q}=\mathbf L\mathbf L^{\mathsf T}.
\end{equation}
Since its diagonal entries are positive, \(\mathbf L\) is invertible, and the product is symmetric positive definite. The other plane groups impose further restrictions on the matrix entries. The indices 1, 2 and 3 correspond to the \(xx\), \(yy\) and \(xy\) components, respectively, in the convention of \hyperref[sec:si2_elastic]{Section~2.2}.

\begin{itemize}

\item For \(\mathit{pm}\), \(\mathit{pg}\), \(\mathit{cm}\), \(\mathit{p2mm}\), \(\mathit{p2mg}\), \(\mathit{p2gg}\) and \(\mathit{c2mm}\), reflection or glide-reflection symmetry makes the normal--shear coupling terms vanish. The first two entries in the third column of the predicted matrix are therefore zero. The decoder uses the first three parameters to construct a \(2\times2\) positive-definite block for the two normal strains. It uses the fourth parameter separately to determine the positive shear stiffness.

\item For \(\mathit{p4}\), fourfold rotation requires the two axial stiffnesses to be equal and the two normal--shear coupling terms to be negatives of one another. The decoder uses one positive scalar to describe the response associated with the sum of the two normal strains. A \(2\times2\) positive-definite block describes the coupling between the difference of the normal strains and the shear strain. In the original coordinates, the resulting entries satisfy
\begin{equation}
\widehat Q_{22}=\widehat Q_{11},\qquad
\widehat Q_{23}=-\widehat Q_{13}.
\end{equation}

\item For \(\mathit{p4mm}\) and \(\mathit{p4gm}\), fourfold rotation again makes the two axial stiffnesses equal. Reflection symmetry further requires both normal--shear coupling terms to vanish. Three positive parameters suffice to determine the two eigenvalues of the normal-stiffness block and the shear stiffness. These three quantities are, respectively,
\begin{equation}
\widehat Q_{11}+\widehat Q_{12},\qquad
\widehat Q_{11}-\widehat Q_{12},\qquad
\widehat Q_{33}.
\end{equation}

\item For the trigonal groups \(\mathit{p3}\), \(\mathit{p3m1}\) and \(\mathit{p31m}\) and the hexagonal groups \(\mathit{p6}\) and \(\mathit{p6mm}\), in-plane elasticity is theoretically isotropic. The decoder retains equal axial stiffnesses and zero normal--shear coupling. It uses two positive parameters to determine the combinations \(\widehat Q_{11}+\widehat Q_{12}\) and \(\widehat Q_{11}-\widehat Q_{12}\), then computes the shear entry from the latter:
\begin{equation}
\widehat Q_{33}=\alpha_s(\widehat Q_{11}-\widehat Q_{12}).
\end{equation}
Under the engineering-strain convention, the theoretical coefficient in the isotropic relation is \(1/2\). In the decoder, \(\alpha_s\) is estimated from the training data for the corresponding plane group and is close to \(1/2\).

\end{itemize}

\paragraph{Training and testing (Supplementary Fig.~\ref{fig:si3_net}b).}
The training targets are the six upper-triangular entries of \(\mathbf Q\) and the solid fraction \(f\). The elasticity entries are obtained by periodic finite-element homogenization as described in \hyperref[sec:si2_elastic]{Section~2.2}. The solid fraction is the fraction of the binary cell area occupied by solid. We divide the data into training, validation and test sets in an approximate ratio of \(8{:}1{:}1\).

During training, we project the predicted and reference elasticity components onto the subspace defined by the component relations used by the decoder for the corresponding group. The solid fraction is unchanged by this projection. We compute the prediction error after scaling each component by its training-set standard deviation. The loss also includes a penalty, weighted by \(0.01\), for the deviation of the predicted elasticity matrix from the same subspace. During final fine-tuning, we select the model with the lowest standardized mean squared error on the validation set after projection.

\hyperref[fig:si3_net]{\textbf{Supplementary Fig.~\ref*{fig:si3_net}b}} compares the reference values (horizontal axis) with the predicted values (vertical axis) for each component on the held-out test set. The same projection is applied to the reference and predicted elasticity components. The coefficients of determination for the six elasticity components range from \(0.9658\) to \(0.9885\). For the solid fraction, the coefficient of determination is \(0.9926\), and the mean absolute error is \(1.13\) percentage points.

\paragraph{Surrogate-assisted topology optimization (Supplementary Fig.~\ref{fig:si3_net}c).}
During the search, the plane group \(s\) and the trained network parameters \(\theta\) are fixed. The design variables are the entries of the control coefficient matrix \(\mathbf C\). Consider, for example, minimizing a mechanical objective \(J\) subject to an upper bound \(f_{\rm lim}\) on the solid fraction. Using the network predictions during each iteration gives the following form of the optimization problem in \hyperref[sec:si2_generation]{Section~2.3}:
\begin{equation}
\begin{aligned}
\min_{\mathbf C}\quad &J\!\left(\widehat{\mathbf Q}(\mathbf C,s)\right)\\
\text{subject to}\quad &\widehat f(\mathbf C,s)\le f_{\rm lim},\qquad
0\le c_{ij}\le 1.
\end{aligned}
\end{equation}

The search starts from the coefficient matrix \(\mathbf C_0\). At iteration \(k\), the network takes the current coefficients \(\mathbf C_k\) and the prescribed plane group \(s\) as inputs and predicts the elasticity matrix and solid fraction. We use automatic differentiation to compute the gradients of the objective and constraint with respect to the control coefficients. The method of moving asymptotes (MMA)~\cite{si_svanberg} uses these gradients to update the coefficients, giving the input \(\mathbf C_{k+1}\) for the next iteration. After the iterations end, we reconstruct the unit cell from the final coefficients under the prescribed plane group. For cells that pass geometric screening, we verify the elastic properties by finite-element homogenization.

\subsection*{3.2\quad Local perturbations of the spline control coefficients}
\label{sec:si3_pert}

When the elastic properties of a known cell are close to the design target, we use that cell as a seed and make small changes to its spline control coefficients to search for new cells that meet the target. We choose the perturbation direction in one of two ways. A smooth random direction allows us to explore structures near the seed. When finite-element results are available for nearby cells, we can use them to estimate a direction in coefficient space along which the elastic properties may approach the target. After generating candidates along the chosen direction, we use the forward network to select cells for reconstruction. We then check their geometric connectivity and evaluate their elastic properties by finite-element analysis. Cells that pass these checks are added to the dataset after duplicates have been removed.

We illustrate the procedure by matching the six independent entries of the effective elasticity matrix simultaneously. Stacking the columns of the seed's \(20\times20\) control coefficient matrix gives the vector \(\mathbf c_0\). Following the order used in \hyperref[sec:si3_net]{Section~3.1}, we collect the six entries in the vector \(\mathbf q=(Q_{11},Q_{12},Q_{13},Q_{22},Q_{23},Q_{33})^{\mathsf T}\) and denote the target vector by \(\mathbf q^\star\).

\noindent\textbf{Random perturbation direction.}
We draw independent standard normal samples on the periodic coefficient grid and apply a Gaussian low-pass filter in the frequency domain to obtain a smooth perturbation field. We subtract the mean of the field and rescale it so that its largest absolute entry is one. Stacking its columns gives the random direction \(\mathbf d_{\rm rand}\).

\noindent\textbf{Estimating a perturbation direction from finite-element results.}
Suppose that finite-element results are available for \(m\) cells near the seed. Each cell provides a change in coefficients relative to the seed and the corresponding change in the six elastic components. Let \(\mathbf q_0\) denote the finite-element result for the seed, and let \(\mathbf c_k\) and \(\mathbf q_k\) denote the coefficient vector and finite-element result for the \(k\)th nearby cell. The paired changes are
\[
\Delta\mathbf c_k=\mathbf c_k-\mathbf c_0,\qquad
\Delta\mathbf q_k=\mathbf q_k-\mathbf q_0.
\]

The change in elastic properties required to reach the target is \(\Delta\mathbf q^\star=\mathbf q^\star-\mathbf q_0\). We first approximate this target change by a weighted sum of the observed changes in elastic properties. We then apply the same weights to the corresponding coefficient changes. For a vector \(\mathbf v\) of \(m\) trial weights, the residual is
\begin{equation}
\mathbf r(\mathbf v)=
\sum_{k=1}^{m}v_k\Delta\mathbf q_k-\Delta\mathbf q^\star.
\end{equation}

Let \(t_j>0\) denote the tolerance for the \(j\)th elastic component. We divide each residual component \(r_j\) by its tolerance and obtain the fitted weights \(\mathbf w\) by regularized least squares,
\begin{equation}
\mathbf w=\underset{\mathbf v\in\mathbb R^m}{\arg\min}
\left\{
\sum_{j=1}^{6}\left(\frac{r_j(\mathbf v)}{t_j}\right)^2
+\alpha_{\rm reg}\sum_{k=1}^{m}v_k^2
\right\},
\end{equation}
where \(\alpha_{\rm reg}>0\) controls the penalty on large weights. Applying the fitted weights to the corresponding coefficient changes gives the trial direction
\begin{equation}
\mathbf d_{\rm fit}=\sum_{k=1}^{m}w_k\Delta\mathbf c_k.
\end{equation}

\noindent\textbf{Candidate generation and network prescreening.}
Given a perturbation direction \(\mathbf d\), we take a step \(h\) from the seed coefficients \(\mathbf c_0\) and clip each resulting coefficient to \([0,1]\). The candidate coefficient vector is
\begin{equation}
\mathbf c(h)=\operatorname{clip}_{[0,1]}(\mathbf c_0+h\mathbf d).
\end{equation}

For the random direction, we take steps \(h=\pm a\), where \(a>0\) is the perturbation amplitude. For the fitted direction, we try several positive step sizes to see which candidates come closer to the target. Candidates generated by either method are screened together with the original seed. We reshape each coefficient vector into its matrix form and supply the matrix and the corresponding plane group to the forward network in \hyperref[sec:si3_net]{Section~3.1} to predict the six elastic components.

For a nonzero target matrix, we use the normalized deviation \(\ell\) to measure how closely the predictions match the target. Let \(\widehat q_j\) and \(q_j^\star\) denote the predicted and target values of the \(j\)th component, respectively. With the weights given in the same component order by \(\boldsymbol\omega=(1,2,4,1,4,4)\), the deviation is
\begin{equation}
\ell=
\frac{\sum_{j=1}^{6}\omega_j(\widehat q_j-q_j^\star)^2}
     {\sum_{j=1}^{6}\omega_j(q_j^\star)^2}.
\end{equation}
A smaller \(\ell\) indicates closer agreement with the target across the six predicted components taken together. We therefore give candidates with smaller deviations priority for geometric reconstruction.

\noindent\textbf{Geometric screening, finite-element verification and inclusion in the dataset.}
For each selected candidate, we reconstruct a binary cell from its coefficients using the seed's plane group, as described in \hyperref[note:si_one]{Supplementary Note~1}. Following \hyperref[sec:si2_screen]{Section~2.4}, we check that the solid pixels form a single component connected through shared edges and that this component spans the periodic tiling in two linearly independent lattice directions. We then erode the solid by one pixel and repeat the connectivity checks to exclude cells that rely on excessively thin connections.

For each cell that passes geometric screening, we perform finite-element homogenization on its uneroded geometry as described in \hyperref[sec:si2_elastic]{Section~2.2}. Let \(q_j^{\rm FE}\) denote the finite-element value of the \(j\)th elastic component. We accept the cell as a match only if all six computed values lie within their respective target tolerances,
\begin{equation}
\bigl|q_j^{\rm FE}-q_j^\star\bigr|\le t_j
\qquad (j=1,\ldots,6).
\end{equation}

We merge the accepted cells with the existing dataset and remove duplicates. For each new cell, we record its plane group, control coefficients, geometry and finite-element properties. Cells added through local search can thus be retrieved directly for subsequent tasks or used as seeds for further searches.

\subsection*{3.3\quad Data agent workflow and design tasks}\label{sec:si3_agent}

\paragraph{From design request to delivery.}

The data agent takes a design request and returns verified cells and their properties. The user can specify the desired material properties or submit a property map and its underlying data for completion. Once the user and agent agree on the objective and constraints, the agent carries out the search, candidate generation, verification and delivery.

The agent first searches the initial dataset and the cells added during earlier tasks. If existing cells meet the request, it returns their geometries and properties directly. If they meet only part of the request, the agent retains the matches and selects seeds with properties close to the remaining targets. For a gap in a property map, it can select seeds on either side.

When a seed is close to the target, the agent can search its neighbourhood using the perturbation tool in \hyperref[sec:si3_pert]{Section~3.2}. If suitable seeds are scarce or repeated perturbations do not reduce the discrepancy, it can change the starting cell or generate a new seed with the topology optimization tool in \hyperref[sec:si3_net]{Section~3.1}. After each round, the finite-element results show which properties remain outside tolerance or which regions still lack samples. The agent uses this feedback to choose the tool, seeds and parameters for the next round. It returns the verified results when the target is met. If the computational budget is exhausted first, the agent also reports which requirements remain unmet.

\paragraph{Data agent interface.}

We developed an interface for submitting design requests, following calculations and retrieving results. \hyperref[fig:si4_agent]{\textbf{Supplementary Fig.~\ref*{fig:si4_agent}a}} shows the start of a new session. The task selector (1) offers four workflows. Microstructure exploration searches for cells with specified properties. Macroscopic structure design optimizes the arrangement of cells under prescribed supports and loads. Structure fitting fits a periodic cell to a reference geometry supplied in an image or publication. Data completion fills gaps in a property map. In the input area (2), the user can describe the objective and attach a paper, a structural image or property data. Research history (3) provides access to previous tasks. On reopening a session, the user can inspect cells and their periodic tilings, read the calculated properties and download the results in the results panel (4). The following examples are drawn from saved sessions.

\begin{figure}[!htbp]
\centering
\includegraphics[width=\linewidth,keepaspectratio]{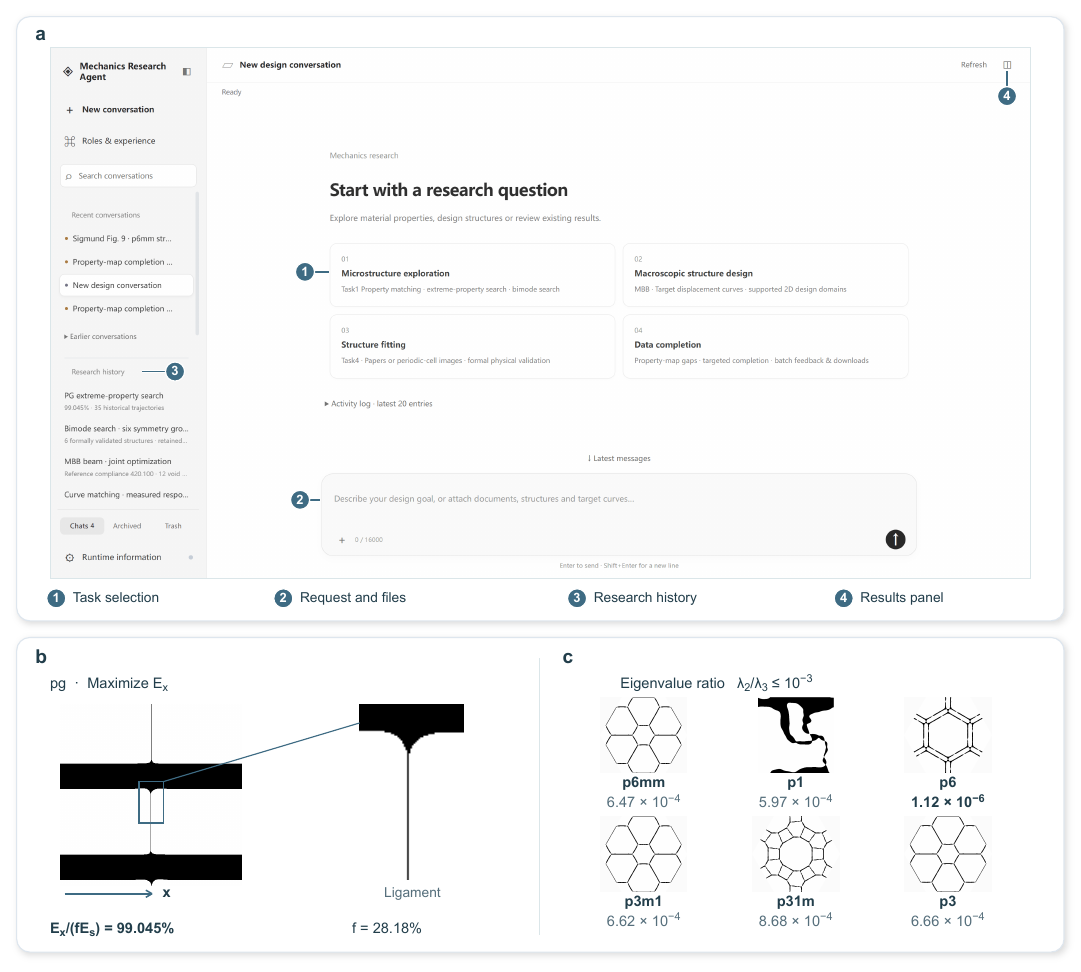}
\caption{\textbf{Supplementary Fig.~\thefigure. Data agent interface and representative tasks.}
\textbf{a}, Interface for selecting a task, submitting a request, reopening a session and viewing results.
\textbf{b}, Search for a cell with a high horizontal Young's modulus.
\textbf{c}, Search for cells with a Kelvin stiffness eigenvalue ratio of \(\lambda_2/\lambda_3\leq10^{-3}\).}
\label{fig:si4_agent}
\end{figure}
\begin{figure}[!htbp]
\ContinuedFloat
\centering
\includegraphics[width=\linewidth,keepaspectratio]{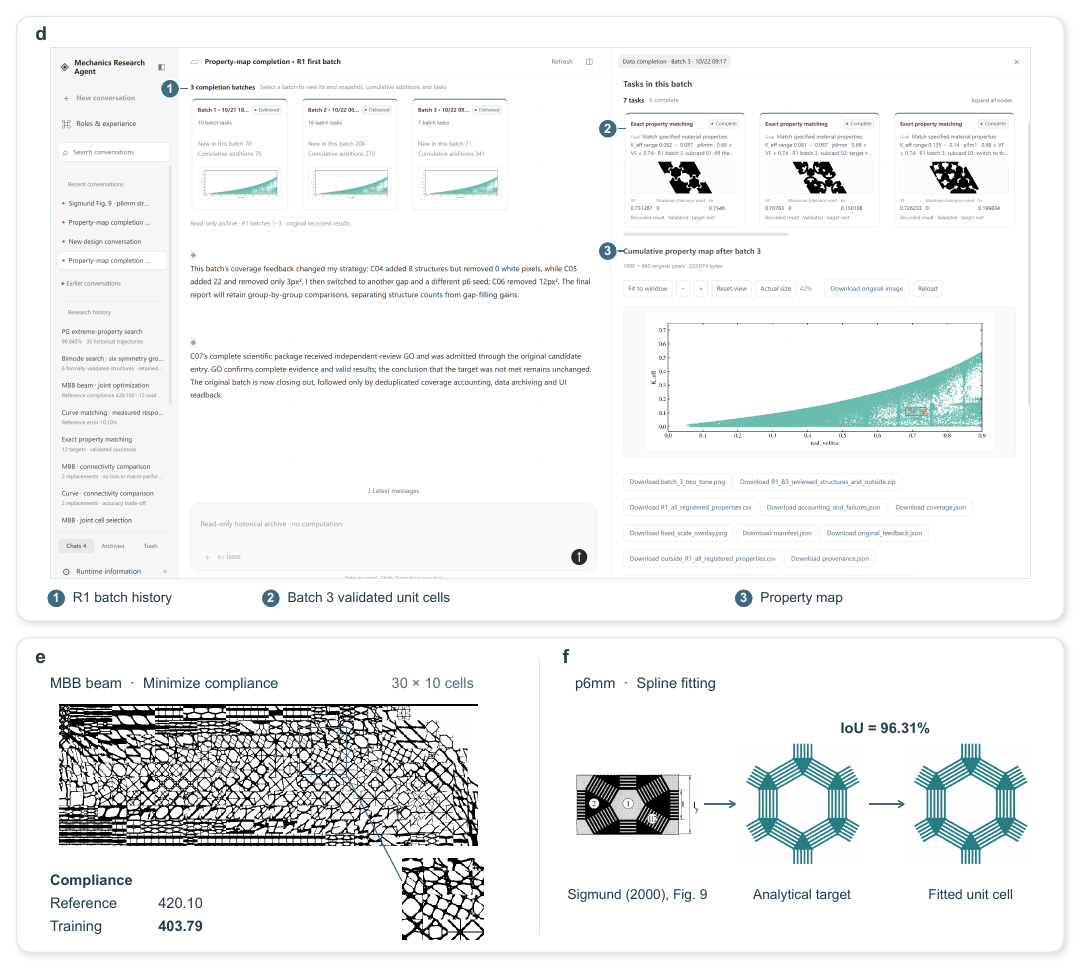}
\caption[]{\textbf{Supplementary Fig.~\thefigure\ (continued).}
\textbf{d}, Batchwise completion of a property map.
\textbf{e}, Multiscale MBB beam design.
\textbf{f}, Fitting a periodic cell to an analytical target based on Fig.~9 of Sigmund~\cite{si_sigmund2000}.}
\label{fig:si4_cases}
\end{figure}

\textbf{Search for a high horizontal Young's modulus.} The user requested a \(pg\) cell with the highest attainable effective Young's modulus in the horizontal direction at a solid fraction of at most \(30\%\). The optimization history shows successive adjustments to the spline coefficients that reduced material use while maintaining connectivity. A bisection search on the coefficients controlling the thin ligament then located a value at which the cell remained connected. \hyperref[fig:si4_agent]{\textbf{Supplementary Fig.~\ref*{fig:si4_agent}b}} shows the selected cell and an enlarged view of the ligament. Finite-element homogenization gave \(E_x=0.279088\,E_s\) at \(f=28.178\%\), where \(E_s\) is the Young's modulus of the solid constituent. Relative to the Voigt bound for the same solid fraction, the cell attained \(E_x/(fE_s)=99.045\%\).

\textbf{Search for extreme Kelvin stiffness eigenvalue ratio.} The user sought cells in different plane groups that deform more readily in two independent strain modes than in the third. For each candidate, we converted the finite-element elasticity matrix \(\mathbf Q\) to its Kelvin form and ordered its three eigenvalues,

\begin{equation}
\mathbf T_{\rm K}=\operatorname{diag}(1,1,\sqrt{2}),\qquad
\mathbf Q_{\rm K}=\mathbf T_{\rm K}\mathbf Q\mathbf T_{\rm K},\qquad
\lambda_1\leq\lambda_2\leq\lambda_3.
\end{equation}

The request specified a ratio of the second to the third eigenvalue of at most \(10^{-3}\). \hyperref[fig:si4_agent]{\textbf{Supplementary Fig.~\ref*{fig:si4_agent}c}} shows verified results from six plane groups that met this criterion. For \(p6\), the search started from a cell close to the target and recombined local patches to generate candidates while preserving connectivity. Evaluating the eigenvalues of the finite-element elasticity matrix in Kelvin form gave a ratio of \(1.12\times10^{-6}\) for the delivered cell.

For a two-dimensional isotropic elastic material, the three Kelvin
eigenvalues are \(2K,\,2G,\,2G\), where \(K\) is the bulk modulus and
\(G\) is the shear modulus. Ordering the eigenvalues as
\(\lambda_1\leq\lambda_2\leq\lambda_3\) gives, for \(\lambda_3>0\),
\begin{equation}
\frac{\lambda_2}{\lambda_3}=
\begin{cases}
G/K, & K>G,\\
1,   & K\leq G.
\end{cases}
\end{equation}
Thus, for an isotropic cell, a small value of \(\lambda_2/\lambda_3\)
indicates that the shear modulus is much smaller than the bulk modulus.

\textbf{Macroscopic design and unit-cell fitting.} For the MBB beam, the user specified a \(30\times10\) array of cells, supports and loading, and requested a design with lower compliance subject to a material allowance. The session shows the layout of the beam and the arrangement of cells within a selected region.The selected layout had a compliance of \(403.79\) on the mesh used for the search and \(420.10\) on the finer reference mesh (\hyperref[fig:si4_cases]{\textbf{Supplementary Fig.~\ref*{fig:si4_cases}e}}). In the fitting task, the user supplied Sigmund's paper~\cite{si_sigmund2000} and requested a \(20\times20\) spline fit to an analytical six-strip \(p6mm\) pattern based on Fig.~9 of that paper. The intersection of the solid regions in the fitted cell and the analytical target occupied \(96.31\%\) of their union, as measured pixel by pixel (\hyperref[fig:si4_cases]{\textbf{Supplementary Fig.~\ref*{fig:si4_cases}f}}).

\paragraph{Targeted completion of property maps and dataset updates.}

The agent checks the uploaded property map against its data table and replots the existing points using the original axis limits, plot aspect ratio and marker size. Within the admissible target domain, it identifies regions that the plotted points leave uncovered. The user can accept a proposed region or adjust its boundary. At the end of each batch, the agent adds cells that have passed geometric screening to the same map at their finite-element property values. Comparing coverage under identical display conditions shows which gaps have been filled and guides the search in the next round.

\hyperref[fig:si4_cases]{\textbf{Supplementary Fig.~\ref*{fig:si4_cases}d}} shows the English-language replay of the third batch for region R1. The batch history (1) provides access to individual rounds. The cell panel (2) lists the verified structures from the selected batch. The three examples shown have solid fractions of \(73.13\%\), \(70.76\%\) and \(72.62\%\). The map and download panel (3) displays the updated distribution and provides the underlying data. Figure~1b of the main text summarizes the results across batches. In total, 1,169 verified points were added within R1, and the final map contains 13,592 verified new points overall.

After removing duplicates, we add verified cells that meet the dataset inclusion criteria to the searchable collection, together with their plane groups, spline coefficients, geometries and finite-element properties. A cell generated for one task can thus serve as a direct match or a starting point in a later search. We use the expanded dataset below to compare elastic properties across the plane groups.

\clearpage
\section*{\raggedright Supplementary Note 4. Elastic property distributions and multifunctional microstructures in the expanded dataset}\label{note:si_four}

The data agent targeted sparsely populated regions of the solid fraction--bulk modulus map, adding 13,592 cells verified by finite-element analysis (Fig.~1b of the main text). The full dataset spans a broad range of elastic responses, from cells of different symmetries whose moduli approach theoretical upper bounds to cells that undergo large transverse strains under uniaxial tension. Each of the 17 plane groups spans a wide range of solid fractions and moduli. The distribution of Poisson's ratios along two orthogonal axes also reflects the rotational symmetry of the cell. Even within a single group, cells with similar solid fractions can combine high bulk and shear moduli or retain a high bulk modulus while deforming readily in shear.

\subsection*{4.1\quad Distributions of bulk and shear moduli}\label{sec:si4_moduli}

\textbf{Supplementary Figs.~\ref{fig:si5_bulk} and~\ref{fig:si6_shear}} show the distributions of bulk and shear moduli, respectively, for the
full dataset and for each of the 17 plane groups. All 17 groups span a wide range of solid fractions. The range of moduli within each group remains broad even at comparable solid fractions. For example, in the interval \(0.43\leq f\leq0.47\), every group contains both cells with \(K/E_s<0.001\) and cells with \(K/E_s>0.16\), where \(E_s\) is the Young's modulus of the solid. The distributions overlap substantially across groups. Differences are most apparent near their edges, particularly for shear moduli close to the upper bounds.

The solid is isotropic with Poisson's ratio \(\nu_s=0.3\). For a two-dimensional solid--void composite under plane stress, the Hashin--Shtrikman (HS) upper bounds on the bulk modulus and the isotropic shear modulus~\cite{si_sigmund2000}, and the directional shear bound obtained from the two-dimensional Allaire--Kohn (AK) energy bound under pure shear~\cite{si_allaire_kohn}, are
\begin{equation}
\frac{K_{\mathrm{HS}}}{E_s}=\frac{f}{4-2(1+\nu_s)f},\qquad
\frac{G_{\mathrm{HS}}}{E_s}=\frac{f}{8-2(3-\nu_s)f},\qquad
\frac{G_{\mathrm{AK}}}{E_s}=\frac{f}{4-2(1-\nu_s)f}.
\end{equation}

For a two-dimensional isotropic material, Young's modulus is
\(E=4KG/(K+G)\). The corresponding upper bound at solid fraction \(f\) is
\[
E_{\mathrm{HS}}
= \frac{4K_{\mathrm{HS}}G_{\mathrm{HS}}}
       {K_{\mathrm{HS}}+G_{\mathrm{HS}}}
= \frac{fE_s}{3-2f}.
\]

The 34 cells highlighted in \textbf{Supplementary Fig.~\ref{fig:si5_bulk}} represent all 17 groups. Each attains more than 97\% of the HS bulk modulus bound at its own solid fraction. Two cells at similar solid fractions (\(f\approx0.24\)) illustrate the shear bounds in \textbf{Supplementary Fig.~\ref{fig:si6_shear}}. The shear modulus of the \(p6mm\) cell reaches \(95.3\%\) of \(G_{\mathrm{HS}}\). The shear modulus \(G\) of the \(p4mm\) cell exceeds \(G_{\mathrm{HS}}\) at its solid fraction and reaches \(95.6\%\) of \(G_{\mathrm{AK}}\).

\subsection*{4.2\quad Poisson's ratios along two orthogonal axes}\label{sec:si4_poisson}

\textbf{Supplementary Fig.~\ref{fig:si7_poisson}} compares the Poisson's ratios of each cell under uniaxial tension along \(x\) and \(y\). The first subscript denotes the loading direction, as in \hyperref[sec:si2_elastic]{Section~2.2}. The effective compliance matrix \(\mathbf S\) is symmetric and positive definite, so \(S_{12}=S_{21}\) and \(S_{11}S_{22}>S_{12}^2\). Hence
\begin{equation}
\nu_{xy}=-\frac{S_{12}}{S_{11}},\qquad
\nu_{yx}=-\frac{S_{12}}{S_{22}},\qquad
0\leq\nu_{xy}\nu_{yx}=\frac{S_{12}^2}{S_{11}S_{22}}<1.
\end{equation}

The two ratios therefore have the same sign or both vanish. All 17 groups contain cells with positive and negative Poisson's ratios, corresponding to transverse contraction and expansion, respectively, under uniaxial tension. For the trigonal groups \(p3\), \(p3m1\) and \(p31m\) and the hexagonal groups \(p6\) and \(p6mm\), symmetry further requires the two ratios to be equal. The effective elasticity tensor inherits the rotational symmetry of the cell, namely a rotation through \(120^\circ\) for the trigonal groups and \(60^\circ\) for the hexagonal groups. In two-dimensional linear elasticity with a strain-energy density, invariance of the elasticity tensor under a rotation through an angle other than an integer multiple of \(90^\circ\) implies in-plane isotropy (Theorem~7 of Alexanderian et al.~\cite{si_alexanderian}). Poisson's ratio is therefore independent of loading direction for these five groups. Their theoretical values lie on the diagonal \(\nu_{xy}=\nu_{yx}\) in \textbf{Supplementary Fig.~\ref{fig:si7_poisson}}.

Fourfold rotation also makes the \(x\) and \(y\) axes equivalent. Cells in \(p4\), \(p4mm\) and \(p4gm\) thus have equal Poisson's ratios along these axes, although their elastic response can vary in other directions. When the two axes are inequivalent, the magnitude of one ratio can greatly exceed unity, with the other constrained by their product. For example, the same \(p2\) cell has \(\nu_{xy}=-46.57\) and \(\nu_{yx}=-0.0122\).

\subsection*{4.3\quad Combinations of elastic properties at comparable solid fractions}\label{sec:si4_multi}

\textbf{Supplementary Fig.~\ref{fig:si8_multi}} compares three cells from each plane group at solid fractions of \(26.75\%\)--\(29.25\%\). In every group, one representative (A) has bulk and shear moduli that both exceed \(90\%\) of their respective upper bounds. In \(p6mm\), cell A has a solid fraction of \(28.9\%\) and its bulk and shear moduli reach \(97.5\%\) and \(97.6\%\) of their respective HS bounds. Cell C, at a solid fraction of \(28.2\%\), retains \(99.2\%\) of the HS bulk modulus bound but reaches only \(10.4\%\) of the shear bound. Both cells thus approach the bound on resistance to uniform compression, yet their shear moduli differ by nearly an order of magnitude.

For anisotropic cells, differences in geometry can also reverse the transverse response to tension. In \(p2\), cells A and B have solid fractions of \(28.4\%\) and \(28.0\%\), respectively. Cell A reaches \(99.1\%\) of the HS bulk modulus bound and \(94.9\%\) of the AK directional shear bound. It contracts transversely under tension along either axis. Cell B expands transversely under both loads, with \(\nu_{xy}=-1.50\) and \(\nu_{yx}=-0.36\), and has substantially lower bulk and directional shear moduli. The examples across all 17 plane groups illustrate the
diversity of multifunctional designs: even within the same plane group,
cells with similar solid fractions can exhibit different combinations
of elastic properties.

\begin{figure}[p]
\centering
\includegraphics[width=\linewidth,keepaspectratio]{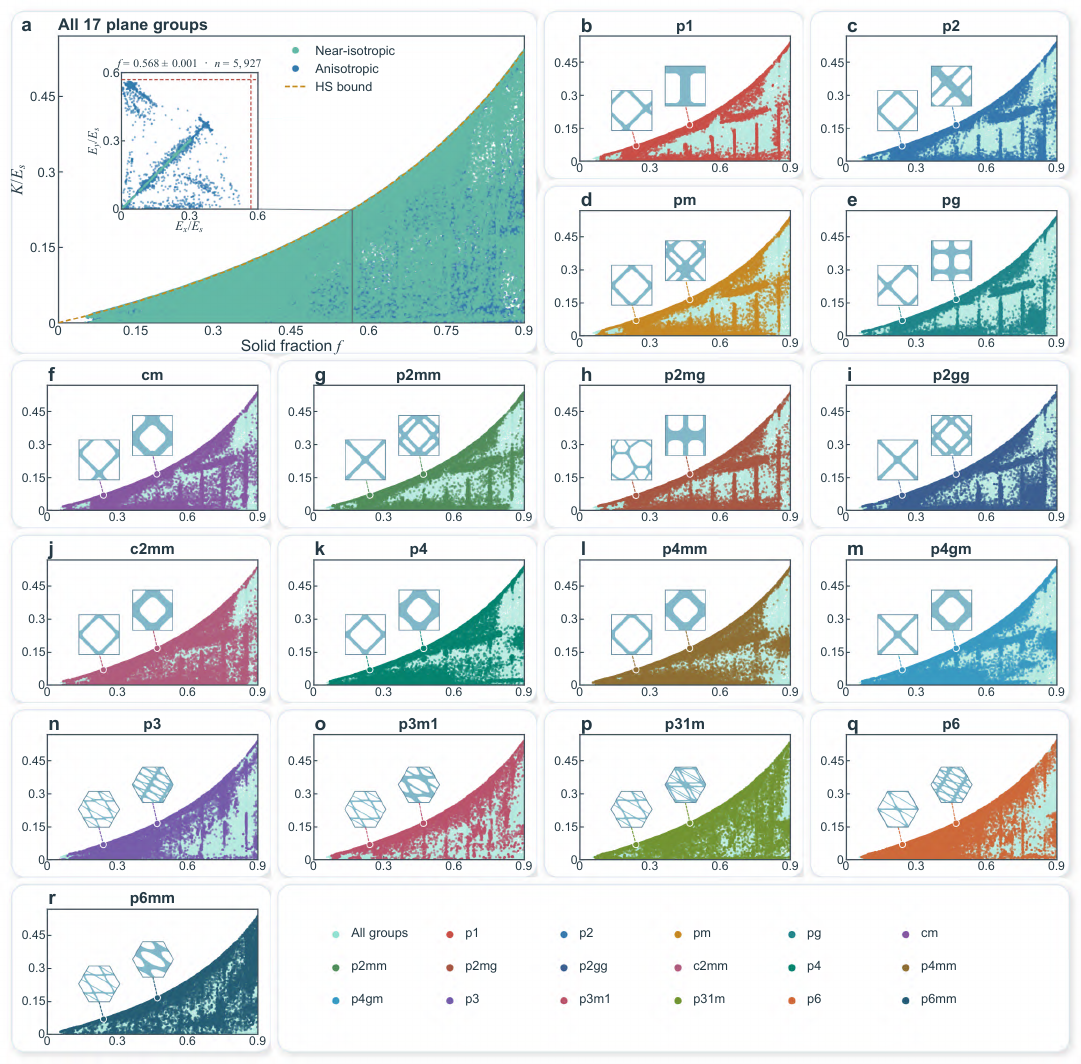}
\caption{\textbf{Supplementary Fig.~\thefigure. Bulk modulus versus solid fraction across 17 plane groups.}
\textbf{a}, All cells in the \(f\)--\(K/E_s\) plane. Green and blue denote nearly isotropic and anisotropic cells, respectively. The dashed line gives the HS bulk modulus bound. The inset compares the axial Young's moduli \(E_x/E_s\) and \(E_y/E_s\) at \(f=0.568\pm0.001\).
\textbf{b--r}, Each plane group is shown against the full dataset in pale teal. Lines indicate the cell with the highest bulk modulus in each of two solid-fraction intervals, \(0.20\)--\(0.24\) and \(0.43\)--\(0.47\), for that group.}
\label{fig:si5_bulk}
\end{figure}
\begin{figure}[p]
\centering
\includegraphics[width=\linewidth,keepaspectratio]{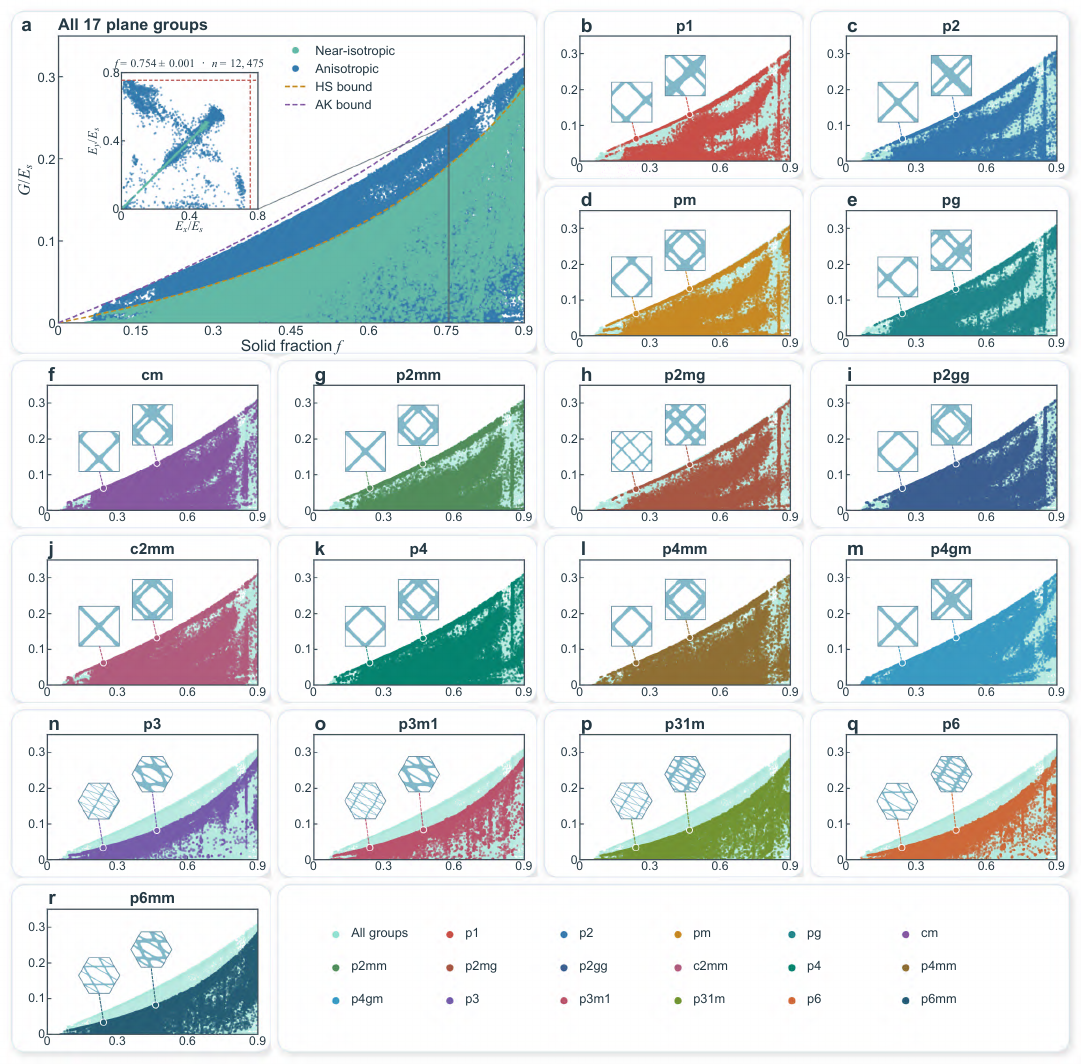}
\caption{\textbf{Supplementary Fig.~\thefigure. Shear modulus versus solid fraction across 17 plane groups.}
\textbf{a}, Shear modulus normalized by \(E_s\). Cell colours follow \textbf{Supplementary Fig.~\ref{fig:si5_bulk}}. Dashed lines give the isotropic shear bound \(G_{\mathrm{HS}}\) and the directional shear bound \(G_{\mathrm{AK}}\). The inset compares \(E_x/E_s\) and \(E_y/E_s\) at \(f=0.754\pm0.001\).
\textbf{b--r}, Shear modulus distributions for the individual groups. Lines indicate the cell with the highest shear modulus in each of the two solid-fraction intervals used in \textbf{Supplementary Fig.~\ref{fig:si5_bulk}}.}
\label{fig:si6_shear}
\end{figure}
\begin{figure}[p]
\centering
\includegraphics[width=\linewidth,keepaspectratio]{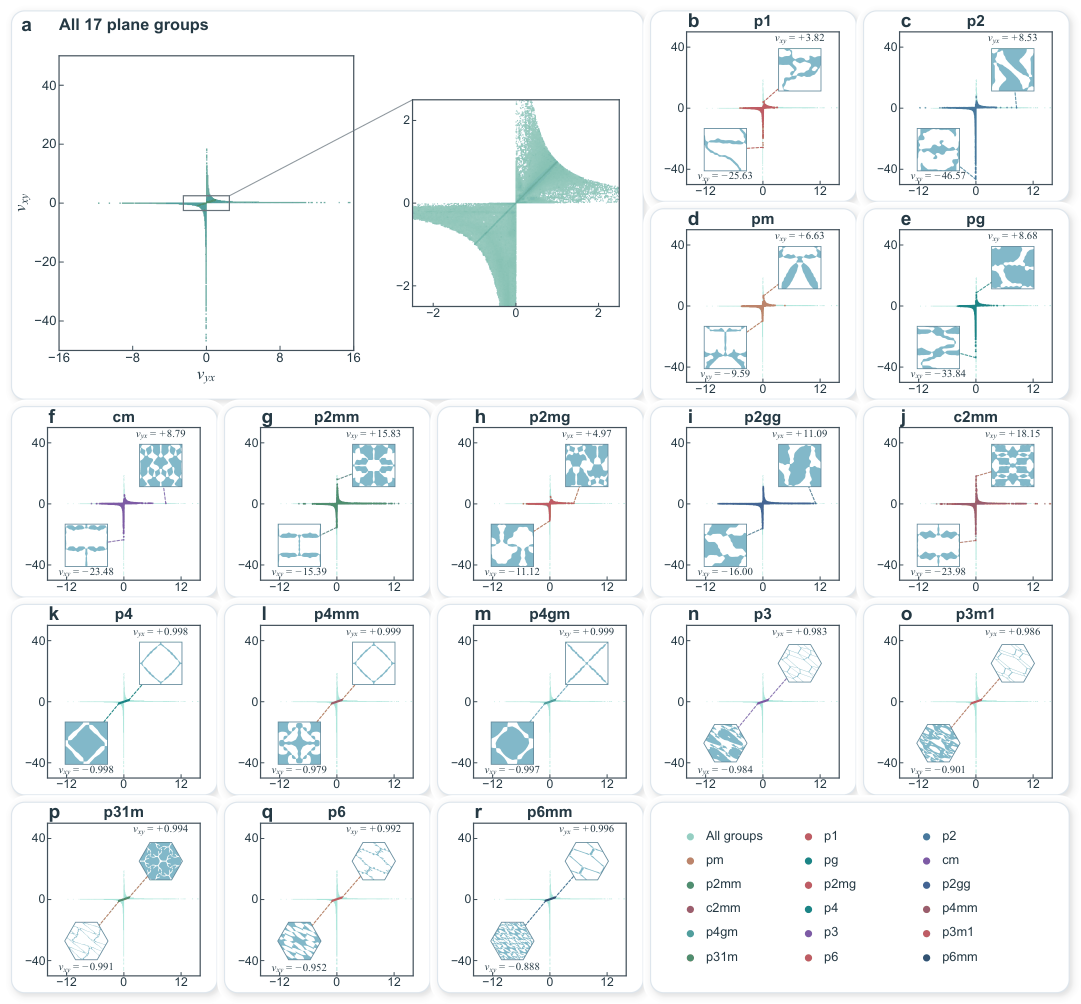}
\caption{\textbf{Supplementary Fig.~\thefigure. Poisson's ratios along two orthogonal axes across 17 plane groups.}
\textbf{a}, The horizontal and vertical axes show \(\nu_{yx}\) and \(\nu_{xy}\), respectively. The enlargement at right shows the interval \([-2.5,2.5]\) on both axes.
\textbf{b--r}, Each group is shown against the full dataset. The marked cells attain the minimum and maximum Poisson's ratios within the group when both loading directions are considered. The subscript beside each cell identifies the loading direction for that value.}
\label{fig:si7_poisson}
\end{figure}
\begin{figure}[p]
\centering
\includegraphics[width=\linewidth,keepaspectratio]{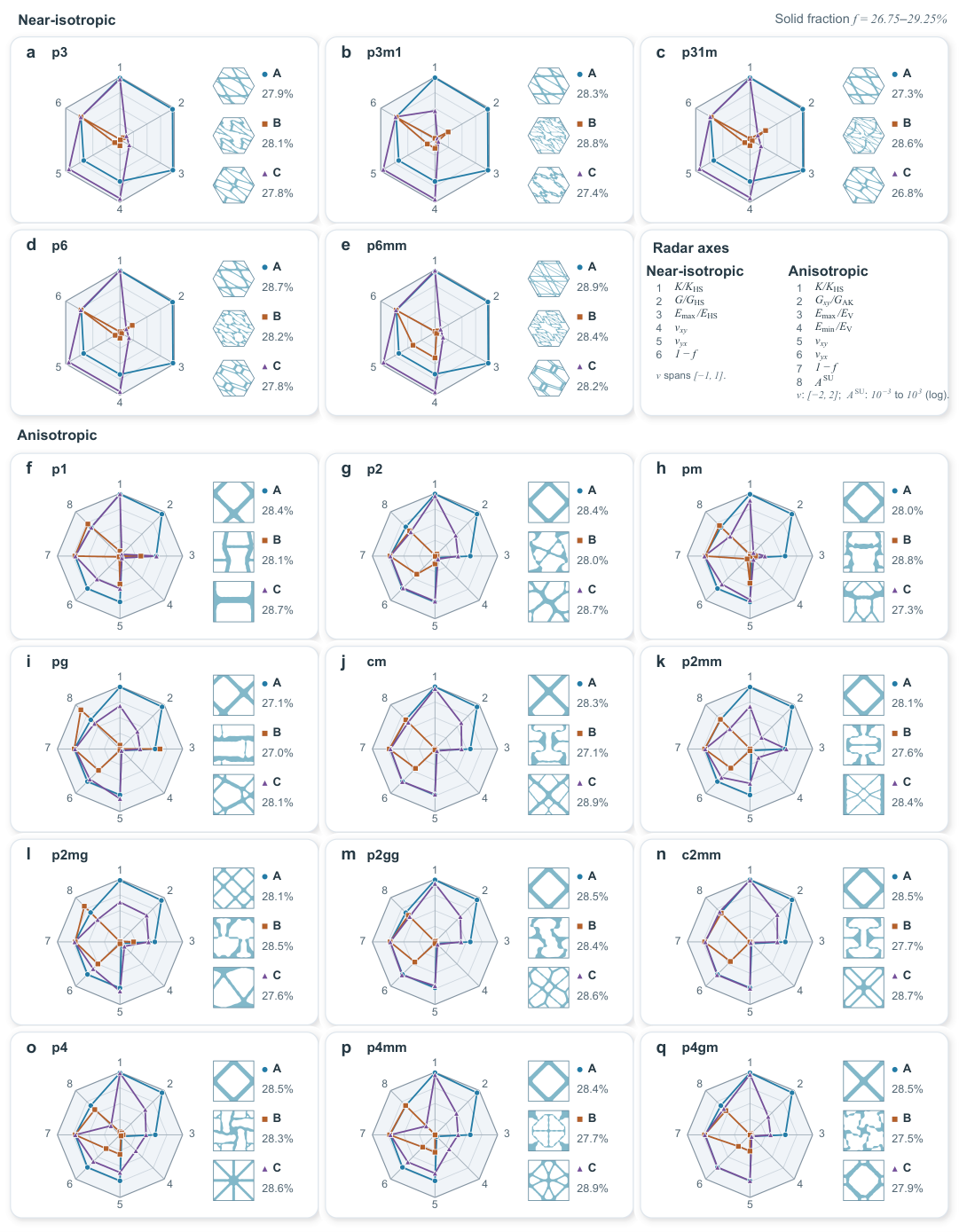}
\caption{\textbf{Supplementary Fig.~\thefigure. Elastic property combinations of representative cells at comparable solid fractions across 17 plane groups.}
Each group is represented by three cells (A, B and C). The solid fraction is given beside each geometry.
\textbf{a--e}, For nearly isotropic cells, the six axes show \(K/K_{\mathrm{HS}}\), \(G/G_{\mathrm{HS}}\), \(E_{\max}/E_{\mathrm{HS}}\), \(\nu_{xy}\), \(\nu_{yx}\) and porosity \(1-f\).
\textbf{f--q}, For anisotropic cells, the eight axes show \(K/K_{\mathrm{HS}}\), \(G_{xy}/G_{\mathrm{AK}}\), \(E_{\max}/E_{\mathrm V}\), \(E_{\min}/E_{\mathrm V}\), \(\nu_{xy}\), \(\nu_{yx}\), \(1-f\) and the elastic anisotropy index \(A^{\mathrm{SU}}\).
\(E_{\max}\) and \(E_{\min}\) are the maximum and minimum in-plane Young's moduli over all loading directions. \(E_{\mathrm{HS}}\) is the HS bound for the isotropic Young's modulus, and \(E_{\mathrm V}=fE_s\) is the Voigt bound for uniaxial loading. The Poisson's ratio axes span \([-1,1]\) for nearly isotropic cells and \([-2,2]\) for anisotropic cells. The anisotropy index is plotted on a logarithmic scale.}
\label{fig:si8_multi}
\end{figure}
\clearpage

\section*{\raggedright Supplementary Note 5. Geometric families and control of elastic properties through local edits}\label{note:si_five}

Supplementary Note~4 describes the distributions of elastic properties across the dataset and within individual plane groups. Here we compare cells within a family to determine the range of elastic responses attainable with a shared skeleton at comparable solid fractions. Within each plane group, we grouped cells by geometric similarity, extracted a skeleton of nodes and beam centrelines from a representative cell, and fitted selected family members by adjusting node positions, beam widths and centreline shapes (main-text Fig.~4a,b and \hyperref[fig:si9_skeleton]{\textbf{Supplementary Fig.~\ref*{fig:si9_skeleton}}}). All comparisons use the solid fraction of the reconstructed cell and the elastic properties obtained by periodic finite-element homogenization of that cell.

In some families, members with comparable solid fractions differed markedly in Young's modulus efficiency. Other families contained cells with both positive and negative Poisson's ratios. Even among cells with bulk moduli close to the theoretical bound, the normalized shear modulus differed dramatically (main-text Fig.~4c--f and \hyperref[fig:si10_edits]{\textbf{Supplementary Fig.~\ref*{fig:si10_edits}}}). We also identified families whose fitted members spanned zero to three soft modes (\hyperref[fig:si11_modes]{\textbf{Supplementary Fig.~\ref*{fig:si11_modes}}}). To test whether a local edit could change the number of soft modes, we progressively narrowed selected beam segments in two representative cells and recalculated the eigenvalues of the effective elasticity matrix after each edit. Both cells passed successively through states with zero, one, two and three soft modes (main-text Fig.~4g,h).

\subsection*{5.1\quad Identification of geometric families}\label{sec:si5_families}

We drew on the approach of Chen et al.~\cite{si_chen_families2018}, who used geometric similarity to identify microstructure families.
Within each plane group, we compared the spatial distributions of material and beam centrelines across unit cells. To characterize the material distribution, we applied Gaussian smoothing at multiple scales to the local solid area fraction~\cite{si_witkin1983}. To characterize the centreline distribution, we thinned the solid region in the periodically tiled image to obtain the beam centrelines~\cite{si_zhang_suen1984}. We then used the Euclidean distance from each pixel to the nearest centreline pixel~\cite{si_felzenszwalb_huttenlocher2012} to construct a feature that describes beam orientation and branching.

\noindent\textbf{Family identification.}
We illustrate the procedure for the plane group \(\mathit{p4mm}\) in main-text Fig.~4a. We sampled a subset of cells from this group and performed principal component analysis (PCA) separately on the two sets of feature vectors. For every cell \(i\) in the group, we projected each of its two feature vectors onto the principal axes retained for that feature. We weighted the two sets of principal component coordinates by their respective prescribed weights and concatenated them to obtain the geometric feature vector \(\mathbf{x}_i\). We applied mini-batch \(k\)-means clustering to these vectors to obtain \(k\) initial clusters. In each cluster, we chose the cell closest to the centroid as its representative.

Because the number of initial clusters \(k\) is set in advance, cells with similar material and beam centreline distributions can fall into different clusters. We therefore compared the geometric feature vectors and periodic centrelines of the cluster representatives and merged initial clusters by geometric similarity to obtain candidate geometric families. Let \(L_i\) and \(L_j\) denote the sets of centreline pixels in the central cells of the periodic tilings of representatives \(i\) and \(j\), respectively, extracted at the same fine scale. For each pixel \(p\in L_i\), let \(d_{\rm per}(p,L_j)\) be the shortest distance from \(p\) to any pixel in \(L_j\) or its periodic copies. Let \(c\) be the cutoff distance and \(h\) the cell width, both measured in units of the grid spacing. We take the smaller of \(d_{\rm per}(p,L_j)\) and \(c\) at each pixel, average over \(L_i\), and divide by \(h\) to obtain the dimensionless centreline deviation from \(i\) to \(j\),
\begin{equation}
\delta_{i\to j}=
\frac{1}{h\,|L_i|}\sum_{p\in L_i}\min\{d_{\rm per}(p,L_j),c\}.
\end{equation}
Here \(|L_i|\) is the number of pixels in \(L_i\). If one centreline has a branch that the other lacks, the deviations in the two directions can differ. We therefore repeat the calculation with the two centrelines interchanged and take the larger of the two directed deviations. With a prescribed weight \(\lambda>0\) on this centreline term, the combined dissimilarity between the two representatives is
\begin{equation}
D_{ij}=\|\mathbf{x}_i-\mathbf{x}_j\|_2+
\lambda\max\{\delta_{i\to j},\delta_{j\to i}\},
\end{equation}
where the first term is the Euclidean distance between their geometric feature vectors.

Let \(A\) and \(B\) be the index sets of the initial-cluster representatives in two groups considered for merging. If the initial cluster represented by \(i\) contains \(n_i\) cells, we assign its representative the weight \(w_i=\sqrt{n_i}\). The dissimilarity between the two groups is the weighted mean of \(D_{ij}\) over all pairs with one representative from each group,
\begin{equation}
D(A,B)=
\frac{\displaystyle\sum_{i\in A}\sum_{j\in B}w_i w_j D_{ij}}
     {\displaystyle\sum_{i\in A}\sum_{j\in B}w_i w_j}.
\end{equation}

We examine group pairs with \(D(A,B)\leq\tau\) in order of increasing dissimilarity, where \(\tau\) is the prescribed merge threshold. Let \(U=A\cup B\). For a candidate representative \(r\in U\), we calculate both the geometric feature-vector distance and the bidirectional centreline deviation between \(r\) and each representative \(j\in U\). The latter is the larger of the two directed deviations. Let \(C_r\) contain those representatives for which both measures are at or below their respective coverage thresholds. To ensure that \(r\) represents a sufficiently large fraction of the two groups by weight, we require
\begin{equation}
\frac{\displaystyle\sum_{j\in C_r}w_j}
     {\displaystyle\sum_{j\in U}w_j}\geq\rho,
\end{equation}
where \(\rho\) is the prescribed minimum fraction of the total weight.

Even when this coverage requirement is met, a few representatives with small weights may still differ substantially from \(r\). We therefore also require that, for every representative in \(U\), the geometric feature-vector distance and the bidirectional centreline deviation from the same candidate \(r\) are each within their respective maximum permitted deviations. This requirement also applies to representatives outside \(C_r\). If at least one candidate representative satisfies both the coverage and maximum-deviation requirements, we merge the two groups and update the group dissimilarities. We repeat this procedure until no further pair can be merged. The remaining groups are the candidate geometric families.

Main-text Fig.~4a shows selected family branches in \(\mathit{p4mm}\) using three principal component coordinates. Each point represents an original cell, and its colour indicates the branch to which it belongs. Main-text Fig.~4b shows six fitted cells from the same family in \(\mathit{p6mm}\). F003 is the number assigned to this family within that plane group. The extraction of the shared skeleton and the fitting of individual family members are described in \hyperref[sec:si5_skeleton]{Section~5.2}.

\subsection*{5.2\quad Extraction, fitting and local editing of a shared skeleton}\label{sec:si5_skeleton}

In \hyperref[sec:si5_families]{Section~5.1}, we identified candidate families on the basis of geometric similarity. For each family to be fitted, we first determined how the parts of the solid were connected in the representative cell. We then held these connections fixed while fitting the contours of the other family members.

\noindent\textbf{Centreline extraction.}
\hyperref[fig:si9_skeleton]{\textbf{Supplementary Fig.~\ref*{fig:si9_skeleton}a}} illustrates the procedure for branch B11 of family F001 in \(\mathit{p4gm}\). The solid encloses four pores in the leftmost panel. To preserve connections across cell boundaries, we first tiled the cell in a \(3\times3\) array along the two lattice vectors and then thinned the solid to a one-pixel-wide centreline using the Zhang--Suen algorithm~\cite{si_zhang_suen1984}. We extracted the centreline of the central cell and used periodic boundary conditions to determine which pixels on opposite edges were neighbours. The second panel shows the centreline superimposed on the original cell.

\noindent\textbf{Nodes and beams.}
For a given centreline pixel, each centreline pixel that shares an edge with it counts as one neighbour. For two diagonally adjacent centreline pixels, we examine the other two pixels in their \(2\times2\) block. If neither lies on the centreline, we count the diagonal pair as neighbours. If one or both lie on the centreline, we count only the shared-edge connections in that block. The diagonal line and the right-angle turn at the bottom of the diagram below illustrate these two cases, respectively.

A pixel with one neighbour is an endpoint. It forms a node on its own and can serve as the start or end of a path traced along the centreline. At a pixel with two neighbours, the centreline continues through the pixel. A pixel with three or more neighbours is a branch point. We merge connected branch points into a single node. In the diagram, the two orange pixels on the left form node A, and the single orange pixel on the right forms node B.

We trace the centreline from one node to the next and call the portion of solid along this path a beam. The three green pixels between A and B lie on the centreline of the same beam. If the centreline forms a closed loop without branches, we choose any point on the loop as a node. The whole loop then corresponds to a single beam whose two ends meet at that node.

\begin{center}
\includegraphics[width=\linewidth,keepaspectratio]{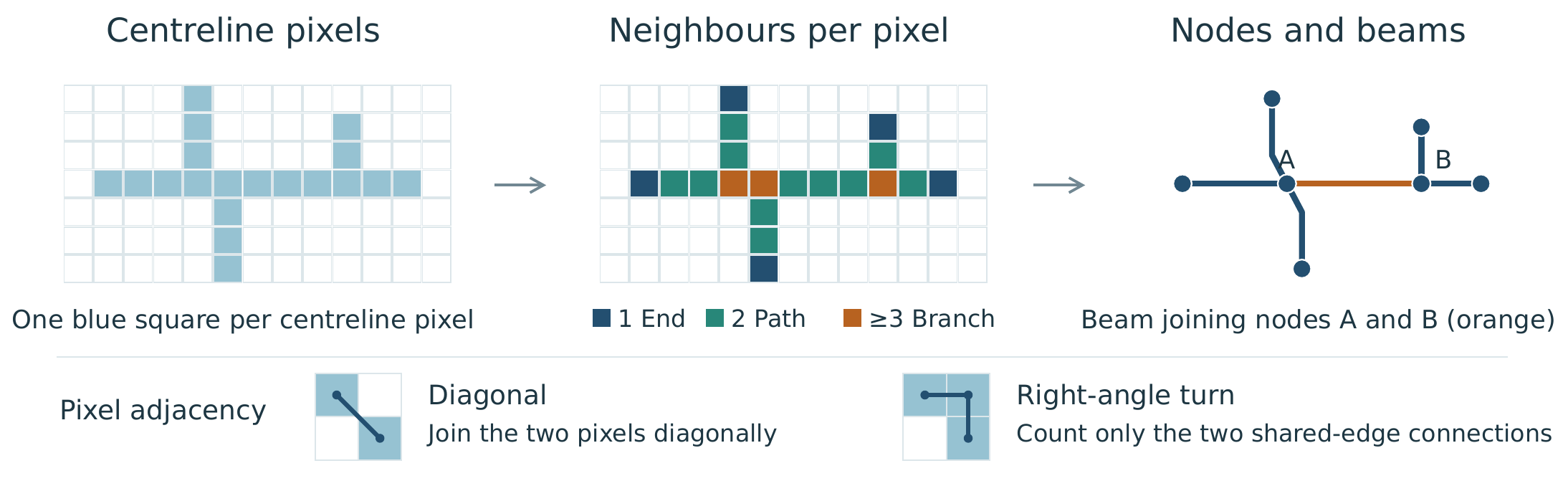}
\end{center}

\begin{figure}[!t]
\centering
\includegraphics[width=\linewidth,keepaspectratio]{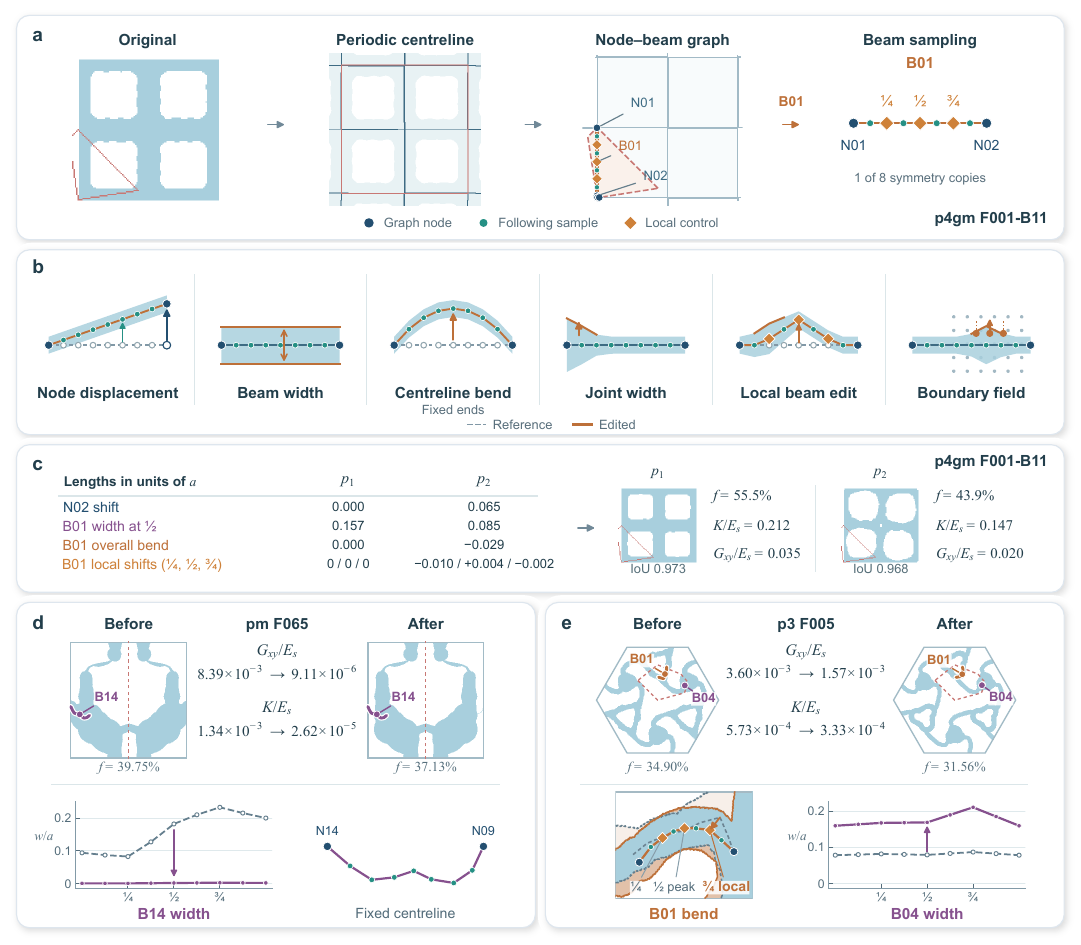}
\caption{\textbf{Supplementary Fig.~\thefigure. Extraction, fitting and local editing of a shared skeleton.}
\textbf{a}, Nodes and beams identified from the periodic centreline, with control points placed on representative beam B01.
\textbf{b}, Edits to nodes, beam centrelines, beam widths and the solid boundary.
\textbf{c}, Fits of the same skeleton to two family members.
\textbf{d,e}, Geometry and effective elastic properties before and after local editing.}
\label{fig:si9_skeleton}
\end{figure}

To recover the solid contour from the centreline, we also need to estimate the beam width along it. Let \(\mathcal V\) be the set of void pixels in the tiling. At a centreline point \(p\), we estimate the half-width by the distance to the nearest void pixel. The corresponding reference beam width is \(w_0(p)=2\operatorname{dist}(p,\mathcal V)\). After removing terminal branches that are too short relative to the local beam width, we restrict the centreline to the asymmetric unit. The red dashed outline in the third panel of \hyperref[fig:si9_skeleton]{\textbf{Supplementary Fig.~\ref*{fig:si9_skeleton}a}} marks this region. The beam joining nodes N01 and N02 is labelled B01 and is shown enlarged at the far right. When B01 is edited, we apply the corresponding plane-group operations to update its seven other copies. For each beam, the shared skeleton records the two nodes it connects, its reference centreline and its width along that centreline. When fitting different family members, we retain these connections and determine the geometric parameters separately for each member.

\noindent\textbf{Geometric parameters of a beam.}
In \hyperref[fig:si9_skeleton]{\textbf{Supplementary Fig.~\ref*{fig:si9_skeleton}a}}, we sample nine points at equal arc-length intervals along the reference centreline of beam B01. The normalized arc length \(t\) increases from \(t=0\) at node N01 to \(t=1\) at node N02. The dark blue circles at the two ends mark the nodes, and the three orange diamonds in the beam interior mark the local control points. \hyperref[fig:si9_skeleton]{\textbf{Supplementary Fig.~\ref*{fig:si9_skeleton}b}} shows the following six edits from left to right.

\begin{enumerate}

\item \textbf{Moving a node.}
When a node moves, all beams connected to it share the same displacement at their common endpoint. If the displacements at the two ends of a beam are \(\Delta\mathbf v_0\) and \(\Delta\mathbf v_1\), respectively, the centreline displacement at \(t\) is \((1-t)\Delta\mathbf v_0+t\Delta\mathbf v_1\). In the figure, the left end is fixed and the right end moves upwards. Sample points closer to the right end undergo larger displacements.

\item \textbf{Adjusting the width of an entire beam.}
With the centreline fixed, we adjust the cross-sectional width along the full length of the beam. In the figure, the contours on the two sides move outwards in opposite directions, widening the beam from end to end.

\item \textbf{Bending the centreline of an entire beam.}
With both ends fixed, we displace the centreline in the direction normal to the line joining its endpoints. The offset is \(4bt(1-t)\), where \(b\) is the signed offset at the midpoint of the beam. The offset is zero at both ends.

\item \textbf{Adjusting the width of a beam-end joint.}
We change the width where the beam meets a node. The change in width decreases from the end of the beam towards its interior. In the figure, the widening is concentrated at the left end, and the centreline stays fixed.

\item \textbf{Editing a selected beam segment.}
The three local control points are located at \(t_k=k/4\) for \(k=1,2,3\). At each control point, the position of the centreline in the normal direction and the beam width can be adjusted independently. Let \(\eta_k\) denote the normal offset and \(\xi_k\) the relative change in beam width at control point \(k\). The influence of each control point decreases linearly with arc-length distance until it reaches zero, with weight \(H_k(t)=\max\{1-4|t-t_k|,0\}\). At position \(t\), let \(\mathbf n(t)\) denote the unit normal to the centreline and \(w(t)\) the original beam width. The centreline displacement and the edited beam width are, respectively,
\[
\Delta\mathbf p(t)=\mathbf n(t)\sum_{k=1}^{3}\eta_k H_k(t),
\]
\[
w'(t)=w(t)\left[1+\sum_{k=1}^{3}\xi_k H_k(t)\right].
\]
For example, when only the middle control point moves, the two immediately adjacent sample points each move along their own normal by half the distance moved by the middle control point. The other two control points, at \(t=1/4\) and \(t=3/4\), stay fixed.

\item \textbf{Adjusting the local boundary.}
We adjust the boundary between solid and void within a selected region. The array of dots in the figure marks the sampling positions of the boundary field. The orange line shows the contour after the boundary has been moved outwards locally. The beam centreline stays fixed.

\end{enumerate}

\noindent\textbf{Fitting and editing family members.}
The fitting target for each cell is its original solid region. Taking \(\mathit{p4gm}\) as an example, we first adjusted the beam widths together to bring the solid fraction of the reconstructed cell close to the target value. If the contours still differed, we used the periodic distance to match each sample point on the template centreline to the nearest point on the target centreline. We fitted the node displacements and the overall bend of each beam by regularized weighted least squares and then adjusted each cross-section to the target beam width. We constructed each beam region by taking half the local beam width on either side of its centreline, then took the union of all beam regions to reconstruct the solid. Let \(M\) and \(\widehat M\) denote the original and reconstructed sets of solid pixels, respectively. We measured the overlap of the two solid regions by their intersection over union, \(\lvert M\cap\widehat M\rvert/\lvert M\cup\widehat M\rvert\). For this plane group, we retained a fit only if the intersection over union was at least \(0.85\) and the reconstruction preserved the original periodic connectivity of each phase, solid and void.

The two parameter columns \(p_1\) and \(p_2\) in \hyperref[fig:si9_skeleton]{\textbf{Supplementary Fig.~\ref*{fig:si9_skeleton}c}} correspond to the two family members shown on the right, respectively. Let \(a\) denote the lattice length. The midpoint widths of B01 in the two members were \(0.157a\) and \(0.085a\), respectively. In the second member, node N02 was displaced by \(0.065a\) from its template position. When each member was reconstructed with its own parameters, the intersection-over-union values with the corresponding original cells were \(0.973\) and \(0.968\), respectively. We likewise used a shared skeleton to fit the six cells of \(\mathit{p6mm}\) family F003 shown in main-text Fig.~4b.

After fitting, one or more beams can be selected for local editing. Applying finite-element homogenization separately to the original and edited geometries allows us to compare the effective elastic properties of the cell before and after editing. In \hyperref[fig:si9_skeleton]{\textbf{Supplementary Fig.~\ref*{fig:si9_skeleton}d}}, the purple beam B14 of \(\mathit{pm}\) family F065 connects N14 to N09. The lower-right panel shows that its centreline stays fixed, and the lower-left panel compares the widths along the same beam before and after editing. The midpoint width decreased from \(0.182a\) to \(0.00239a\), and the normalized shear modulus of the cell, \(G_{xy}/E_s\), decreased from \(8.39\times10^{-3}\) to \(9.11\times10^{-6}\), where \(E_s\) is the Young's modulus of the solid material. \hyperref[fig:si9_skeleton]{\textbf{Supplementary Fig.~\ref*{fig:si9_skeleton}e}} shows two simultaneous edits in \(\mathit{p3}\) family F005. In the lower-left detail, both the overall bend and the local offsets of the orange beam B01 changed. Of the three control points, the one at \(t=3/4\) had the largest change in offset. In the lower-right detail, the purple beam B04 widened along its entire length. After the two edits, \(G_{xy}/E_s\) of the cell changed from \(3.60\times10^{-3}\) to \(1.57\times10^{-3}\).

\subsection*{5.3\quad Editing single and multiple elastic properties and the number of soft modes}\label{sec:si5_edits}

Within each family shown in \hyperref[fig:si10_edits]{\textbf{Supplementary Fig.~\ref*{fig:si10_edits}}} and \hyperref[fig:si11_modes]{\textbf{Supplementary Fig.~\ref*{fig:si11_modes}}}, all cells were fitted to the same skeleton. Changing node positions, beam widths or bends while preserving node--beam connections reconstructs the individual geometries. We compared the homogenized properties of the fitted cells within each family to determine the range of elastic responses accessible on that skeleton.

\noindent\textbf{Control of a single property.}
A shared skeleton can yield markedly different responses at comparable solid fractions. The selected \(\mathit{p31m}\)--F002 members had solid fractions of \(13.45\%\)--\(17.74\%\), yet their Young's modulus efficiencies ranged from \(0.84\%\) to \(93.27\%\) (\hyperref[fig:si10_edits]{\textbf{Supplementary Fig.~\ref*{fig:si10_edits}a}}). The \(\mathit{c2mm}\)--F006 cells ranged from strongly anisotropic to nearly isotropic (\hyperref[fig:si10_edits]{\textbf{Supplementary Fig.~\ref*{fig:si10_edits}b}}). In each of the three families in \hyperref[fig:si10_edits]{\textbf{Supplementary Fig.~\ref*{fig:si10_edits}c--e}}, different configurations of the same skeleton gave positive and negative Poisson's ratios.

\noindent\textbf{Control of multiple properties.}
In \(\mathit{p2mm}\)--F037, bulk modulus efficiency remained between \(95.02\%\) and \(97.00\%\), while directional shear modulus efficiency ranged from \(1.00\%\) to \(91.22\%\) (\hyperref[fig:si10_edits]{\textbf{Supplementary Fig.~\ref*{fig:si10_edits}f}}). The \(\mathit{p4mm}\) family also exhibited a wide range of shear responses at high bulk modulus efficiency (\hyperref[fig:si10_edits]{\textbf{Supplementary Fig.~\ref*{fig:si10_edits}g}}). In \(\mathit{p3}\)--F003, Poisson's ratio varied from near zero to \(0.457\) while Young's modulus efficiency remained high (\hyperref[fig:si10_edits]{\textbf{Supplementary Fig.~\ref*{fig:si10_edits}h}}). Under tension along \(x\) for \(\mathit{cm}\)--F048 or along \(y\) for \(\mathit{pm}\)--F065, each family contained cells that expanded laterally and cells that contracted laterally (\hyperref[fig:si10_edits]{\textbf{Supplementary Fig.~\ref*{fig:si10_edits}i,j}}).

\noindent The interactive HTML atlas shows examples of local skeleton edits that tune a single elastic property or several elastic properties simultaneously.

\begin{figure}[p]
\centering
\includegraphics[width=\linewidth,keepaspectratio]{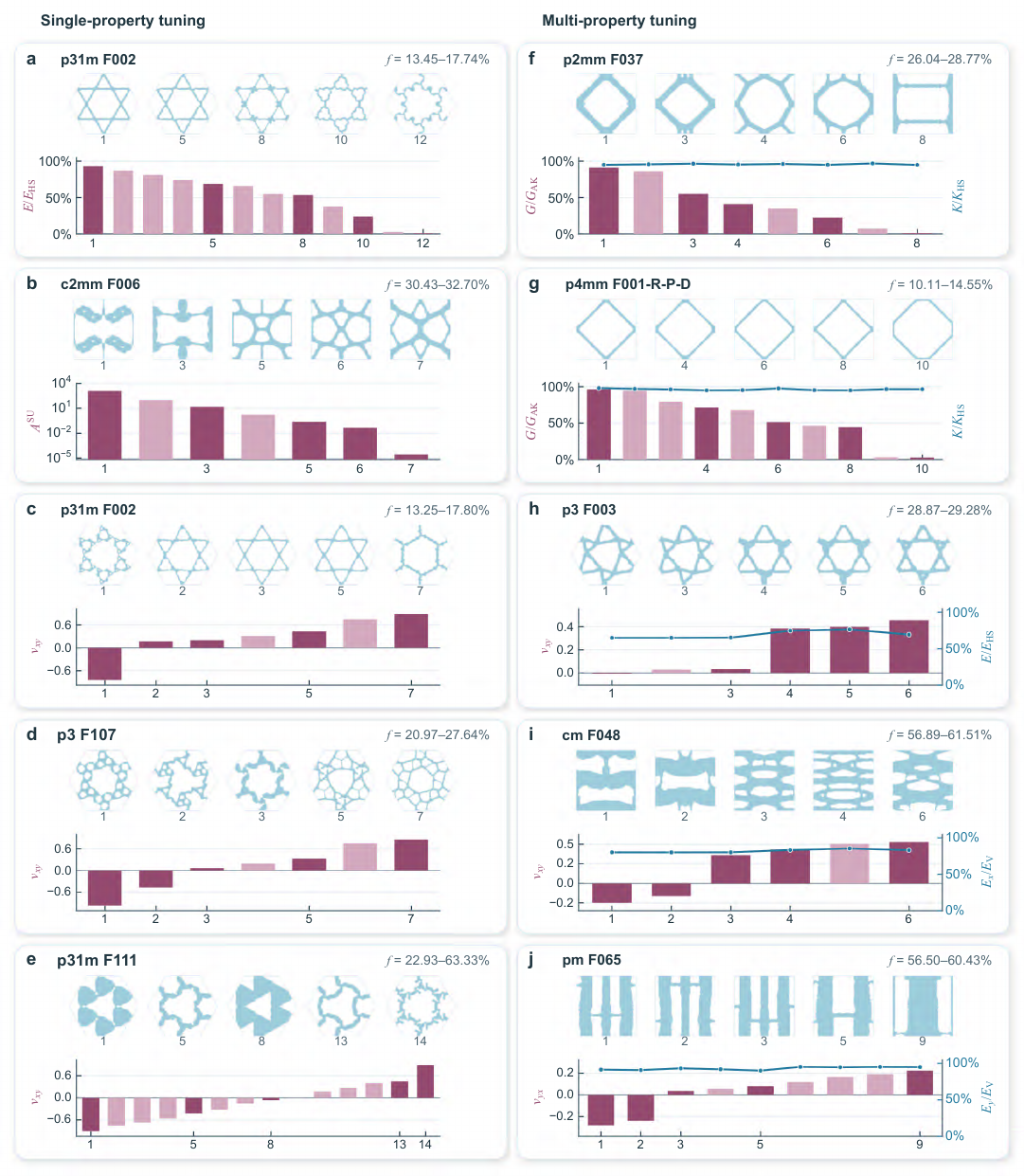}
\caption{\textbf{Supplementary Fig.~\thefigure. Control of single and multiple elastic properties on a shared skeleton.}
\textbf{a--e}, Young's modulus efficiency (\textbf{a}), elastic anisotropy (\textbf{b}) and Poisson's ratio (\textbf{c--e}).
\textbf{f--j}, Shear response at high bulk modulus efficiency (\textbf{f,g}) and lateral deformation at high Young's modulus efficiency (\textbf{h--j}). Bars are ordered by the recalculated property of each fitted member. Dark bars identify the cells shown above. Lines give the second property of the same members.} 
\label{fig:si10_edits}
\end{figure}

\noindent\textbf{Control of soft modes.}
Each of the six families in \hyperref[fig:si11_modes]{\textbf{Supplementary Fig.~\ref*{fig:si11_modes}}} has a shared skeleton with four fitted configurations exhibiting zero, one, two and three soft modes, respectively. In \(\mathit{c2mm}\)--F023, the four solid fractions span only \(1.35\) percentage points (\hyperref[fig:si11_modes]{\textbf{Supplementary Fig.~\ref*{fig:si11_modes}a}}). Main-text Fig.~4g,h shows two local edit sequences. In \(\mathit{p3}\)--F008 and \(\mathit{p4gm}\)--F019, we progressively narrowed selected beam segments and recalculated the eigenvalues of the effective elasticity matrix at each step. As the beams narrowed, the three normalized eigenvalues fell successively below \(10^{-3}\), taking the number of soft modes from zero to one, two and three. In these two cells, local beam width alone controlled the number of soft modes.

\noindent The same interactive HTML atlas also shows examples of how local edits to a shared skeleton change the number of soft modes in a unit cell.

\begin{figure}[p]
\centering
\includegraphics[width=\linewidth,keepaspectratio]{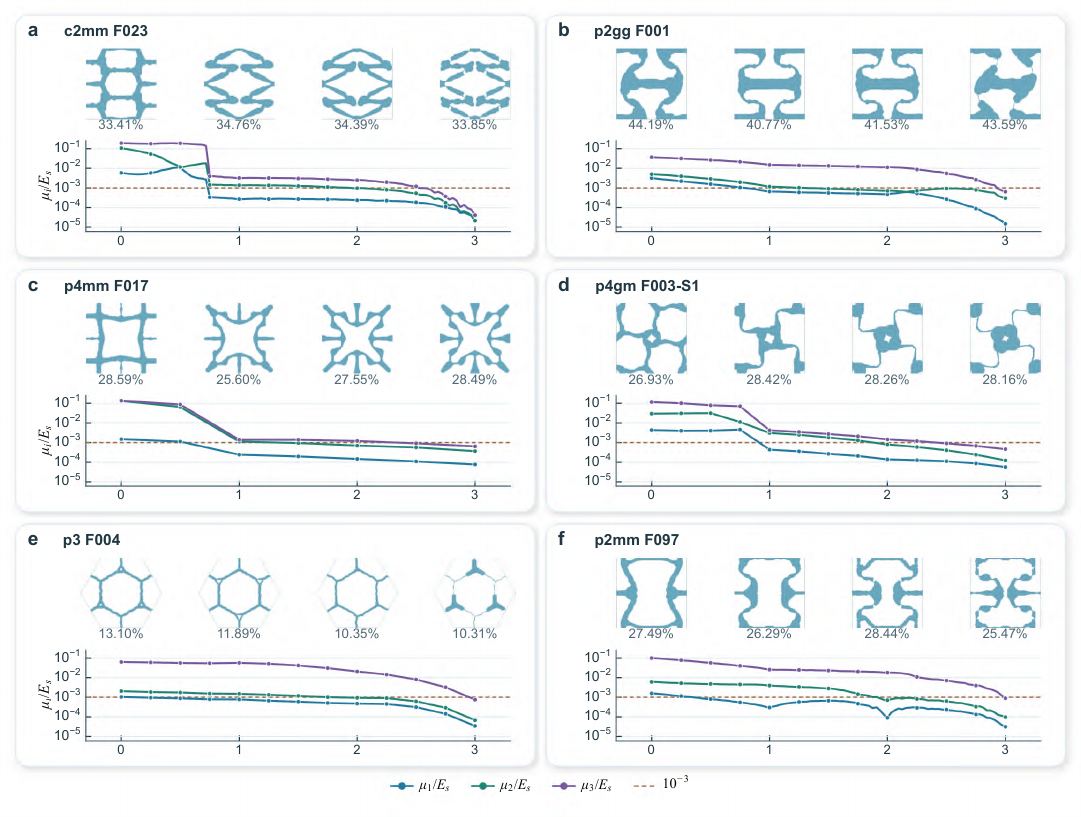}
\caption{\textbf{Supplementary Fig.~\thefigure. Control of soft modes on a shared skeleton.}
\textbf{a--f}, Representative families from six plane groups. In each family the four cells have zero, one, two and three soft modes, respectively. The solid fraction is shown below each cell. The three curves show the normalized eigenvalues \(\mu_i/E_s\), and the dashed line marks the classification threshold.}
\label{fig:si11_modes}
\end{figure}
\clearpage

\fi

\endgroup
\bibliographystyle{unsrt}

\ifFullSupplement
  \IfFileExists{sample.bib}{\bibliography{supp_refs,sample}}{\bibliography{supp_refs}}
\else

  \begingroup\setstretch{1.05}\small
  \bibliography{supp_refs}
  \endgroup
\fi